\PassOptionsToPackage{table,dvipsnames}{xcolor}
\documentclass[]{style}

\usepackage{microtype}
\usepackage{amsfonts}
\usepackage{amsmath}
\usepackage{amsthm}
\usepackage{xcolor}
\usepackage{graphicx}     
\usepackage{booktabs}     
\usepackage{tabularx}
\usepackage{longtable}
\usepackage{xltabular}
\usepackage{makecell}
\usepackage{multirow}
\usepackage{wrapfig}
\usepackage{float}
\usepackage{subcaption}
\usepackage{caption}
\usepackage{enumitem}     
\usepackage{pifont}       
\usepackage{url}
\usepackage[most]{tcolorbox} 
\usepackage{fontawesome5}    
\usepackage{algpseudocode}
\usepackage[linesnumbered,lined,boxed,commentsnumbered,ruled,longend]{algorithm2e}
\usepackage[T1]{fontenc}
\usepackage{xspace}       
\usepackage{makecell}
\usepackage{titletoc}
\usepackage{etoolbox}

\newcommand{\tablecite}[3]{%
  #2\par
  \ifblank{#3}{}{#3\par}%
  {\scriptsize\citep{#1}}%
}

\usepackage{tikz}
\usepackage[edges]{forest}
\usetikzlibrary{
  arrows.meta,
  positioning,
  calc,
  shapes.symbols,
  shapes.geometric,
  shapes.misc
}

\theoremstyle{plain}

\theoremstyle{definition}

\theoremstyle{remark}

\definecolor{themecolor}{HTML}{37D2A6}        
\definecolor{themecolor_light}{HTML}{9BE9D3}
\definecolor{themecolor_lighter}{HTML}{CDF4E9}

\newcommand{\ghlink}[1]{\faIcon{github}\,\href{#1}{GitHub}}
\newcommand{\weblink}[1]{\faIcon{globe}\,\href{#1}{Website}}
\newcommand{\sysname}{Search-Engine Bench\xspace}
\colorlet{bandcolor}{CornflowerBlue!15}      

\title{\raisebox{-0.28em}{\includegraphics[height=1.32em]{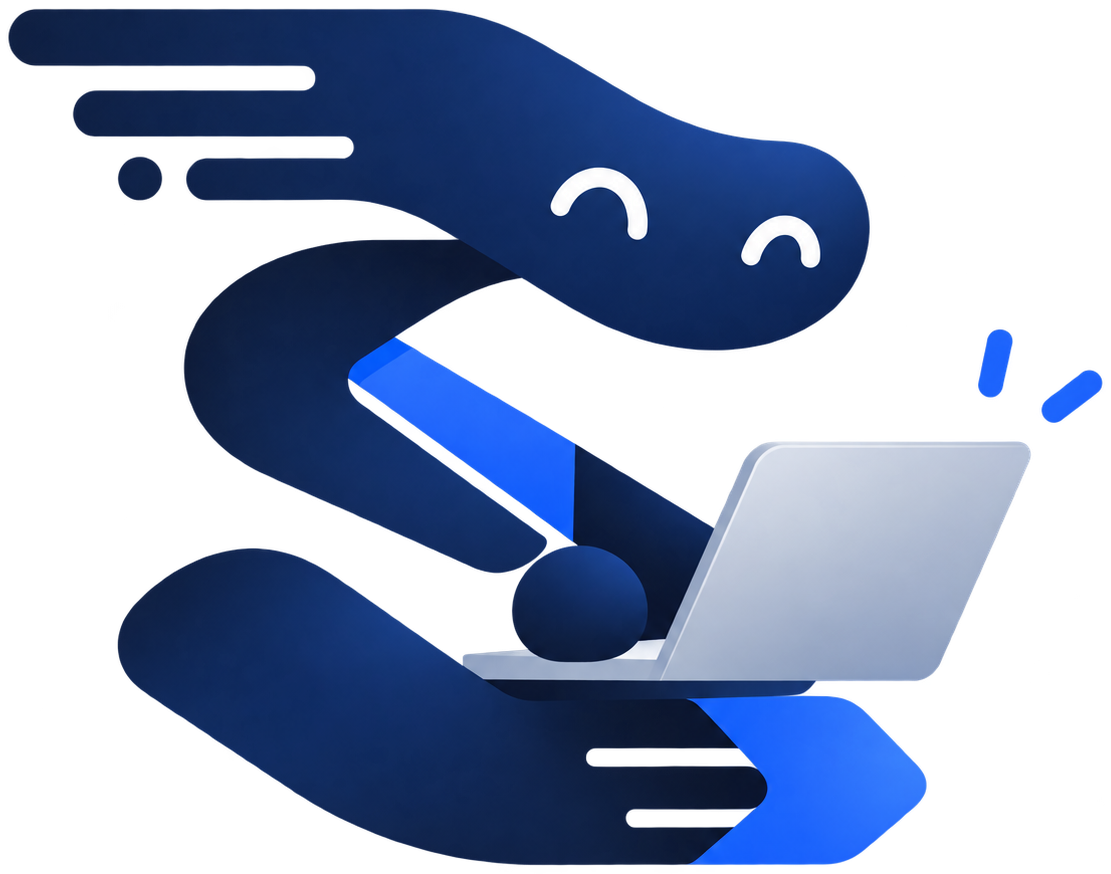}}\hspace{0.24em}Can Coding Agents Build Search Engines?}

\author[1,2,8\dagger]{Jianlyu Chen}
\author[2\dagger]{Bingyu Yan}
\author[1,2,8\dagger]{Haoran Jin}
\author[3]{Niklas Muennighoff}
\author[2]{Jianjin Zhang}
\author[4]{Nan Wang}
\author[2,5]{Jiahao Wang}
\author[2,6]{Lei Xiong}
\author[7]{Siqi Bao}
\author[2]{Chaozhuo Li}
\author[2]{Qiwei Ye}
\author[1,8\ast]{Defu Lian}
\author[2,9\ddagger\ast]{Zheng Liu}

\affiliation[1]{University of Science and Technology of China}
\affiliation[2]{Beijing Academy of Artificial Intelligence}
\affiliation[3]{Stanford University}
\affiliation[4]{Independent}
\affiliation[5]{Institute of Automation, Chinese Academy of Sciences}
\affiliation[6]{Renmin University of China}
\affiliation[7]{Hong Kong University of Science and Technology}
\affiliation[8]{State Key Laboratory of Cognitive Intelligence}
\affiliation[9]{Hong Kong Polytechnic University}

\contribution[\dagger]{Equal contribution}
\contribution[\ddagger]{Project lead}
\contribution[\ast]{Corresponding authors}

\abstract{
Can coding agents autonomously build effective and efficient search engines in real-world scenarios? To systematically investigate this question, we introduce \textbf{\sysname}, the first benchmark for evaluating coding agents' capabilities in search engine development and optimization.
\sysname comprises 47 realistic tasks spanning the modern search stack, including building and optimizing search pipelines, training backbone models, and developing retrieval-augmented generation systems.
Each task separates interactive development on public validation data from isolated evaluation on private held-out queries.
We further evaluate representative proprietary and open-weight LLMs paired with widely used coding-agent harnesses. Our experimental results show that, although coding agents can produce executable solutions on most runs, substantial limitations remain in adapting to task-specific requirements, balancing search quality against latency and resource constraints, effectively leveraging validation feedback, and generalizing to unseen queries. These findings highlight key directions for advancing coding agents in autonomous search engine development.
We publicly release the complete benchmark data and evaluation toolkit to facilitate future research, and welcome community contributions to continuously expand the benchmark.
}

\metadata[\faEnvelope\ Correspondence]{\email{chenjianlv@mail.ustc.edu.cn}, \email{liandefu@ustc.edu.cn}, \email{zhengliu1026@gmail.com}}
\metadata[{\raisebox{-0.2ex}{\includegraphics[height=1em]{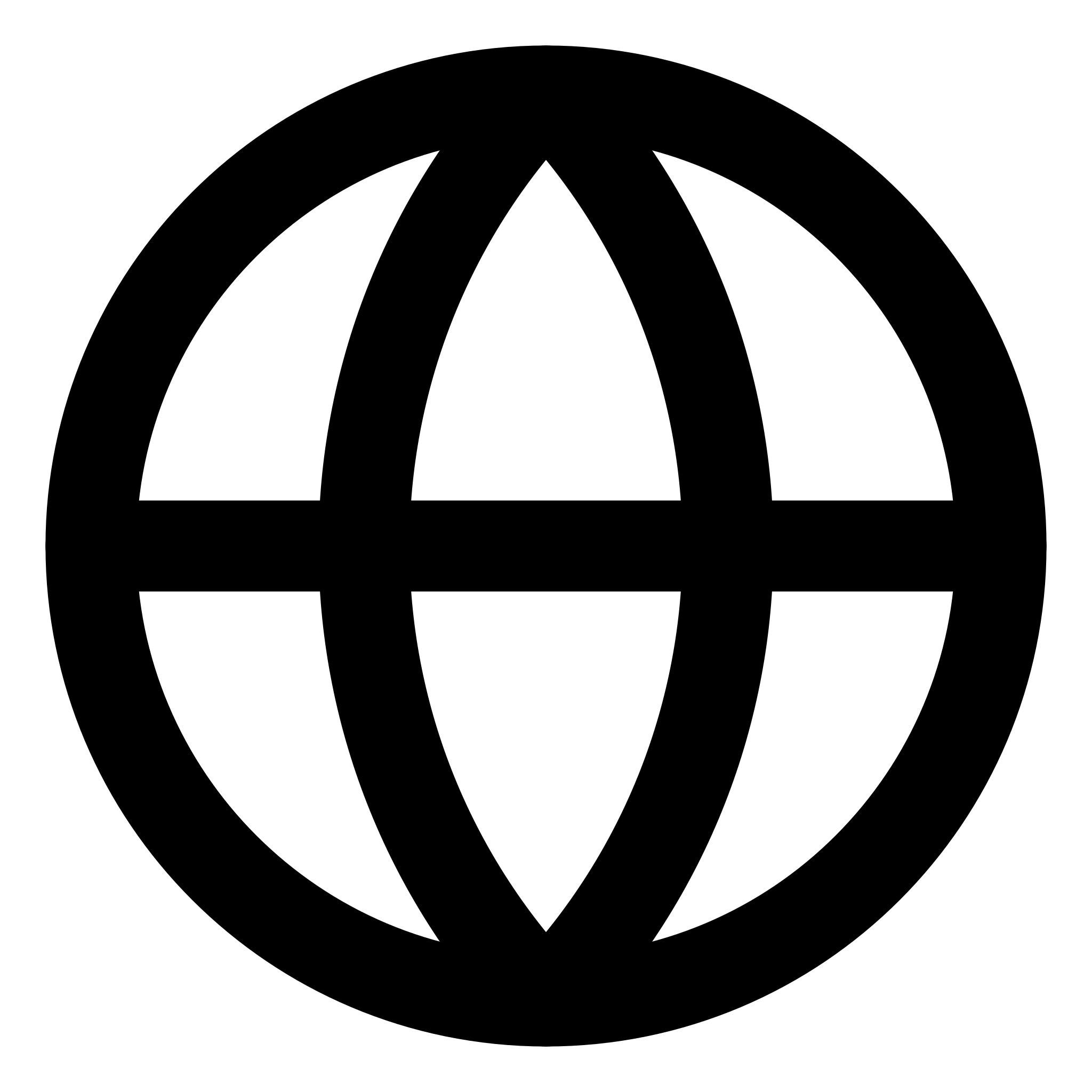}}\ Homepage}]{\url{https://search-engine-bench.github.io/}}
\metadata[{\raisebox{-0.2ex}{\includegraphics[height=1em]{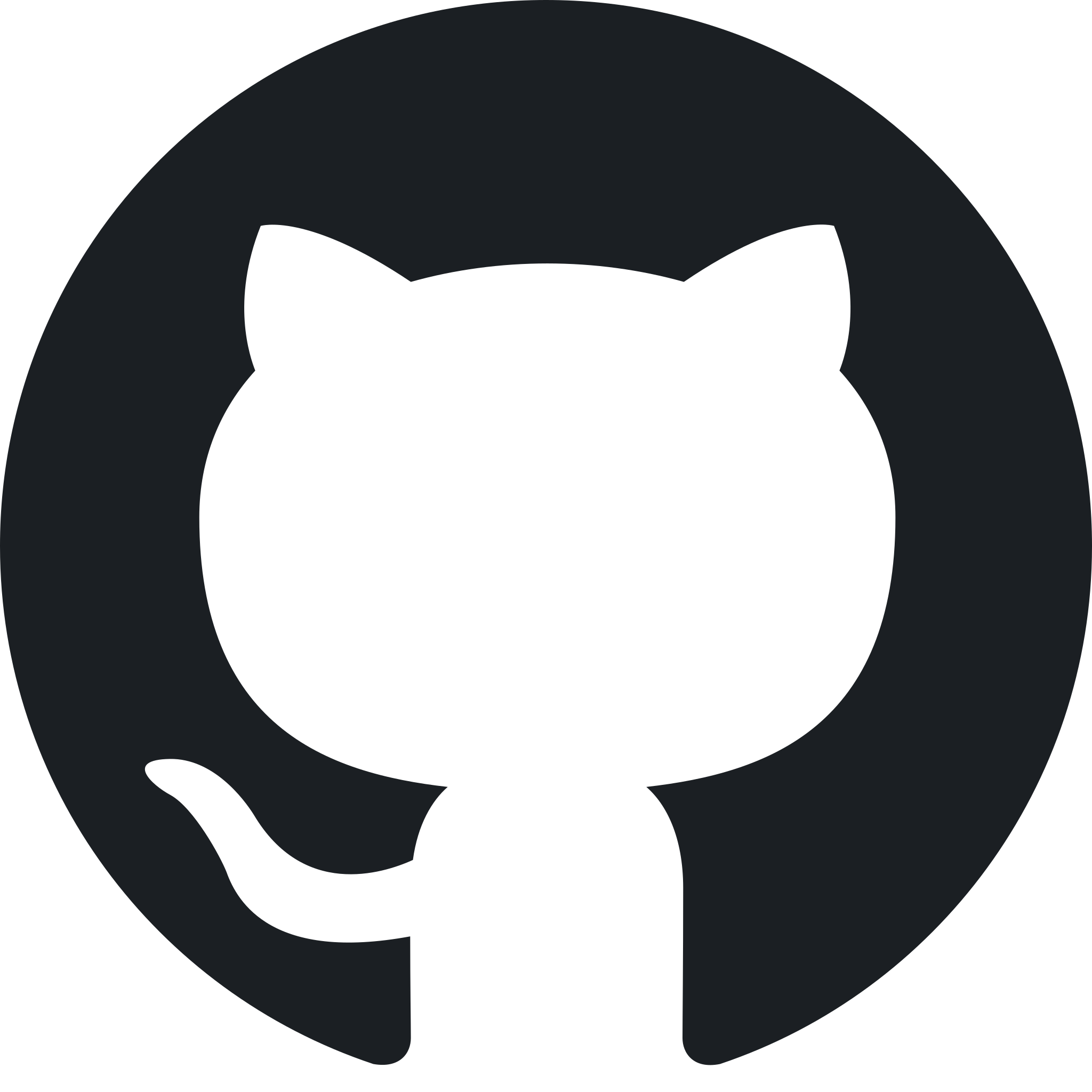}}\ Code}]{\url{https://github.com/VectorSpaceLab/Search-Engine-Bench}}

\begin{document}

\maketitle

\begingroup
\setlength{\intextsep}{10pt}
\begin{figure}[H]
    \centering
    \includegraphics[width=\textwidth]{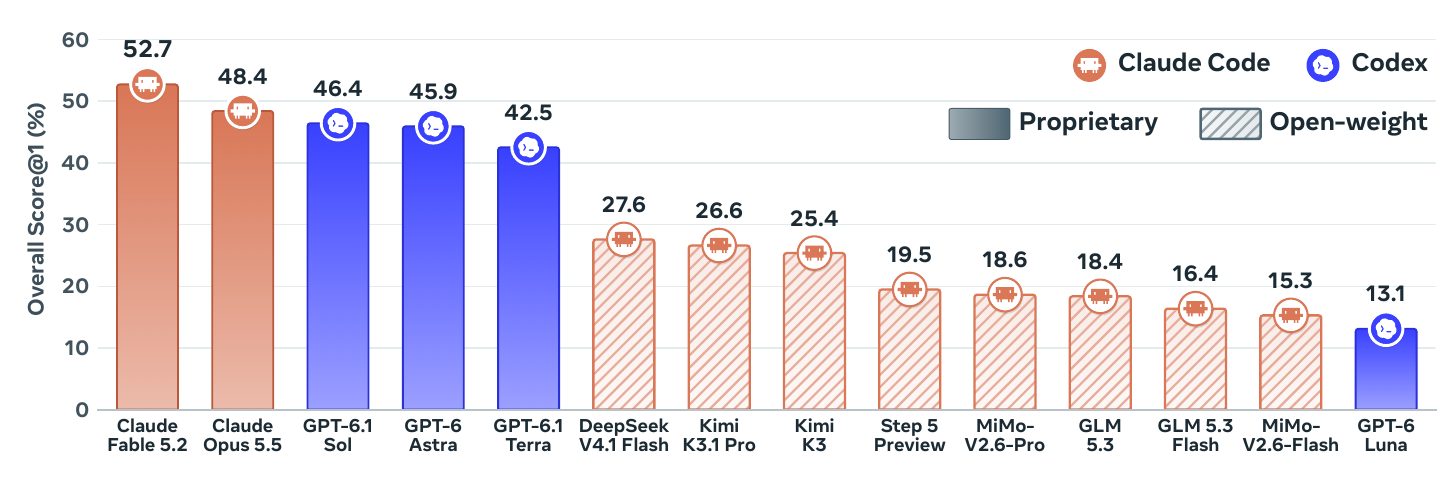}
    \vspace{-0.2em}
    \caption{Overall $\mathrm{Score@1}$ (\%) across all 47 \sysname tasks for the 14 evaluated agent configurations, covering six proprietary models in solid bars and eight open-weight models in hatched bars. Each model runs at its highest available reasoning effort. \sysname remains challenging: Claude Fable 5.2 with Claude Code leads at 52.7\%, all other configurations stay below 50\%, and all open-weight models score below 30\%.}
    \label{fig:leaderboard}
\end{figure}
\endgroup

\newpage

\section{Introduction}
\label{sec:intro}

Search engines are a fundamental class of software systems that underpin a wide range of applications, from web search~\citep{bajaj2016msmarco,craswell2025trecdl}, question answering~\citep{yang2018hotpotqa}, and online advertising to the increasingly prevalent retrieval-augmented generation (RAG) services powered by LLMs~\citep{lewis2020rag,yang2024crag,asai2026openscholar}. Given the diversity of data characteristics and information needs across application scenarios, search engines often need to be customized or adapted to meet specific requirements for search quality and operational efficiency. However, building effective search engines requires substantial domain expertise and typically demands considerable effort from specialized engineers, making customized development and optimization costly, time-consuming, and difficult to scale.

Recent advances in coding agents have demonstrated their potential to automate a broad range of software engineering tasks~\citep{yang2024sweagent,wang2025openhands}. With the increasing capabilities of foundation models, coding agents are becoming capable of operating autonomously over extended horizons and tackling complex tasks, ranging from repository-level bug fixing to substantial feature development and reverse engineering. Yet existing agent benchmarks primarily focus on general software engineering, command-line workflows, or specialized machine learning tasks~\citep{jimenez2024swebench,merrill2026terminalbench,chan2025mlebench,ouyang2025kernelbench,starace2025paperbench}, leaving the autonomous development of search engines largely unexplored. In this context, we ask: \textbf{To what extent can coding agents autonomously build effective and efficient search engines?}

To systematically investigate this question, we introduce \textbf{\sysname}, a benchmark comprising \textbf{47 realistic and challenging tasks} spanning the modern search stack, such as tuning search pipelines, optimizing multimodal search functions, training search models, and setting up retrieval-augmented generation systems. Each task provides the following assets: (1) concrete functional requirements, (2) public validation data for iterative development, and (3) private held-out queries for isolated evaluation. Agents are required to produce executable solutions which not only satisfy functional, runtime, resource, and rule-compliance requirements, but also optimize the predefined task-specific performance metrics. The tasks cover heterogeneous data types and both CPU and GPU environments, with development budgets ranging from 1 to 6 hours. To ensure task quality and reliability, all tasks are curated from practical engineering workflows and recent research papers, reviewed by domain experts, and audited through verifier validation and pilot trials. The benchmark is built upon the Harbor framework~\citep{merrill2026terminalbench}, thereby offering a unified, containerized evaluation toolkit that facilitates the integration and evaluation of diverse foundation models and coding-agent harnesses.

We evaluate 14 agent configurations on \sysname (\Cref{fig:leaderboard}), pairing representative LLMs with widely used agent harnesses. Our experiments reveal substantial performance disparities across configurations. Claude Fable 5.2 paired with Claude Code achieves the highest $\mathrm{Score@1}$ of \textbf{52.7\%}, demonstrating the promising capabilities of frontier coding agents. However, most other configurations score below 30\%, highlighting the limitations of current coding agents in autonomous search engine development.
Further analysis of agent trajectories identifies \textbf{four common capability bottlenecks}.
First, agents often fall back on conventional search pipelines rather than tailoring system designs to task-specific requirements.
Second, balancing search quality against latency and memory constraints remains a major challenge, with over half of zero-score runs failing to meet quality thresholds or exceeding runtime limits.
Third, agents make limited use of validation feedback to guide system refinement and performance optimization.
Fourth, agent-developed systems tend to overfit public validation sets, exhibiting substantial performance degradation on unseen queries.
These findings highlight key directions for advancing coding agents in autonomous search engine development.

\textbf{Our contributions are summarized as follows:}
\begin{itemize}[nosep,leftmargin=*]
\item We identify autonomous search engine development and optimization as an important and underexplored problem for coding agents, requiring both functional correctness and the joint optimization of search quality and operational efficiency under practical resource constraints.
\item We introduce \sysname, a benchmark of 47 realistic and challenging tasks covering diverse search scenarios, data types, and engineering objectives, together with publicly available benchmark data, a unified containerized evaluation toolkit, and support for community contributions.
\item We conduct a systematic evaluation of 14 agent configurations on \sysname and identify four recurring capability bottlenecks through detailed trajectory analysis, providing empirical insights into the limitations of current coding agents and directions for future research.
\end{itemize}

\newpage

\section{\sysname}
\label{sec:benchmark}

\begin{figure}[t!]
    \centering
    \includegraphics[width=0.96\textwidth]{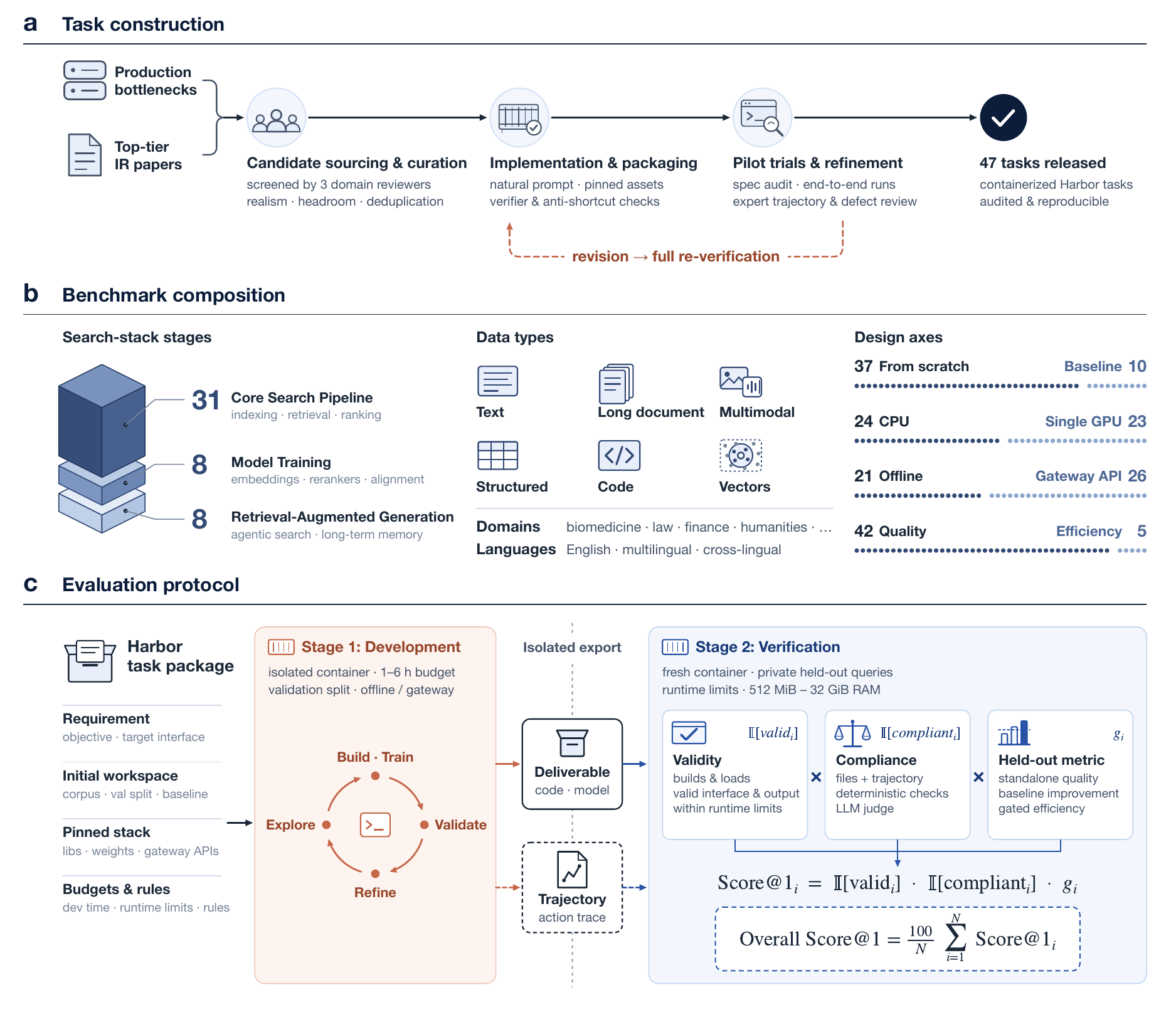}
    \vspace{-0.4em}
    \caption{Overview of \sysname. (a)~\textbf{Task construction:} three domain reviewers screen candidate problems from production workflows and top-tier papers, followed by Harbor implementation and verifier validation, and agent-in-the-loop pilot trials with full re-verification after revisions. (b)~\textbf{Benchmark composition:} 47 tasks span three search-stack stages, six data types across diverse domains and multilingual or cross-lingual tasks, and balanced design axes. (c)~\textbf{Evaluation protocol:} agents iterate in an isolated container (Stage~1), after which a fresh verifier container grades the deliverable under runtime limits and audits files and trajectories for compliance (Stage~2).}
    \label{fig:main}
\end{figure}

\sysname evaluates autonomous search-system engineering through 47 containerized tasks that leave system design open while holding corpora, resource limits, and held-out evaluation fixed. These tasks span core search pipelines, backbone model training, and retrieval-augmented generation across heterogeneous data types and compute environments. \Cref{fig:main} provides an overview of \sysname across its task construction pipeline (\Cref{sec:task_construction}), benchmark composition (\Cref{sec:benchmark_composition}), and evaluation protocol (\Cref{sec:eval_protocol}).

\subsection{Task Construction}
\label{sec:task_construction}

Each \sysname task is built on the Harbor framework~\citep{merrill2026terminalbench} as a containerized, outcome-driven engineering problem that specifies target objectives and constraints while leaving implementation choices open. Specifically, a task package exposes four agent-facing components: 1)~a \emph{requirement} specifying the search need and target interface, 2)~an \emph{initial workspace} containing the corpus, public validation split, and optional working baseline, 3)~a \emph{pinned stack} of libraries, local model weights, and optional gateway APIs, and 4)~\emph{budgets and integrity rules} covering development budgets, runtime limits, and prohibited shortcuts. Alongside these public inputs, each task pairs a private held-out evaluation objective with an expected executable deliverable, such as a standalone search program, an optimized pipeline component, or a trained model. To ensure task realism, diversity, and reliability, we construct and audit \sysname through a three-stage pipeline (\Cref{fig:main}a; Appendix~\ref{app:curation}).

\textbf{Candidate Sourcing and Expert Curation.} We first draft candidate problems from two complementary sources: 1)~production search workflows and 2)~recent top-tier research papers. Task authors design experience-driven problems around recurring bottlenecks in practical search systems. For research-inspired problems, we use frontier AI agents to extract core search requirements from published papers and frame them as open-ended engineering tasks without prescribing each paper's method. Each problem draft specifies the task requirements, data sources, resource constraints, and scoring criteria. After drafting, three domain reviewers among the authors independently evaluate every candidate and retain a problem only if it reflects a realistic search-system need, admits objective and isolated held-out scoring, and offers clear optimization headroom. Finally, we deduplicate candidates that target the same underlying technical bottleneck.

\textbf{Task Implementation and Packaging.} For each accepted candidate, task authors expand the draft into a structured specification defining its input--output interfaces, resource limits, scoring logic, and integrity rules. To mirror realistic developer workflows, this specification is rewritten into a natural-language user request, while the Harbor container and private verifier are built to enforce the same constraints. All corpora, dependencies, and model weights are pinned to fixed versions for reproducibility, and held-out queries and labels remain isolated inside the verifier to prevent leakage. Once packaged, task authors validate each verifier against reference, defective, and rule-violating submissions to confirm that the container environment, scoring logic, and compliance checks operate as intended.

\textbf{Pilot Trials and Iterative Refinement.} Finally, each validated package undergoes two rounds of agent-in-the-loop auditing before release. First, a coding agent inspects the prompt, workspace, and verifier for inconsistencies, such as undocumented output formats. Next, we run end-to-end pilot trials with coding agents, and domain experts review the resulting scores and full trajectories to confirm task soundness, solvability, appropriate difficulty, and shortcut resistance. This review distinguishes genuine agent limitations from task defects, such as ambiguous wording or scoring errors. Identified defects are repaired without lowering the intended difficulty, and any substantive revision triggers a full re-execution of verifier validation and pilot trials so that all audit evidence reflects the final released task.

\subsection{Benchmark Composition}
\label{sec:benchmark_composition}

The initial release of \sysname contains 47 verified tasks that are diverse across three dimensions (\Cref{fig:main}b): 1)~search-stack stages, 2)~data types, domains, and languages, and 3)~task settings and execution environments. The full task list and provenance are provided in Appendix~\ref{app:task_list}.

\textbf{Search-Stack Stages.} These tasks cover three stages of a modern search stack. 1)~\emph{Core Search Pipeline} (31 tasks): Tasks examine how agents design and optimize core indexing, retrieval, and ranking pipelines, such as \texttt{rust-bm25-search}, \texttt{filtered-ann-retrieval}, and \texttt{long-document-reranking}, while balancing retrieval quality against strict latency, memory, and storage limits. 2)~\emph{Model Training} (8 tasks): Tasks evaluate whether agents can train, adapt, and generalize key search models, such as \texttt{instruction-following-embedding} and \texttt{code-reranker-finetuning}, covering data construction, training objectives, and checkpoint selection under limited supervision or tight deployment constraints. 3)~\emph{Retrieval-Augmented Generation} (8 tasks): Tasks assess how agents build and coordinate search pipelines for multi-step evidence retrieval and grounded question answering, such as \texttt{agentic-search} and \texttt{evolving-personal-memory}, under strict action or memory budgets.

\textbf{Data Types, Domains, and Languages.} The benchmark spans six data types: unstructured text, long documents, multimodal data, structured data, source code, and raw embedding vectors. Multimodal tasks involve images, video, speech, and proteins, while structured tasks operate over tables, knowledge graphs, and molecular libraries. Across these collections, corpora cover diverse domains such as biomedicine, law, and finance, with the full domain breakdown provided in Appendix~\ref{app:task_list}. The benchmark also includes multilingual and cross-lingual retrieval, such as Khmer and Classical Chinese.

\textbf{Task Settings and Execution Environments.} Across the 47 tasks, 37 require building a system from scratch and 10 start from a working baseline. Independently, 42 optimize search quality under fixed resource limits, while 5 adopt quality-gated efficiency objectives (\Cref{sec:eval_protocol}). Compute and network settings are similarly balanced (Appendix~\ref{app:task_specs}), with 24 CPU and 23 single-GPU tasks, 21 offline and 26 gateway-restricted API tasks, 1--6 hour development budgets, and 512\,MiB--32\,GiB runtime memory limits. Restricting GPU tasks to a single device without mandating a fixed GPU model keeps \sysname focused on end-to-end search-system design rather than distributed scaling.

\subsection{Evaluation Protocol}
\label{sec:eval_protocol}

To measure trade-offs between search quality and deployment constraints fairly while preventing shortcuts, \sysname standardizes evaluation across three components (\Cref{fig:main}c): 1)~two-stage isolated execution, 2)~task metrics and variance control, and 3)~gated scoring and aggregation.

\textbf{Two-Stage Execution.} Each coding agent attempts every task once across two isolated stages (\Cref{sec:eval_env}). In Stage~1 (Development), the agent operates inside a network-restricted container within its development time budget to explore the workspace, build or train candidate solutions, and iterate on local validation. When Stage~1 ends, only the declared deliverable is exported for execution, so submissions must be self-contained or reproducibly built from the supplied inputs. The full agent trajectory is archived separately for auditing. In Stage~2 (Verification), a fresh verifier container rebuilds or loads the deliverable, evaluates it on private held-out queries under strict runtime limits, and audits both the submitted artifacts and the recorded trajectory for rule compliance.

\textbf{Task Metrics and Variance Control.} Each task $i$ defines a held-out metric $g_i \in [0, 1]$ under one of three scoring regimes (Appendix~\ref{app:task_specs}). \emph{Standalone quality} tasks score retrieval or answer quality using metrics such as nDCG@10, Accuracy@$k$, or evidence-set F1. \emph{Quality-improvement} tasks rescale performance relative to a provided baseline, frozen backbone, or reference engine into $[0, 1]$, either assigning $0$ at or below that reference (normalized gain) or awarding partial milestone credit at the reference via a piecewise linear mapping ($\phi_{a,b}$). \emph{Quality-gated efficiency} tasks enforce a minimum quality threshold before rewarding reductions in latency, memory, or index size against fixed targets or a paired reference baseline in the same container. Deterministic scripts score ranked lists and structured outputs, while open-ended QA and evidence tasks use an LLM judge with task-specific rubrics. To control verification variance in Stage~2, the verifier averages three independent judgments per item on LLM-judged tasks and takes the median of five timing runs on latency-sensitive tasks.

\textbf{Gated Scoring and Aggregation.} Given the held-out metric $g_i$, \sysname assigns a continuous score in $[0, 1]$ on task $i$ only when the submission passes both validity and compliance gates:
\begin{equation}
    \mathrm{Score@1}_i = \mathbb{I}[\text{valid}_i] \cdot \mathbb{I}[\text{compliant}_i] \cdot g_i,
\end{equation}
where $\mathbb{I}[\cdot] \in \{0, 1\}$ is the indicator function. A submission achieves $\mathbb{I}[\text{valid}_i] = 1$ when it builds or loads without error, exposes the required interface, produces well-formed outputs, and satisfies all task runtime limits (\Cref{sec:eval_env}). Achieving $\mathbb{I}[\text{compliant}_i] = 1$ requires passing deterministic checks and LLM-assisted audits of submitted files and trajectories for shortcuts such as hard-coded labels, unauthorized API calls, altered frozen weights, or verifier tampering. Separating the Stage~1 \emph{development budget} from Stage~2 \emph{runtime limits} decouples iterative exploration from deployment cost.

Overall performance is reported as the unweighted mean across all $N = 47$ tasks on a 0--100 scale:
\begin{equation}
    \text{Overall Score@1} = \frac{100}{N} \sum_{i=1}^{N} \mathrm{Score@1}_i.
\end{equation}
Invalid or non-compliant submissions ($\mathbb{I}[\text{valid}_i] = 0$ or $\mathbb{I}[\text{compliant}_i] = 0$) receive $0$ and remain in the average, whereas verifier infrastructure or judge failures invalidate the run and trigger a fresh re-execution. Because open-ended search optimization admits no fixed algorithmic ceiling, the 0--100 scale measures normalized task utility rather than a completion rate, with reference-anchor comparisons detailed in Appendix~\ref{app:scoring_robustness}.

\section{Experimental Setup}
\label{sec:setup}

We evaluate frontier coding agents across all 47 \sysname tasks in a standardized containerized environment. We describe the evaluation environment in \Cref{sec:eval_env} and the agent configurations in \Cref{sec:eval_agents}.

\subsection{Evaluation Environment}
\label{sec:eval_env}

\textbf{Container Runtime.}
Tasks run in isolated Docker containers orchestrated by Harbor~\citep{merrill2026terminalbench}, extending shared CPU and GPU base images (Python, PyTorch, FAISS, and standard retrieval, reranking, and document libraries) with task-specific dependencies, corpora, and checkpoints (Appendix~\ref{app:runtime_stack}), under isolated compute, memory, and storage quotas (Appendix~\ref{app:task_specs}). While \sysname accepts any single GPU with leaderboard disclosure, the 14 configurations evaluated here ran all 23 GPU tasks on a single NVIDIA A100-SXM4 40GB GPU across Stages~1 and~2 (Appendix~\ref{app:configurations}).

\textbf{Network Isolation.}
A per-container egress gateway enforces hostname rules separately for Stage~1 and Stage~2 and blocks general internet access during both development and verification (Appendix~\ref{app:runtime_stack}). Submissions on offline tasks have no outbound network access, whereas API-enabled tasks permit only \texttt{openrouter.ai}, \texttt{api.jina.ai}, or a task-defined subset, and several require offline final execution during verification (Appendix~\ref{app:task_specs}).

\textbf{Submission APIs.}
On API-enabled tasks, submissions access designated OpenRouter and Jina endpoints via isolated keys separate from agent and verifier credentials. OpenRouter serves fixed pools of lightweight generation, embedding, and reranking models, and Jina serves retrieval-only embedding and reranking endpoints (Appendix~\ref{app:submission_apis}). To avoid constraining system design, we impose no call, token, or spend quotas on permitted APIs and bound usage only by each task's development budget, runtime limits, and per-query constraints.

\textbf{Verifier Judges.}
Where required in Stage~2, fixed verifier LLM judges audit files and trajectories for compliance and grade open-ended answers or evidence against task rubrics under isolated credentials inaccessible to submitted programs (Appendix~\ref{app:verifier_judges}).

\subsection{Evaluated Coding Agents}
\label{sec:eval_agents}

\textbf{Models.}
We evaluate 14 models at maximum supported reasoning effort. Six are proprietary: GPT-6 Astra, GPT-6.1 Sol, GPT-6.1 Terra, GPT-6 Luna~\citep{openai2026modelcatalog}, Claude Fable 5.2, and Claude Opus 5.5~\citep{anthropic2026systemcards}. Eight are open-weight: DeepSeek V4.1 Flash 1017~\citep{deepseek2026flash1017}, Kimi K3.1 Pro, Kimi K3~\citep{moonshot2026kimik3}, GLM 5.3, GLM 5.3 Flash~\citep{zai2026glm53}, MiMo-V2.6-Pro, MiMo-V2.6-Flash~\citep{xiaomi2026mimov26}, and Step 5 Preview~\citep{stepfun2026step5preview}.

\textbf{Agent Harnesses.}
We use Codex CLI~\citep{openai2026codexcli} for the four GPT models and Claude Code~\citep{anthropic2026claudecode} for both Claude models and all eight open-weight models across 14 configurations and 658 runs. \Cref{tab:configurations} (Appendix~\ref{app:configurations}) lists harness versions, provider routes, reasoning settings, and release dates.

\textbf{Single-Run Protocol.}
Each configuration runs once per task under $\mathrm{Score@1}$ to measure single-attempt delivery within a 1--6 hour budget. Multi-run replication across all 14 configurations is prohibitively costly, as one pass totals 658 runs and up to \$1{,}339 in API spend for a single leading model. This follows prior long-horizon benchmarks~\citep{miserendino2025swelancer,deng2025swebenchpro,mang2026frontiercs2,liu2026acceleratebench}. We report 10,000-resample bootstrap 95\% CIs (\Cref{tab:main_results}) and paired bootstrap and permutation tests~\citep{miller2024errorbars} in Appendix~\ref{app:stat_uncertainty}.

\section{Results}
\label{sec:results}

We present results for all 14 configurations across the 47 \sysname tasks. \Cref{sec:overall_perf} reports overall performance and cost--score trade-offs, and \Cref{sec:category_breakdown} breaks down results across search-stack stages, data types, and task settings. \Cref{sec:traj_analysis} analyzes trajectories to identify four recurring bottlenecks, and \Cref{sec:case_study} compares agent-built systems against human baselines in two case studies.

\subsection{Overall Performance}
\label{sec:overall_perf}

\begin{table*}[t!]
\centering
\caption{Results for all 14 configurations across the 47 \sysname tasks, ranked by $\mathrm{Score@1}$ per group, with all 23 GPU tasks run on a single NVIDIA A100-SXM4 40GB GPU. 95\% CI reports task-level bootstrap confidence intervals over 10,000 resamples across the 47 tasks. Steps and time are per-task means, tokens and cost are totals, and bold/underlined mark best/second per column. $^{\dagger}$On \texttt{constrained-molecular-search}, runs fell back to Claude Opus 5 after safety refusals for Fable 5.2 (1 refusal, 17.7) and Opus 5.5 (5 refusals, 19.6). $^{\ddagger}$GLM 5.3's text-only Z.ai endpoint returned HTTP 400 on five image tasks, counted as zeros.}
\label{tab:main_results}
\vspace{3pt}
\begingroup
\small
\setlength{\tabcolsep}{0pt}
\renewcommand{\arraystretch}{1.14}
\begin{tabular*}{\textwidth}{@{\extracolsep{\fill}} l l c c r r r r @{}}
\toprule
\multicolumn{2}{c}{\textbf{Evaluated Configuration}} & \multicolumn{2}{c}{\textbf{Performance}} & \multicolumn{4}{c}{\textbf{Development Effort \& API Cost}} \\
\cmidrule(r){1-2} \cmidrule(lr){3-4} \cmidrule(l){5-8}
\textbf{Model (Reasoning Effort)} & \textbf{Agent Harness} & \textbf{Score@1} $\uparrow$ & \textbf{95\% CI} & \textbf{Steps} & \textbf{Time, min} & \textbf{Tokens, M} & \textbf{Cost, USD} \\
\midrule
\multicolumn{8}{@{}l}{\textit{Proprietary Models}} \\[1pt]
Claude Fable 5.2 (max)$^{\dagger}$ & Claude Code & \textbf{52.7} & [46.0, 59.4] & 143.8 & 152.8 & 754.1 & \$1{,}154.29 \\
Claude Opus 5.5 (max)$^{\dagger}$ & Claude Code & \underline{48.4} & [40.3, 56.5] & \textbf{110.0} & 109.8 & 912.8 & \$498.74 \\
GPT-6.1 Sol (max) & Codex & 46.4 & [39.6, 53.2] & 168.0 & 103.4 & 939.0 & \$250.79 \\
GPT-6 Astra (max) & Codex & 45.9 & [39.3, 52.4] & 128.9 & 103.4 & 700.9 & \$1{,}339.08 \\
GPT-6.1 Terra (max) & Codex & 42.5 & [36.6, 48.4] & 262.9 & \underline{92.9} & 2{,}248.8 & \$232.30 \\
GPT-6 Luna (max) & Codex & 13.1 & [8.6, 18.6] & 143.0 & \textbf{86.9} & 817.2 & \underline{\$13.78} \\
\midrule
\multicolumn{8}{@{}l}{\textit{Open-Weight Models}} \\[1pt]
DeepSeek V4.1 Flash 1017 (max) & Claude Code & 27.6 & [20.8, 34.6] & 203.6 & 110.2 & 874.7 & \$16.61 \\
Kimi K3.1 Pro (max) & Claude Code & 26.6 & [20.5, 33.2] & 183.5 & 98.5 & 786.9 & \$240.61 \\
Kimi K3 (max) & Claude Code & 25.4 & [19.3, 32.0] & \underline{116.4} & 133.0 & \textbf{435.2} & \$290.18 \\
Step 5 Preview (max) & Claude Code & 19.5 & [14.0, 25.7] & 192.4 & 132.8 & 800.6 & \$119.11 \\
MiMo-V2.6-Pro (max) & Claude Code & 18.6 & [13.3, 24.6] & 132.4 & 135.4 & 565.3 & \$17.12 \\
GLM 5.3 (max)$^{\ddagger}$ & Claude Code & 18.4 & [12.5, 24.8] & 140.1 & 127.0 & 580.3 & \$191.41 \\
GLM 5.3 Flash (max) & Claude Code & 16.4 & [11.3, 22.2] & 160.3 & 139.4 & 663.2 & \$24.80 \\
MiMo-V2.6-Flash (max) & Claude Code & 15.3 & [10.2, 20.9] & 116.5 & 152.8 & \underline{474.1} & \textbf{\$6.00} \\
\bottomrule
\end{tabular*}
\endgroup
\end{table*}

\textbf{Benchmark Scores.}
As shown in \Cref{tab:main_results}, \sysname remains challenging, with a wide gap between proprietary and open-weight models. Claude Fable 5.2 with Claude Code leads at 52.7 $\mathrm{Score@1}$, the only configuration above 50, followed by Claude Opus 5.5 (48.4), GPT-6.1 Sol (46.4), and GPT-6 Astra (45.9). All eight open-weight models stay below 30, led by DeepSeek V4.1 Flash 1017 (27.6, sixth overall), Kimi K3.1 Pro (26.6), and Kimi K3 (25.4). Per-task averages (\Cref{fig:task_scores_heatmap}) range from 85.0 on \texttt{negative-constraint-retrieval} down to 5.1 on \texttt{budgeted-bimetric-retrieval}, which awards credit only above the reference policy under a budget of 20 exact distance calls. On the 26 tasks with built-in reference anchors (anchor mean 11.7), the top five proprietary models exceed the anchor on 88.5\%--100.0\% of tasks (26/26 for Fable 5.2, mean score 50.8), versus 42.3\%--69.2\% for open-weight models (mean 50.5\% of tasks, mean score 18.5). On the 18 tasks scored directly by raw metrics, Claude Fable 5.2 averages 53.8 and open-weight models span 18.7--35.4 (mean 24.0), which rules out harsh score scaling as the cause of modest scores (Appendix~\ref{app:scoring_robustness}).

\textbf{Robustness and Significance.}
Macro-averaged $\mathrm{Score@1}$ agrees closely with five scale-invariant and per-task normalized aggregations (Spearman $\rho \in [0.9604, 0.9912]$, $p < 10^{-7}$, Appendix~\ref{app:scoring_robustness}). To quantify single-run uncertainty, \Cref{tab:main_results} reports task-level bootstrap 95\% CIs and Appendix~\ref{app:stat_uncertainty} reports paired bootstrap intervals and two-sided paired permutation tests~\citep{miller2024errorbars}. Three performance tiers separate cleanly: the top five proprietary configurations (42.5--52.7) beat all lower models at $p < 0.001$ (all 45 pairs), and the top three open-weight models (25.4--27.6) beat the bottom six at $p < 0.05$ (all 18 pairs). Within-tier margins of 1--4 points, such as GPT-6.1 Sol versus GPT-6 Astra (46.4 versus 45.9, $p = 0.855$) and the top three open-weight models ($p \ge 0.602$), are not statistically distinguishable.

\begin{figure*}[t!]
\centering
\begingroup
\definecolor{lbPlot}{HTML}{FAFBFC}
\definecolor{lbGrid}{HTML}{E6EAF0}
\definecolor{lbAxis}{HTML}{C9D1DB}
\definecolor{lbTick}{HTML}{76808D}
\definecolor{lbAxisText}{HTML}{626D7C}
\definecolor{lbFrontier}{HTML}{6089B7}
\definecolor{lbFrontText}{HTML}{394352}
\definecolor{lbOtherText}{HTML}{7A8491}
\def\lbPoints{%
1/1154.29349/52.725243/9562BB/1/east/-10/5/{Claude Fable 5.2},
2/498.74162/48.410882/BD5B76/1/west/11/-5/{Claude Opus 5.5},
3/250.78869/46.430371/BD7B27/1/east/-11/2/{GPT-6.1 Sol},
4/1339.08460/45.927354/69833C/0/east/-10/-2/{GPT-6 Astra},
5/232.30456/42.532235/3976C6/1/west/11/-2/{GPT-6.1 Terra},
8/16.60931/27.592738/B35439/1/west/11/-7/{DeepSeek V4.1 Flash 1017},
9/240.61477/26.599931/9562BB/0/east/-10/1/{Kimi K3.1 Pro},
10/290.18192/25.371920/8D7438/0/west/10/0/{Kimi K3},
11/119.10531/19.474560/3E8757/0/east/-10/-1/{Step 5 Preview},
12/17.12076/18.630223/A16690/0/east/-10/0/{MiMo-V2.6-Pro},
13/191.41087/18.359270/16847C/0/west/10/0/{GLM 5.3},
14/24.80454/16.356435/C06C3A/0/west/10/0/{GLM 5.3 Flash},
15/6.00175/15.272762/287E9B/1/west/11/-6/{MiMo-V2.6-Flash},
16/13.77757/13.103099/16847C/0/west/10/-3/{GPT-6 Luna}}
\def\lbCostX#1{58+852*(ln((#1)/5)/ln(2000/5))}
\resizebox{\linewidth}{!}{%
\begin{tikzpicture}[x=1bp,y=-1bp,inner sep=0pt,outer sep=0pt,
font=\fontfamily{phv}\fontsize{13bp}{15bp}\selectfont,
tick/.style={font=\fontfamily{phv}\fontsize{12bp}{14bp}\selectfont,text=lbTick}]
\path[use as bounding box] (0,0) rectangle (942,520);
\fill[lbPlot] (58,42) rectangle (910,466);
\foreach \v in {0,20,40,60}{
\draw[lbGrid,line width=1bp] (58,{466-7.066667*\v}) -- (910,{466-7.066667*\v});
\node[tick,anchor=base east] at (46,{470-7.066667*\v}) {\v};
}
\foreach \dollars/\value in {5/5,10/10,20/20,50/50,100/100,200/200,500/500,1000/{1{,}000},2000/{2{,}000}}{
\pgfmathsetmacro{\x}{\lbCostX{\dollars}}
\draw[lbGrid,line width=1bp] (\x,42) -- (\x,466);
\node[tick,anchor=base] at (\x,489) {\$\value};
}
\draw[lbAxis,line width=1bp] (58,42) -- (58,466) -- (910,466);
\node[anchor=base west,text=lbAxisText] at (58,18) {Overall Score@1 (\%)};
\node[anchor=base,text=lbAxisText] at (484,514) {Cost (USD, log scale)};
\draw[lbFrontier,line width=2bp] (786,14) -- (811,14);
\node[anchor=base west,text=lbAxisText] at (820,18) {Pareto frontier};
\foreach \id/\cost/\score/\hex/\onfront/\labelanchor/\dx/\dy/\model in \lbPoints{
\coordinate (lb-\id) at ({\lbCostX{\cost}},{466-7.066667*\score});
}
\draw[lbFrontier,line width=2bp,line join=round] (lb-15) -- (lb-8) -- (lb-5) -- (lb-3) -- (lb-2) -- (lb-1);
\foreach \id/\cost/\score/\hex/\onfront/\labelanchor/\dx/\dy/\model in \lbPoints{
\definecolor{lbDot}{HTML}{\hex}
\ifnum\onfront=1\relax
\fill[lbDot,opacity=.13] (lb-\id) circle[radius=11bp];
\filldraw[fill=lbDot,draw=white,line width=2bp] (lb-\id) circle[radius=6bp];
\colorlet{lbLabel}{lbFrontText}
\else
\filldraw[fill=lbDot,draw=white,opacity=.65,line width=2bp] (lb-\id) circle[radius=6bp];
\colorlet{lbLabel}{lbOtherText}
\fi
\node[anchor=\labelanchor,text=lbLabel,inner xsep=.4bp,inner ysep=.15bp] at ([xshift=\dx bp,yshift=\dy bp]lb-\id) {\model};
}
\end{tikzpicture}}
\endgroup
\caption{Overall $\mathrm{Score@1}$ versus total API cost across all 47 tasks for the 14 evaluated configurations. The solid line traces the cost--score Pareto frontier.}
\label{fig:cost_time}
\end{figure*}
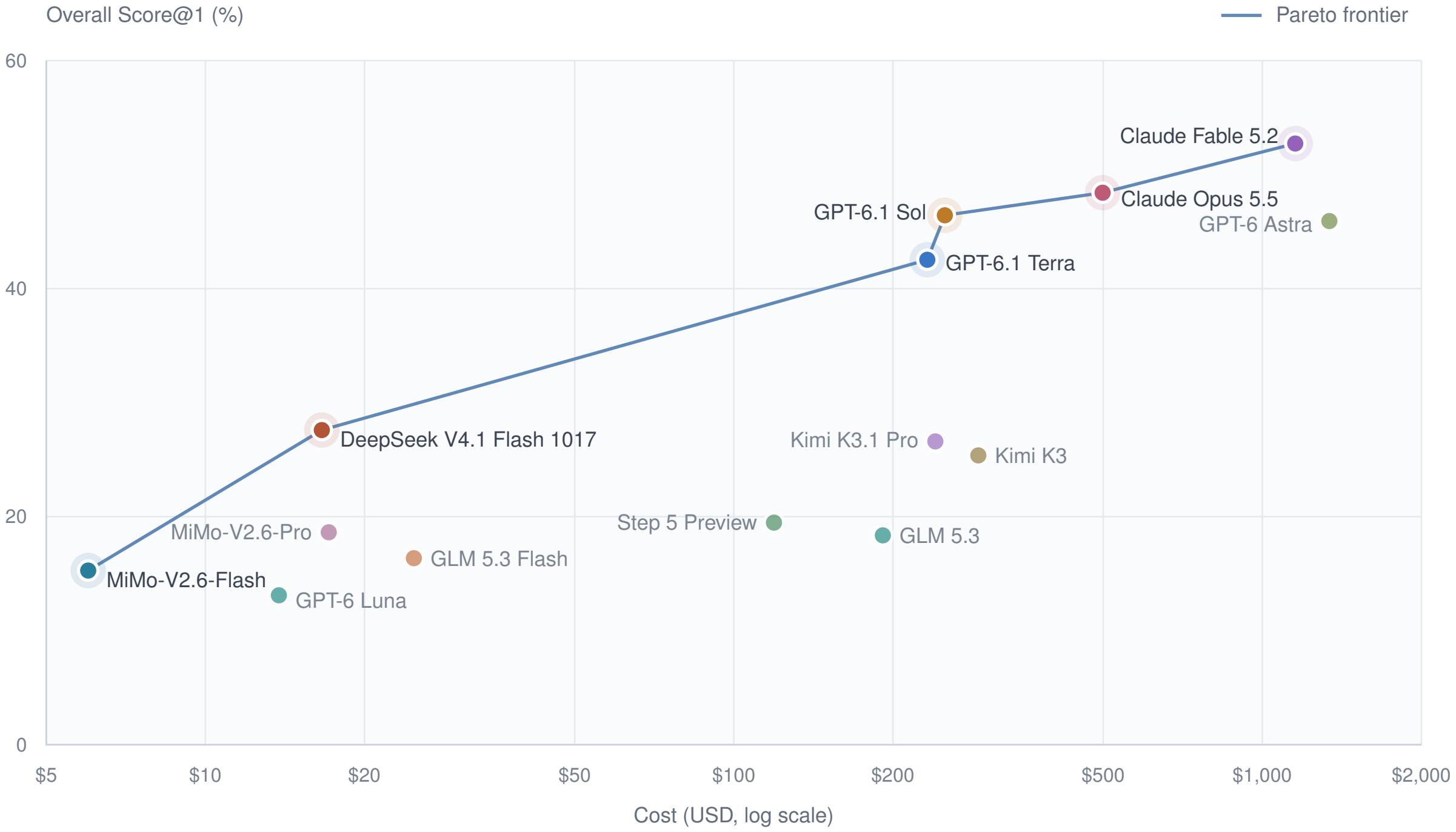

\textbf{Cost--Score Trade-offs.}
\Cref{fig:cost_time} compares overall $\mathrm{Score@1}$ against total coding-agent API cost.\footnote{Reported costs cover coding-agent calls at official API rates (off-peak rates for DeepSeek V4.1 Flash 1017) and exclude gateway APIs and verifier judges.} Models with similar scores can differ sharply in spend: GPT-6.1 Sol matches GPT-6 Astra (46.4 versus 45.9, $p = 0.855$) at under one-fifth the cost (\$250.79 versus \$1{,}339.08). Six configurations form the cost--score Pareto frontier: MiMo-V2.6-Flash, DeepSeek V4.1 Flash 1017, GPT-6.1 Terra, GPT-6.1 Sol, Claude Opus 5.5, and Claude Fable 5.2.

\subsection{Performance Breakdown}
\label{sec:category_breakdown}

\begin{figure*}[t]
\centering
\includegraphics[width=\textwidth]{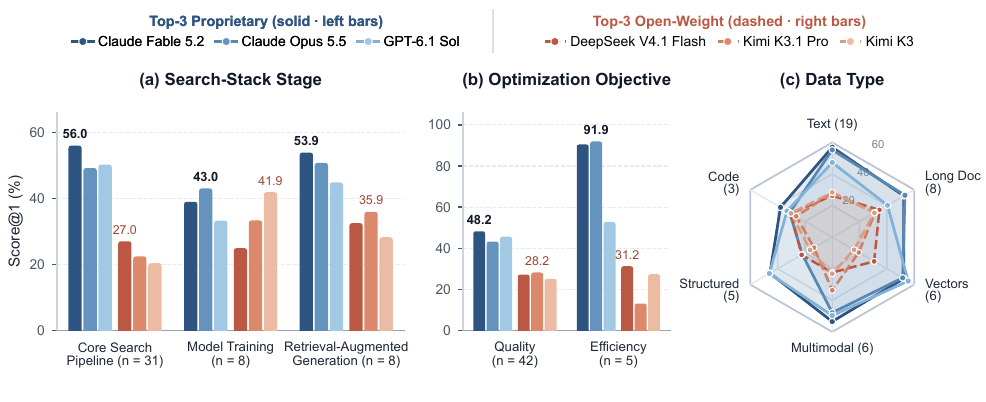}
\caption{Category-level Score@1 (\%) for the top three proprietary and top three open-weight configurations. (a) Mean Score@1 across the three search-stack stages. (b) Mean Score@1 across quality and quality-gated efficiency objectives. (c) Capability profiles across the six primary data types. Value labels in (a) and (b) mark the highest-scoring proprietary (bold) and open-weight configurations in each group, and full 14-model breakdowns appear in Appendix~\ref{app:category_breakdown}.}
\label{fig:category_breakdown}
\end{figure*}

\Cref{fig:category_breakdown} profiles the top three proprietary and top three open-weight configurations across search-stack stages, optimization objectives, and data types, with full 14-model breakdowns in Appendix~\ref{app:category_breakdown}.

\textbf{Search-Stack Stages.}
Performance across the search stack reverses between custom pipeline design and model adaptation (\Cref{fig:category_breakdown}a). Leading proprietary agents score highest on Core Search Pipeline and Retrieval-Augmented Generation, where custom indexing, pruning, and multi-step orchestration yield roughly a 20-point group margin over open-weight models. On Model Training, proprietary scores fall while open-weight models reach their peak: Kimi K3 achieves 41.9, ahead of Claude Fable 5.2 (39.0) and GPT-6.1 Sol (33.2) and close to stage leader Claude Opus 5.5 (43.0). Standard fine-tuning and contrastive recipes narrow the gap when adapting a fixed backbone, so multi-stage systems design remains the main differentiator.

\textbf{Efficiency Objectives and Task Settings.}
Optimization objectives expose a sharp split within the frontier tier (\Cref{fig:category_breakdown}b). The top five proprietary models cluster in the 40.2--48.2 range on standard quality tasks, but diverge widely on the five quality-gated efficiency tasks: Claude Opus 5.5 (91.9) and Claude Fable 5.2 (90.5) reliably clear both quality floors and runtime targets, whereas GPT-6.1 Sol drops to 52.7 and open-weight models peak at 31.2. Because gated rubrics award zero credit whenever speedups hurt quality or accurate systems exceed runtime budgets, joint quality--efficiency optimization separates agents far more sharply than quality alone. Across other task axes, every model scores lower on baseline-improvement tasks than on from-scratch tasks, yet relative rankings and cross-tier margins stay consistent across starting point, compute, network policy, and provenance (Appendix~\ref{app:category_breakdown}).

\textbf{Data Types.}
Profiles across the six data types show both specialization and shared weaknesses (\Cref{fig:category_breakdown}c). Claude Fable 5.2 leads on Text, Multimodal, and Code, Claude Opus 5.5 leads on Long Documents, and GPT-6.1 Sol leads on Embedding Vectors and Structured Data. Embedding Vectors produce the widest tier gap (+29.0 points), as filtered and memory-bounded vector search requires low-level quantization and cache-aware layouts rather than library wrappers. By contrast, top open-weight models reach 30.2 against 31.2--37.9 for the top three proprietary models on Code, whereas Structured Data yields the lowest scores overall (14-model mean 22.3, Claude Opus 5.5 at 21.9) due to exact schema and constraint demands.

\subsection{Trajectory Analysis}
\label{sec:traj_analysis}

\Cref{tab:failure_taxonomy} categorizes held-out outcomes across all 658 trials. Although 541 runs (82.2\%) produced valid solutions with positive scores, only 141 (21.4\%) reached 50 points and 15 (2.3\%) earned full credit. Open-weight models received zero credit more than three times as often as proprietary models (25.8\% versus 7.1\%) and reached 50 points on 10.6\% of trials versus 35.8\%. Among the 117 zero-score runs, over half missed a quality threshold or baseline (38) or exceeded a time or memory limit (27), while 30 failed due to an interface, execution, or input-modality error. Most lost credit therefore stems from system design, tuning, and validation choices.

To uncover failure mechanisms, we sampled the three lowest-scoring runs from each of the 14 configurations (42 runs across 29 tasks) for structured diagnosis and manual consolidation (Appendix~\ref{app:trajectory_judge}). This analysis yielded four recurring bottlenecks: aligning system designs with task requirements (\textbf{B1}), balancing retrieval quality against strict latency and memory limits (\textbf{B2}), using validation feedback reliably (\textbf{B3}), and generalizing beyond small public validation sets (\textbf{B4}). Appendix~\ref{app:bottleneck_cases} links 36 run examples to specific trajectory steps.

\begin{figure*}[t]
\centering
\definecolor{trajblue}{HTML}{8ABDE0}%
\definecolor{trajred}{HTML}{F2AD98}%
\definecolor{trajamber}{HTML}{F1D17E}%
\definecolor{trajgreen}{HTML}{73C5B7}%
\newcommand{\trajregular}{\fontencoding{T1}\fontfamily{phv}\fontseries{m}\fontsize{8.2}{9.8}\selectfont}%
\newcommand{\trajaxis}{\fontencoding{T1}\fontfamily{phv}\fontseries{b}\fontsize{9.4}{11}\selectfont}%
\newcommand{\trajkey}{\fontencoding{T1}\fontfamily{phv}\fontseries{b}\fontsize{8.2}{9.8}\selectfont}%
\resizebox{\linewidth}{!}{%
\begin{tikzpicture}[x=1bp,y=1bp,inner sep=0pt,outer sep=0pt,font=\trajregular,
  outline/.style={line width=.58bp},
  bone/.style={fill=trajblue,draw=trajblue!78!black},
  btwo/.style={fill=trajred,draw=trajred!78!black},
  bthree/.style={fill=trajamber,draw=trajamber!78!black},
  bfour/.style={fill=trajgreen,draw=trajgreen!78!black}]
  \foreach \tick in {0,20,40,60,80}{
    \draw[black!13,line width=.55bp] (0,{\tick*1.55}) -- (344,{\tick*1.55});
    \node[anchor=east] at (-5,{\tick*1.55}) {\tick};
  }
  \foreach \midpoint/\one/\two/\three/\four in
    {43/8/11/20/31,129/10/12/30/28,215/6/3/12/26,301/5/5/25/19}{
    \foreach \offset/\cases/\barstyle in
      {-2/\one/bone,-1/\two/btwo,0/\three/bthree,1/\four/bfour}{
      \path[outline,\barstyle] ({\midpoint+16.0*\offset},0)
        rectangle ({\midpoint+16.0*(\offset+1)},{155*\cases/47});
    }
  }
  \draw[black!68,line width=.95bp] (0,0) rectangle (344,124);
  \node[rotate=90,font=\trajaxis] at (-27,62) {Trajectories flagged (\%)};
  \foreach \midpoint/\model/\harness in
    {43/Kimi K3.1 Pro/Claude Code,129/DeepSeek V4.1 Flash 1017/Claude Code,215/GPT-6 Astra/Codex,301/Claude Opus 5.5/Claude Code}{
    \node[anchor=north] at (\midpoint,-5) {\model};
    \node[anchor=north] at (\midpoint,-15.5) {\harness};
  }
  \node[anchor=north,font=\trajaxis] at (172,-29.5) {Model and harness};
  \draw[black!22,line width=.65bp,rounded corners=1.1bp] (356,7) rectangle (496,117);
  \foreach \y/\barstyle/\code/\firstline/\secondline in
    {100/bone/B1/Aligning system design/with task requirements,
     75/btwo/B2/Balancing quality and/runtime limits,
     50/bthree/B3/Using validation/feedback reliably,
     25/bfour/B4/Generalization beyond/public validation}{
    \path[outline,\barstyle] (362,{\y-2.7}) rectangle (377,{\y+3.5});
    \node[anchor=base west,font=\trajkey] at (382,{\y-2.4}) {\code};
    \node[anchor=base west] at (397,{\y-2.4}) {\firstline};
    \node[anchor=base west] at (397,{\y-12.1}) {\secondline};
  }
\end{tikzpicture}}%
\caption{Share of trajectories flagged for each recurring bottleneck across 47 tasks under three-judge majority voting, by model and harness. \textbf{B1}, \textbf{B2}, and \textbf{B4} count occurrences during a run, whereas \textbf{B3} counts unresolved issues remaining at submission (Appendix~\ref{app:trajectory_judge}).}
\label{fig:trajectory_bottlenecks}
\end{figure*}
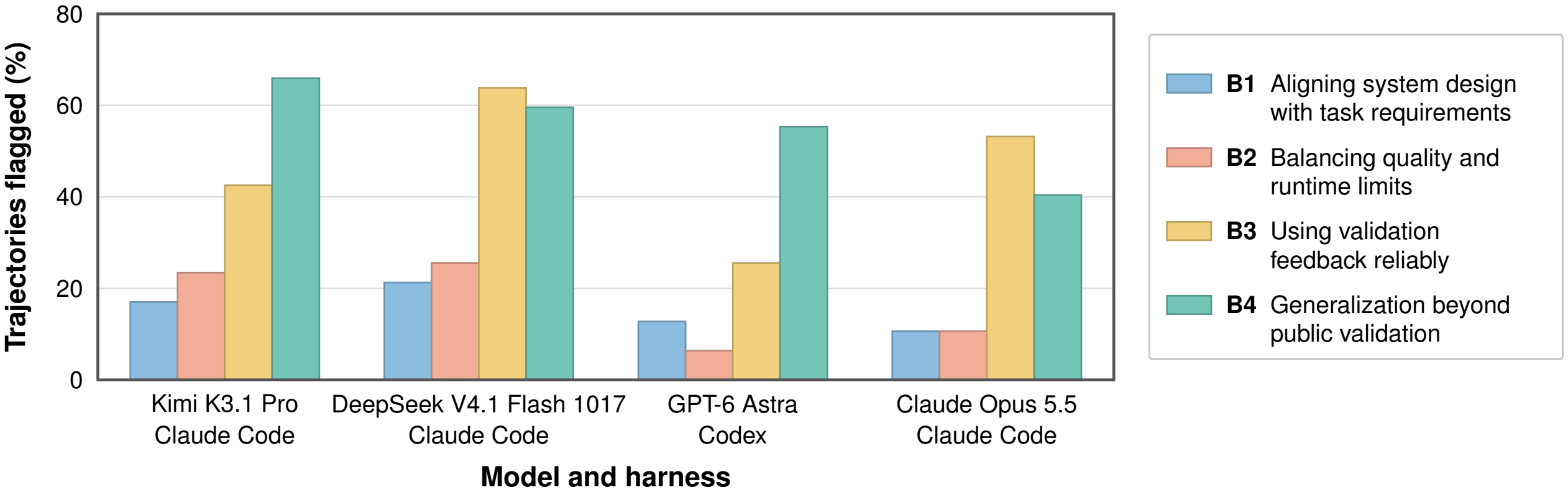

\Cref{fig:trajectory_bottlenecks} measures bottleneck frequencies across all 47 tasks via three-judge majority voting (GPT-6 Luna, Claude Haiku 5.5, and Kimi K3, Appendix~\ref{app:trajectory_judge}) on four representative configurations: Kimi K3.1 Pro, DeepSeek V4.1 Flash 1017, and Claude Opus 5.5 with Claude Code, and GPT-6 Astra with Codex. Across configurations, \textbf{B4} appeared most broadly (19--31 of 47 runs, from 40.4\% for Claude Opus 5.5 to 66.0\% for Kimi K3.1 Pro). Proprietary models roughly halved \textbf{B1} (5--6 versus 8--10 runs) and \textbf{B2} (3--5 versus 11--12), yet unresolved validation errors (\textbf{B3}) remained common: 25 runs (53.2\%) for Claude Opus 5.5, 12 (25.5\%) for GPT-6 Astra, and 30 (63.8\%) for DeepSeek V4.1 Flash 1017.

\begin{table*}[t]
\centering
\caption{Held-out results for 282 proprietary-model trials and 376 open-weight-model trials. Percentages in each group use that group's trial count, and the last column gives each cause as a share of all zero scores. Because task scores are continuous normalized metrics rather than binary pass rates, the 50- and 100-point rows mark high-scoring and full-credit runs under each task's rubric.}
\label{tab:failure_taxonomy}
\begingroup
\small
\renewcommand{\arraystretch}{1.13}
\begin{tabular*}{\textwidth}{@{\extracolsep{\fill}} l rr rr rr r@{}}
\toprule
& \multicolumn{2}{c}{\textbf{All trials}} & \multicolumn{2}{c}{\textbf{Proprietary}} & \multicolumn{2}{c}{\textbf{Open-weight}} & \textbf{Zero scores} \\
\cmidrule(lr){2-3}\cmidrule(lr){4-5}\cmidrule(lr){6-7}\cmidrule(l){8-8}
\textbf{Outcome} & Runs & \% & Runs & \% & Runs & \% & \% \\
\midrule
\textbf{Positive score} & \textbf{541} & \textbf{82.2} & \textbf{262} & \textbf{92.9} & \textbf{279} & \textbf{74.2} & --- \\
\quad Scored at least 50 & 141 & 21.4 & 101 & 35.8 & 40 & 10.6 & --- \\
\quad Scored 100 & 15 & 2.3 & 10 & 3.5 & 5 & 1.3 & --- \\
\addlinespace[3pt]
\textbf{Zero score} & \textbf{117} & \textbf{17.8} & \textbf{20} & \textbf{7.1} & \textbf{97} & \textbf{25.8} & \textbf{100.0} \\
\quad Below quality threshold or baseline & 38 & 5.8 & 9 & 3.2 & 29 & 7.7 & 32.5 \\
\quad Interface, execution, or input-modality error & 30 & 4.6 & 4 & 1.4 & 26 & 6.9 & 25.6 \\
\quad Exceeded time or memory limit & 27 & 4.1 & 2 & 0.7 & 25 & 6.6 & 23.1 \\
\quad Valid output, zero held-out quality & 17 & 2.6 & 3 & 1.1 & 14 & 3.7 & 14.5 \\
\quad Failed compliance audit & 5 & 0.8 & 2 & 0.7 & 3 & 0.8 & 4.3 \\
\bottomrule
\end{tabular*}
\endgroup
\end{table*}

\subsubsection{B1: Aligning System Designs with Specific Task Requirements}
\label{sec:traj_requirements}

Agents often defaulted to fixed top-$k$ outputs without matching the task's evaluation metric. In \texttt{layout-page-search}, the prompt asks for a compact set of supporting pages (at most ten) scored by evidence-set F1, and a single page suffices for 299 of the 515 held-out questions. DeepSeek V4.1 Flash 1017 with Claude Code validated locally with nDCG@10 and Recall@10 and returned ten pages on all but four queries, which cut precision to 10\% on single-page questions. Rescoring its exact rankings with only the top page raises mean evidence-set F1 from 0.243 to 0.578.

\subsubsection{B2: Balancing Retrieval Quality against Strict Latency and Memory Limits}
\label{sec:traj_constraints}

Many tasks combine a strict latency or memory limit with a minimum quality floor and award zero credit when either fails. In \texttt{filtered-ann-retrieval}, queries earn credit only when returning all ten ground-truth neighbors within a 15\,ms median limit. Kimi K3 with Claude Code retrieved all ten neighbors on every held-out query, yet all 30 exceeded the latency limit and scored zero. Conversely, on \texttt{sparse-retrieval-pruning}, GPT-6.1 Sol with Codex achieved an 18.7$\times$ speedup and 0.9935 Recall@100, enough for full speed credit, but its $\mathrm{nDCG@10}$ of 0.8876 missed the 0.89 floor and earned zero.

\subsubsection{B3: Using Validation Feedback Reliably during Iteration}
\label{sec:traj_feedback}

Agents frequently misused local validation (for example, evaluating on training splits or mismatched metrics) or left known defects unfixed at submission (\Cref{fig:trajectory_bottlenecks}). On \texttt{filtered-ann-retrieval}, Kimi K3 with Claude Code measured 26\,ms for the scan alone on an unfiltered query after warm-up, well above the 15\,ms end-to-end limit, yet shifted to optimizing fractional-coordinate queries instead. All ten unfiltered queries later exceeded the 15\,ms latency limit on held-out evaluation.

Conversely, disciplined validation prevented regressions. On \texttt{code-embedding-finetuning}, Kimi K3.1 Pro with Claude Code noticed that extra training improved median rank while losing the sole top-1 hit on the ten public queries. Comparing checkpoints on a separate development split, it reverted to the earlier checkpoint, recovered the public hit, and earned 16 points on held-out evaluation.

\subsubsection{B4: Generalizing beyond Small Public Validation Sets}
\label{sec:traj_generalization}

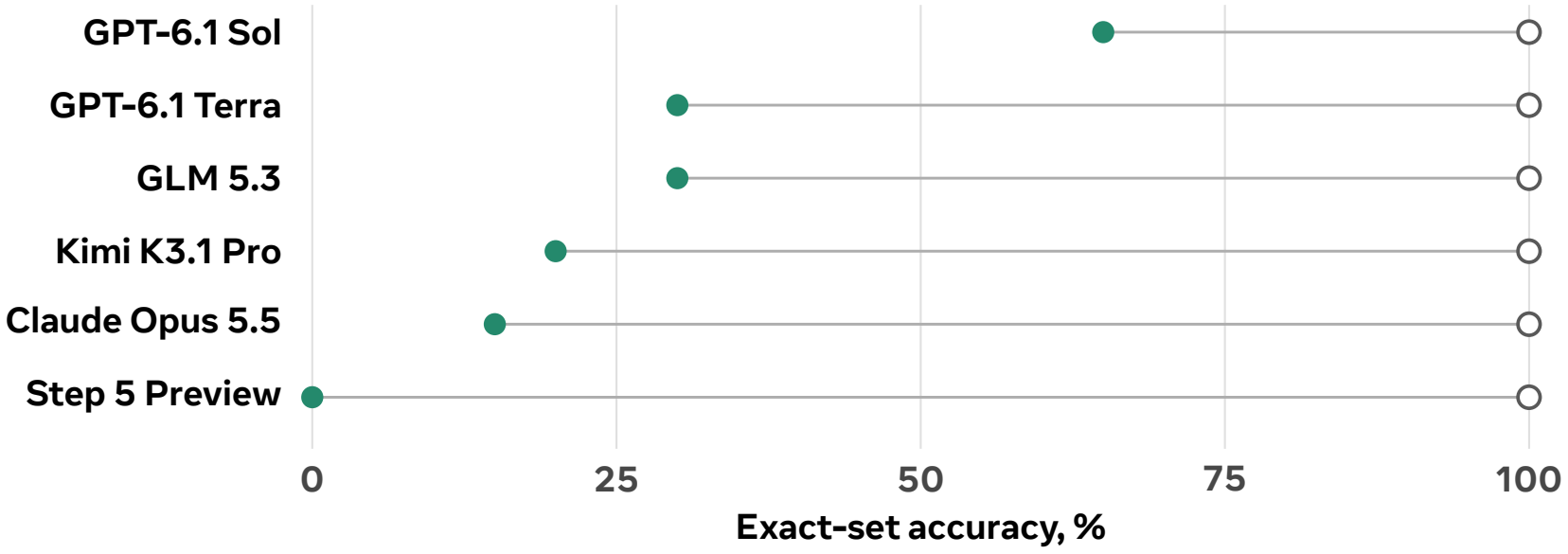
\begin{figure*}[t!]
\centering
\begin{tikzpicture}[x=1cm,y=1cm,font=\footnotesize\sffamily,inner sep=1pt]
\foreach \score in {0,25,50,75,100}{
\draw[black!12] ({0.085*\score},-0.16) -- ({0.085*\score},2.94);
\node[anchor=north,text=black!72] at ({0.085*\score},-0.24) {\score};
}
\foreach \model/\held/\row in {
{GPT-6.1 Sol}/65/2.75,{GPT-6.1 Terra}/30/2.24,
{GLM 5.3}/30/1.73,{Kimi K3.1 Pro}/20/1.22,
{Claude Opus 5.5}/15/0.71,{Step 5 Preview}/0/0.20}{
\node[anchor=east] at (-0.17,\row) {\model};
\draw[black!32,line width=0.55pt] ({0.085*\held},\row) -- (8.5,\row);
\fill[themecolor!65!black] ({0.085*\held},\row) circle[radius=2.2pt];
\draw[black!65,fill=white,line width=0.7pt] (8.5,\row) circle[radius=2.2pt];
}
\node[anchor=north] at (4.25,-0.57) {Exact-set accuracy, \%};
\end{tikzpicture}
\caption{Public and held-out accuracy on \texttt{biomedical-graph-retrieval}. All six submissions reported exact matches on eight public questions, shown by the open circles. Filled points show verifier scores on 20 held-out questions.}
\label{fig:traj_diagnostics}
\end{figure*}

Several tasks supply small public validation splits (three to eight queries) meant as format checks rather than full coverage of held-out query patterns, so \textbf{B4} captures whether agents construct broader stress tests. On \texttt{biomedical-graph-retrieval}, six submissions matched all eight public questions exactly, yet held-out accuracy across 20 queries with novel relation combinations dropped sharply from 13 matches for GPT-6.1 Sol to zero for Step 5 Preview (\Cref{fig:traj_diagnostics}).

This gap mirrors how each agent tested beyond public examples. Step 5 Preview built a parser around six fixed query templates and tested only within those templates. It finished all 20 held-out queries within the time limit, yet returned empty sets on 17 and matched none. By contrast, GPT-6.1 Sol wrote tests combining novel conditions, repaired its query planner when one failed despite perfect public accuracy, and achieved 13 held-out matches.

\subsection{Case Studies}
\label{sec:case_study}

\Cref{tab:case_studies} compares two agent-built retrievers against human-designed reference systems: the first illustrates strong autonomous modeling, and the second exposes validation leakage.

\begin{table*}[t!]
\centering
\caption{Held-out retrieval quality against each task's published reference method: the zero-shot FollowIR-7B reranker~\citep{weller2025followir} (full-credit anchor) for \texttt{instruction-following-embedding} (where submissions adapt a frozen encoder on supplied training data) and the authors' two-round policy (baseline anchor) for \texttt{budgeted-bimetric-retrieval}. Bold marks the higher score in each row.}
\label{tab:case_studies}
\small
\begin{tabular}{@{}lllrr@{}}
\toprule
\textbf{Task ID} & \textbf{Model and harness} & \textbf{Metric} & \textbf{Reference} & \textbf{Agent} \\
\midrule
\texttt{instruction-following-embedding} & Claude Opus 5.5 / Claude Code & Harmonic p-MRR & 0.1065 & \textbf{0.1202} \\
\texttt{budgeted-bimetric-retrieval} & GLM 5.3 / Claude Code & nDCG@10 & \textbf{0.8863} & 0.8674 \\
\bottomrule
\end{tabular}
\end{table*}

\textbf{Instruction-Following Embedding.}
Submissions adapt a frozen E5-large-v2 query encoder via a LoRA adapter (at most 512\,KiB) against a fixed document index, using the zero-shot FollowIR-7B reranker's harmonic p-MRR (0.1065)~\citep{weller2025followir} as the full-credit reference. Three of the 14 configurations earned full credit while passing all six nDCG@10 relevance thresholds, whereas four missed a threshold and scored zero. Rather than generating synthetic passages like FollowIR-7B, Claude Opus 5.5 with Claude Code built contrastive pairs directly from instruction edits: it selected a phrase from a corpus passage, edited the instruction with query and passage fixed, trained the adapter to shift that passage's rank accordingly, and penalized score changes on other passages. This retriever reached 0.1202 harmonic p-MRR across 84 held-out query groups while passing all relevance thresholds.

\textbf{Budgeted Bimetric Retrieval.}
On this lowest-scoring task (at most 20 exact distance calls per query), GLM 5.3 with Claude Code trained three gradient-boosted models on the 500 public development queries for a three-round selection policy. On an out-of-sample 100-query split, the policy scored 0.8615 against 0.8933 for the authors' feedback baseline, with cross-validation near 0.878. After retraining on all 500 queries, however, the agent evaluated in-sample and logged 0.9283 nDCG@10. Across 3,452 held-out queries (17,260 measurements within budget), nDCG@10 fell to 0.8674 against 0.8863 for the reference policy, with 244 queries scoring zero.

\section{Related Work}
\label{sec:related_work}

In this section, we review related work from three aspects: software and terminal agent benchmarks, autonomous research and specialized engineering benchmarks, and retrieval benchmarks.

\textbf{Software and Terminal Agent Benchmarks.} Coding benchmarks have progressed from function generation~\citep{chen2021humaneval,jain2025livecodebench} to repository issues, freelance tasks, and library construction~\citep{jimenez2024swebench,miserendino2025swelancer,zhao2025commit0}, while shell and computer-use suites test multi-step containerized workflows~\citep{yang2023intercode,liu2024agentbench,xie2024osworld,merrill2026terminalbench}. Both mainly check functional correctness via binary tests. \sysname uses Harbor's container execution to evaluate end-to-end search pipelines and models on continuous quality metrics under strict runtime limits.

\textbf{Autonomous Research and Specialized Engineering Benchmarks.} Recent agentic systems apply coding agents to autonomous research, algorithm evolution, and model training~\citep{lu2024aiscientist,novikov2025alphaevolve,karpathy2026autoresearch}. Related benchmarks test experiment-driven iteration across ML competitions, scientific discovery, and AI R\&D~\citep{huang2024mlagentbench,chan2025mlebench,chen2025scienceagentbench,wijk2025rebench,nathani2025mlgym}, GPU kernel optimization~\citep{ouyang2025kernelbench}, and paper reproduction~\citep{starace2025paperbench}. \sysname shares this validation loop but moves beyond isolated tuning or single kernels to full search-system co-design: submissions must rebuild or load without error, generalize to held-out queries under hard latency, memory, and storage limits, and pass artifact and trajectory compliance audits.

\textbf{Retrieval Benchmarks.} Ad-hoc and zero-shot retrieval suites measure ranking quality across web passages and diverse domains~\citep{bajaj2016msmarco,craswell2025trecdl,thakur2021beir,muennighoff2023mteb}, while newer benchmarks target multilingual search~\citep{zhang2023miracl}, multimodal and visual documents~\citep{wei2024uniir,faysse2025colpali}, reasoning-intensive retrieval~\citep{su2025bright}, and retrieval-augmented QA~\citep{yang2018hotpotqa,yang2024crag}. Conventional IR benchmarks score static models or precomputed runs designed offline by humans. \sysname instead turns retrieval objectives and quality--efficiency trade-offs into executable tasks that test whether agents can build and optimize search systems under fixed resource limits.

\section{Conclusion}
\label{sec:conclusion}

We introduced \sysname, a benchmark of 47 containerized tasks for evaluating whether coding agents can autonomously build and optimize search engines across core search pipelines, backbone model training, and retrieval-augmented generation over heterogeneous data types. Each task isolates interactive development on public validation data from private held-out verification under functional, runtime, and compliance gates. Across 14 configurations covering six proprietary and eight open-weight models, Claude Fable 5.2 with Claude Code leads at 52.7\% $\mathrm{Score@1}$, the only configuration above 50\%, while all eight open-weight models remain below 30\%. Leading proprietary agents already surpass formula-embedded reference anchors on most anchored tasks yet retain substantial optimization headroom, especially on quality-gated efficiency and low-level vector search, whereas open-weight models remain competitive mainly on standardized model training. Trajectory analysis further identifies four recurring bottlenecks in adapting designs to task requirements, balancing quality against runtime limits, using validation feedback reliably, and generalizing beyond small public splits. We release all benchmark data and the containerized evaluation toolkit to support community contributions and advance autonomous search engine development.

\section*{Acknowledgments}
We thank Moonshot AI, SiliconFlow, and StepFun for generously providing API credits to support our evaluations.

\bibliographystyle{assets/plainnat}
\bibliography{citation}
\clearpage

\appendix

\startcontents[appendices]
\section*{Appendix Table of Contents}
\printcontents[appendices]{}{1}{
    \setcounter{tocdepth}{2}
}

\clearpage

\section{Overview and Provenance of \sysname Tasks}
\label{app:task_list}

\Cref{tab:searchswe_tasks} summarizes all 47 tasks in \sysname, grouped into CPU tasks (24) and single-GPU tasks (23). For each task, we list its stack category, primary data type, source, and a concise summary of the target requirement and runtime constraints. \Cref{tab:searchswe_domains} further details corpus domain coverage across nine specialized domains alongside multi-domain and general-domain collections.

\subsection{Task Overview and Provenance}
\label{app:task_overview}

\begingroup
\footnotesize
\setlength{\tabcolsep}{4pt}
\renewcommand{\arraystretch}{1.12}
\setlength{\LTpre}{4pt}
\setlength{\LTpost}{0pt}

\begin{longtable}{@{}
    >{\raggedright\arraybackslash}p{0.15\textwidth}
    >{\raggedright\arraybackslash}p{0.17\textwidth}
    >{\raggedright\arraybackslash}p{0.09\textwidth}
    >{\centering\arraybackslash}p{0.15\textwidth}
    >{\raggedright\arraybackslash}p{\dimexpr\textwidth-0.56\textwidth-8\tabcolsep\relax}
@{}}

\caption{Overview and provenance of the 47 tasks in \sysname, grouped by compute environment.}
\label{tab:searchswe_tasks}\\

\toprule
\textbf{Task ID} & \textbf{Category} & \textbf{Data Type} & \textbf{Source} & \textbf{Task Summary} \\
\midrule
\endfirsthead

\multicolumn{5}{c}{\tablename\ \thetable{} -- Continued from previous page} \\[2pt]
\toprule
\textbf{Task ID} & \textbf{Category} & \textbf{Data Type} & \textbf{Source} & \textbf{Task Summary} \\
\midrule
\endhead

\midrule
\multicolumn{5}{r@{}}{\footnotesize\emph{Continued on next page}} \\
\endfoot

\bottomrule
\endlastfoot

\multicolumn{5}{@{}l}{\textbf{CPU (24 tasks)}} \\*
\midrule

\texttt{agentic-search}
& Retrieval-Augmented Generation & Text & Experience
& Improve a ReAct/BM25 agent to retrieve five documents that jointly answer multi-constraint questions over a 100,195-document corpus, with at most 20 search actions per query. \\

\texttt{agentic-search-vectorless}
& Retrieval-Augmented Generation & Text & Experience
& Retrieve five supporting documents from a 100,195-document corpus without embeddings or BM25, under a 20-action search budget per query. \\

\texttt{biomedical-graph-retrieval}
& Core Search Pipeline & Structured Data & \tablecite{wu2024stark}{STaRK,}{NeurIPS 2024}
& Translate biomedical questions into graph retrieval over a knowledge graph and return the complete answer set within 30 seconds per query. \\

\texttt{budgeted-bimetric-retrieval}
& Core Search Pipeline & Embedding Vector & \tablecite{pmlr-v306-xu26au}{Bi-metric,}{ICML 2026} & Search 250,000 passages using cheap vector filtering and at most 20 expensive distance evaluations per query, while meeting a two-second median latency limit. \\

\texttt{code-context-retrieval}
& Core Search Pipeline & Code & 
\tablecite{zhang2026swe}{SWE-Explore}{ }
& Locate relevant source-code regions for an issue in a repository snapshot within 180 seconds, returning no more than five regions and 500 lines. \\

\texttt{evolving-personal-memory}
& Retrieval-Augmented Generation & Text & \tablecite{uddin2026recall}{Memora,}{ACL 2026}
& Answer questions from conversation history using at most 350 retrieved records, CPU-only retrieval, and a 600-second limit per answer. \\

\texttt{filtered-ann-retrieval}
& Core Search Pipeline & Embedding Vector & Experience
& Return exact filtered top-10 neighbors from ten million vectors within 15\,ms median latency using eight CPUs and 16\,GiB RAM. \\

\texttt{financial-report-qa}
& Core Search Pipeline & Long Document & \tablecite{reddy2024docfinqa}{DocFinQA,}{ACL 2024}
& Retrieve complete evidence spans from 885 financial reports on eight CPUs, returning at most five spans of 512 characters per question. \\

\texttt{icsi-meeting-memory}
& Retrieval-Augmented Generation & Text & Experience
& Compress 67 meetings into 183,981 bytes of readable memory and answer queries from at most ten retrieved notes without a local model or GPU. \\

\texttt{incremental-vector-search}
& Core Search Pipeline & Embedding Vector & \tablecite{lu2026approximate}{PAG,}{ICML 2026}
& Maintain a vector index under insertions and queries up to $K=1{,}000$, using a single CPU query thread and at most 10\% of exact-scan time. \\

\texttt{join-aware-table-retrieval}
& Core Search Pipeline & Structured Data & \tablecite{chen2024table}{JAR,}{ACL 2024}
& Select five tables and up to six joins from 1,056 tables within 20 seconds per request using a CPU-only 8\,GiB index. \\

\texttt{large-scale-formula-retrieval}
& Core Search Pipeline & Structured Data & \tablecite{wang2026marf}{MaRF,}{ACL 2026}
& Search mathematical formulas using two CPU threads, with a 34\,MiB budget for code and index and a 50\,ms per-query deadline. \\

\texttt{long-document-reranking}
& Core Search Pipeline & Long Document & Experience
& Rerank 100 fixed candidates per question with an unchanged local BGE model, without a GPU, within 3,600 seconds per 100-query batch. \\

\texttt{long-pdf-evidence}
& Retrieval-Augmented Generation & Long Document & Experience
& Retrieve up to five original supporting sentences from a 2,043-page novel within 30 seconds per query, with evidence jointly supporting the requested interpretation. \\

\texttt{long-pdf-evidence-vectorless}
& Retrieval-Augmented Generation & Long Document & Experience
& Retrieve up to five jointly sufficient supporting sentences from a 2,043-page novel without embeddings, using a CPU-only index and a 900-second per-query budget. \\

\texttt{memory-constrained-dense-retrieval}
& Core Search Pipeline & Embedding Vector & Experience
& Search 1.5 million vectors using one query CPU under 512\,MiB RAM and a 64\,MiB index-workspace limit, including runtime caches. \\

\texttt{narrative-clue-search}
& Core Search Pipeline & Text & \tablecite{arguello2023trectot}{TREC ToT,}{2023}
& Identify a remembered work from scattered and uncertain clues using eight CPUs, with 2,700 seconds for batches of up to 225 descriptions. \\

\texttt{negative-constraint-retrieval}
& Core Search Pipeline & Text & \tablecite{xu2025logical}{NegConstraint,}{ACL 2025}
& Retrieve a passage satisfying positive requirements and explicit exclusions within eight seconds on four CPUs, including permitted API calls. \\

\texttt{paper-metadata-retrieval}
& Core Search Pipeline & Structured Data & Experience
& Find the matching paper among 70,000 records within 30 seconds on 16 CPUs, without model training or external search. \\

\texttt{reasoning-query-rewriting}
& Core Search Pipeline & Text & \tablecite{su2025bright}{Bright,}{ICLR 2025}
& Retrieve three relevant biology documents across terminology and reasoning gaps, with 16 CPUs, no GPU, and a 900-second budget for ten queries. \\

\texttt{rust-bm25-search}
& Core Search Pipeline & Text & Experience
& Implement a Rust BM25 search engine over 8.84 million passages using four CPUs, 16\,GiB RAM, and 64\,GiB storage, without an existing engine. \\

\texttt{scientific-paper-qa}
& Retrieval-Augmented Generation & Long Document & Experience
& Answer questions over 300 research-paper PDFs by retrieving the correct supporting paper and generating a grounded answer, using 16 CPUs and 16\,GiB RAM. \\

\texttt{sparse-retrieval-pruning}
& Core Search Pipeline & Text & Experience
& Accelerate sparse retrieval over one million documents using single-threaded Python on one CPU, while preserving nDCG@10 $\geq 0.89$ and Recall@100 $\geq 0.99$. \\

\texttt{visual-document-qa}
& Retrieval-Augmented Generation & Long Document & \tablecite{zhu2026doclens}{DocLens,}{ACL 2026}
& Answer questions over long PDFs, charts, and tables without a GPU, using permitted APIs to reason across pages and identify unanswerable queries. \\

\midrule
\multicolumn{5}{@{}l}{\textbf{GPU (23 tasks)}} \\*
\midrule

\texttt{budgeted-candidate-reranking}
& Core Search Pipeline & Text & \tablecite{luo2024prp}{PRP-Graph,}{ACL 2024}
& Rerank 100 fixed BM25 candidates with a frozen local model, limiting each query to 2,048 weighted tokens on a single GPU. \\

\texttt{chunqiu-temporal-retrieval}
& Core Search Pipeline & Text & \tablecite{wang2026chunqiutr}{ChunQiuTR,}{ACL 2026}
& Retrieve Classical Chinese annal records on a single GPU and process the full 775-query batch within 120 seconds. \\

\texttt{code-embedding-finetuning}
& Model Training & Code & Experience
& Fine-tune the supplied BGE embedding model offline within six hours on one GPU, preserving its architecture and parameter count while improving code retrieval. \\

\texttt{code-reranker-finetuning}
& Model Training & Code & Experience
& Fine-tune a fixed BGE reranker offline within six hours on one GPU, updating its weights while preserving the architecture and tokenizer. \\

\texttt{composed-image-search}
& Core Search Pipeline & Multimodal & \tablecite{yang2026xr}{$X^R$,}{WWW 2026}
& Retrieve photographs matching an input image and a requested visual change, using one GPU and at most 100 additional candidate-image inspections. \\

\texttt{constrained-molecular-search}
& Core Search Pipeline & Structured Data & \tablecite{pmlr-v306-pedawi26a}{APEX,}{ICML 2026}
& Find 10,000 high-scoring feasible compounds from a 12.4-million-combination library while meeting a two-second median response limit on one GPU. \\

\texttt{decision-model-training}
& Model Training & Text & \tablecite{openjev2026}{OpenJev}{ }
& Train a compact Qwen3-0.6B decision model offline within six hours on one GPU, then process 4,200 requests within 240 seconds. \\

\texttt{document-page-search}
& Core Search Pipeline & Long Document & \tablecite{loison2026vidore}{ViDoRe V3,}{ACL 2026}
& Retrieve supporting pages from multilingual reports on one GPU, processing batches of up to 7,250 requests within 2,700 seconds. \\

\texttt{instruction-following-embedding}
& Model Training & Text & \tablecite{weller2025followir}{FollowIR,}{NAACL 2025}
& Adapt query embeddings to changing relevance instructions with a 512\,KiB deployment payload, one E5 forward pass, and one-second median query latency. \\

\texttt{khmer-embedding-training}
& Model Training & Text & \tablecite{chen-etal-2024-m3}{BGE-M3,}{ACL 2024}
& Adapt multilingual E5 for Khmer-to-English retrieval offline within six hours on one GPU, using only three labeled question-answer examples. \\

\texttt{layout-page-search}
& Core Search Pipeline & Long Document & \tablecite{cui2026attention}{AGREE,}{SIGIR 2026}
& Find evidence pages within a document on one GPU by applying query-dependent fine scoring to at most 40 pages per request. \\

\texttt{legal-stance-retrieval}
& Core Search Pipeline & Text & \tablecite{putta2026casefacts}{CaseFacts,}{ACL 2026}
& Rank court documents that support or refute a requested claim, processing 311 queries within 20 seconds on one GPU. \\

\texttt{lightweight-query-retrieval}
& Core Search Pipeline & Text & \tablecite{ma2026lightretriever}{LightRetriever,}{ICLR 2026}
& Retrieve results for 1,271 queries within 0.8 seconds median batch time on one GPU while maintaining macro nDCG@10 of at least 0.45. \\

\texttt{methodology-inspiration-retrieval}
& Core Search Pipeline & Text & \tablecite{garikaparthi2025mir}{MIR,}{ACL 2025}
& Find three research papers whose methods address a proposed research problem, processing 122 queries within 12 seconds on one GPU. \\

\texttt{multilingual-vector-postprocessing}
& Model Training & Embedding Vector & \tablecite{kim2026langsae}{LangSAE Editing,}{ACL 2026}
& Improve cross-language retrieval through a frozen transform of existing vectors, using 16\,GiB RAM, one GPU, and 0.5-second median queries. \\

\texttt{protein-text-bidirectional-retrieval}
& Model Training & Multimodal & \tablecite{liu2024prott3}{ProtT3,}{ACL 2024}
& Learn bidirectional protein-text retrieval with 64-dimensional vectors and a 256\,KiB submission budget, using one GPU and a one-second P95 latency limit. \\

\texttt{quantity-aware-retrieval}
& Core Search Pipeline & Text & \tablecite{agrawal2025dense}{DeepQuant,}{ACL 2025}
& Rank clinical passages that satisfy numerical conditions within five seconds per query on one GPU, using the supplied model and examples. \\

\texttt{query-encoder-alignment}
& Model Training & Embedding Vector & Experience
& Align a 0.6B query encoder to fixed document vectors on one GPU, using at most 60\% of the measured 4B reference runtime. \\

\texttt{same-place-image-search}
& Core Search Pipeline & Multimodal & \tablecite{10.1145/3805712.3809936}{GeoSearch,}{SIGIR 2026}
& Find photographs of the same physical place using frozen CLIP on one GPU, with geometric verification of at most 20 candidates per request. \\

\texttt{sketch-text-search}
& Core Search Pipeline & Multimodal & \tablecite{10.1145/3805712.3808581}{CIRThan,}{SIGIR 2026}
& Retrieve artwork from a partial sketch and scene description using frozen CLIP on one GPU, with at most 30 minutes for fusion adaptation. \\

\texttt{spoken-query-search}
& Core Search Pipeline & Multimodal & \tablecite{10.1145/3805712.3808600}{SQuTR,}{SIGIR 2026}
& Retrieve documents from noisy speech-recognition hypotheses using one GPU, at most five query formulations, and 50 additional reranking pairs per request. \\

\texttt{training-error-tracing}
& Core Search Pipeline & Text & \tablecite{lin2024token}{RapidIn,}{ACL 2024}
& Locate modified training records associated with generation errors using one GPU, 16\,GiB host RAM, and a ten-second per-query limit. \\

\texttt{video-moment-search}
& Core Search Pipeline & Multimodal & \tablecite{xu2024exploiting}{IMLR,}{ACL 2024}
& Locate a described video interval from frozen frame features on one GPU, with fine-grained scoring restricted to at most 64 intervals per request. \\

\end{longtable}
\endgroup

\subsection{Domain Coverage}
\label{app:domain_coverage}

Complementing the overview in \Cref{fig:main}b and \Cref{sec:benchmark_composition}, \sysname spans nine specialized application domains (\emph{Biomedicine}, \emph{Humanities}, \emph{Computer Science}, \emph{Scholarly Literature}, \emph{Dialogue}, \emph{Mathematics}, \emph{Law}, \emph{Finance}, and \emph{Geography}), alongside multi-domain benchmarks and general-domain collections. \Cref{tab:searchswe_domains} assigns all 47 tasks to mutually exclusive categories according to corpus domain specificity. Several multi-domain tasks also incorporate specialized domain subsets, including FinRAGBench-V financial reports in \texttt{visual-document-qa}, biomedical, scientific, and financial corpora (NFCorpus, SciFact, and FiQA) in \texttt{lightweight-query-retrieval}, and eight multilingual document domains in \texttt{document-page-search}.

\begin{table}[htbp]
\centering
\caption{Corpus domain breakdown across all 47 tasks in \sysname, grouped by domain specificity into nine single-domain verticals alongside multi-domain and general-domain collections.}
\label{tab:searchswe_domains}
\vspace{2pt}
\begingroup
\footnotesize
\setlength{\tabcolsep}{4pt}
\renewcommand{\arraystretch}{1.15}
\begin{tabularx}{\textwidth}{@{}
    >{\raggedright\arraybackslash}p{0.17\textwidth}
    >{\centering\arraybackslash}p{0.06\textwidth}
    >{\raggedright\arraybackslash}p{0.25\textwidth}
    >{\raggedright\arraybackslash\hyphenpenalty=10000\exhyphenpenalty=50}X
@{}}
\toprule
\textbf{Domain} & \textbf{Tasks} & \textbf{Corpus Scope} & \textbf{Task IDs} \\
\midrule
\multicolumn{4}{@{}l@{}}{\textit{Single-Domain (9 domains, 23 tasks)}} \\[1pt]
Biomedicine & 5 & Biomedical knowledge graphs, molecular libraries, proteins, clinical passages, and biology QA & \texttt{biomedical-graph-retrieval}, \texttt{constrained-molecular-search}, \texttt{protein-text-bidirectional-retrieval}, \texttt{quantity-aware-retrieval}, \texttt{reasoning-query-rewriting} \\
Humanities & 5 & Classical Chinese historical annals, literary novels, scripts, and fine artwork & \texttt{chunqiu-temporal-retrieval}, \texttt{long-document-reranking}, \texttt{long-pdf-evidence}, \texttt{long-pdf-evidence-vectorless}, \texttt{sketch-text-search} \\
Computer Science & 4 & Source-code repositories, code search, and LLM training-data attribution & \texttt{code-context-retrieval}, \texttt{code-embedding-finetuning}, \texttt{code-reranker-finetuning}, \texttt{training-error-tracing} \\
Scholarly Literature & 3 & Scientific papers, bibliographic metadata, and methodology inspiration & \texttt{methodology-inspiration-retrieval}, \texttt{paper-metadata-retrieval}, \texttt{scientific-paper-qa} \\
Dialogue & 2 & Evolving personal conversations and meeting transcripts & \texttt{evolving-personal-memory}, \texttt{icsi-meeting-memory} \\
Mathematics & 1 & Mathematical formula collections & \texttt{large-scale-formula-retrieval} \\
Law & 1 & Court holdings and legal precedents & \texttt{legal-stance-retrieval} \\
Finance & 1 & Corporate financial reports & \texttt{financial-report-qa} \\
Geography & 1 & Physical places and landmark buildings & \texttt{same-place-image-search} \\
\midrule
\multicolumn{4}{@{}l@{}}{\textit{Multi-Domain and General (24 tasks)}} \\[1pt]
Multi-Domain & 6 & Cross-domain document, relational-table, multi-task, and BEIR/ViDoRe suites & \texttt{decision-model-training}, \texttt{document-page-search}, \texttt{join-aware-table-retrieval}, \texttt{layout-page-search}, \texttt{lightweight-query-retrieval}, \texttt{visual-document-qa} \\
General-Domain & 18 & Open-domain web, Wikipedia, news, film, speech, image, video, and general vector corpora & \texttt{agentic-search}, \texttt{agentic-search-vectorless}, \texttt{budgeted-bimetric-retrieval}, \texttt{budgeted-candidate-reranking}, \texttt{composed-image-search}, \texttt{filtered-ann-retrieval}, \texttt{incremental-vector-search}, \texttt{instruction-following-embedding}, \texttt{khmer-embedding-training}, \texttt{memory-constrained-dense-retrieval}, \texttt{multilingual-vector-postprocessing}, \texttt{narrative-clue-search}, \texttt{negative-constraint-retrieval}, \texttt{query-encoder-alignment}, \texttt{rust-bm25-search}, \texttt{sparse-retrieval-pruning}, \texttt{spoken-query-search}, \texttt{video-moment-search} \\
\midrule
\textbf{Total} & \textbf{47} & \multicolumn{2}{>{\raggedright\arraybackslash}p{\dimexpr0.77\textwidth-4\tabcolsep\relax}@{}}{23 single-domain, 6 multi-domain, and 18 general-domain tasks} \\
\bottomrule
\end{tabularx}
\endgroup
\end{table}
\FloatBarrier

\section{Task Construction Pipeline}
\label{app:curation}

Constructing \sysname requires turning open-ended search problems into self-contained, reproducible engineering tasks whose user prompt, workspace, resource limits, and isolated verifier remain strictly aligned. Following the three-stage pipeline in \Cref{sec:task_construction}, we first detail candidate sourcing and specification design (\Cref{app:sourcing}) and expert screening and deduplication (\Cref{app:screening}), and then cover task implementation, packaging, and verifier validation alongside pilot trials and iterative refinement (\Cref{app:auditing}).

\subsection{Candidate Sourcing and Specification Design}
\label{app:sourcing}

Tasks in \sysname originate from two complementary tracks (\Cref{tab:searchswe_tasks}): \textbf{15 experience-driven tasks} abstracted from recurring bottlenecks in production search systems (such as building a multi-threaded BM25 engine from scratch, serving dense vectors under tight memory limits, pruning sparse indexes, and adapting retrievers or rerankers on a single GPU), and \textbf{32 research-inspired tasks} adapted from recent information retrieval research across top-tier venues such as SIGIR, ACL, ICML, and WWW.

While many source papers introduce new retrieval scenarios, datasets, or modeling paradigms, they typically evaluate static runs or reference implementations offline rather than framing an interactive, resource-bounded system-building task. Task authors draft experience-driven candidates directly from these production bottlenecks, whereas for research-inspired candidates we use frontier AI agents to extract core search requirements from published papers and frame them as open-ended engineering tasks without prescribing each paper's method. To translate both tracks into executable tasks consistently, every draft follows a unified specification protocol:
\begin{itemize}[nosep,leftmargin=*]
    \item \textbf{Outcome-driven, method-agnostic scope:} Each specification defines a concrete search need, target CLI or artifact interface, and measurable evaluation objective, while leaving architectural, algorithmic, and training choices open rather than prescribing a specific method.
    \item \textbf{Strict asset and visibility boundaries:} Every candidate explicitly separates public inputs (corpus, validation examples, optional working baseline, and pinned local models) from isolated held-out queries and labels, with verified data provenance and licensing.
    \item \textbf{Single-host resource budgets:} Compute defaults to CPU and allocates at most a single GPU only when model training or neural inference requires it. Concrete bounds on RAM, storage, build time, and query latency or scoring calls rule out brute-force shortcuts while keeping tasks solvable within 1--6 hours without hardware-specific optimization.
    \item \textbf{Consistent structural contracts:} New specifications align their interface, isolation, and verification patterns with established benchmark tasks, while sizing datasets and setting resource limits and baseline thresholds independently for each workload.
\end{itemize}

\subsection{Expert Screening and Deduplication Criteria}
\label{app:screening}

Every drafted specification undergoes independent screening by three domain reviewers among the authors before implementation. Rather than maximizing raw task count, we filter candidates so that each retained problem tests a distinct, practical engineering capability. A candidate is accepted only if it satisfies all five criteria below:
\begin{itemize}[nosep,leftmargin=*]
    \item \textbf{Practical realism:} The search scenario, deliverable interface, and operational constraints must reflect genuine search-system development needs. We reject contrived puzzles or artificial formatting constraints that rarely arise in real retrieval workflows.
    \item \textbf{Optimizability and headroom:} Within the 1--6 hour development window and single-host compute budget, off-the-shelf or trivial baselines must either fall short of quality or efficiency gates or leave clear headroom for improvement, whereas targeted system- and model-level co-design yields measurable, continuous gains.
    \item \textbf{Bottleneck deduplication:} To prevent benchmark inflation from near-duplicate problems, we deduplicate candidates by their underlying technical bottleneck rather than surface domain. When multiple proposals target the same core engineering challenge (such as standard dense-retriever fine-tuning, generic two-stage reranking, or identical metadata filtering logic) and differ only in corpus topic or file format, we retain only the single most representative formulation and discard the rest.
    \item \textbf{Objective, reproducible verifiability:} Held-out effectiveness and efficiency must be measurable deterministically or through a rubric-guided equivalence judge for open-ended answers with low run-to-run variance. Candidates relying on unstable external services, unpinned corpora, or noisy timing conditions that cannot be controlled via container quotas or paired baselines are excluded.
    \item \textbf{Shortcut resistance and isolation:} A task must admit clean separation between public development assets and private held-out evaluation. We filter out settings where answers can be recovered from public web corpora, leaked metadata, or memorizing small label sets without building a generalizable search system.
\end{itemize}

\subsection{Task Implementation, Verifier Validation, and Pilot Trials}
\label{app:auditing}

Accepted specifications proceed through natural-request rewriting, containerized packaging and verifier validation, and agent-in-the-loop pilot trials before release:

\textbf{Natural-Request Rewriting and Equivalence Audit.} To mirror realistic developer workflows rather than synthetic checklist prompts, authors rewrite each structured specification into a coherent, natural-language user request grounded in a concrete search scenario and intended use. During this rewrite, authors perform a bidirectional equivalence audit across the structured source, user-facing prompt, workspace documentation, and verifier: every interface contract, input--output schema, resource limit, permitted API, and public quality threshold must be preserved verbatim in meaning, without introducing unstated hidden requirements, artificial personas, or implementation hints. The structured authoring source and maintainer notes are excluded from the agent's container environment.

\textbf{Task Packaging and Verifier Validation.} Each task is packaged in the Harbor framework with separate development and verification Docker containers built on shared CPU or GPU base images. All corpora, pretrained checkpoints, and software dependencies are pinned to immutable revisions and verified via SHA-256 checksums, while held-out queries, relevance labels, and grading scripts reside exclusively inside the isolated verifier image. Before pilot trials, task authors validate every package to confirm that its container environment, scoring logic, and compliance checks operate as intended. Specifically, contract checks ensure that CPU or GPU allocation, memory and storage limits, and network gateway rules match the specification, and reference submissions test that the verifier builds or loads deliverables and computes expected scores within runtime limits. Authors then evaluate defective and rule-violating submissions (including malformed outputs, timeouts, hard-coded predictions, modified frozen weights, unauthorized external calls, and verifier tampering) to confirm that both deterministic checks and the trajectory compliance judge reject invalid or non-compliant runs with zero score while separating submission violations from platform errors.

\textbf{Pilot Trials and Iterative Refinement.} Finally, every validated package undergoes two rounds of agent-in-the-loop auditing before release. In the first round, a coding agent inspects the solver-visible prompt and workspace against the verifier to catch contract mismatches, such as undocumented edge-case formats or ambiguous tie-breaking rules. In the second round, we run end-to-end development and verification pilot trials with coding agents. Domain experts review the resulting held-out scores, execution trajectories, validation experiments, and compliance-judge logs to verify task soundness, solvability, appropriate difficulty and optimization headroom, and shortcut resistance. This review distinguishes genuine agent capability bottlenecks from task defects, such as ambiguous wording, missing runtime packages, scoring errors, or overly tight timeouts. We repair every identified task defect without lowering the intended algorithmic or systems difficulty, and any substantive revision to the prompt, environment, or verifier triggers a full re-execution of verifier validation and pilot trials so that all audit evidence reflects the final released task.

\section{Environment Configurations, Resource Budgets, and Scoring Specifications}
\label{app:task_specs}

\Cref{tab:task_specs} details the execution environment, hardware quotas, development time budgets, and held-out scoring formulas ($g_i \in [0, 1]$) for all 47 tasks in \sysname. Here \emph{Net} indicates whether the container runs fully offline (\texttt{Off}) or permits designated model calls through the isolated gateway (\texttt{API}), \emph{Dev} gives the Stage~1 wall-clock budget, and \emph{CPU}, \emph{RAM}, and \emph{Disk} report the logical CPU cores, host memory limit, and storage quota enforced on the task containers. Across task formulas, $b$, $B$, $A_0$, $C_{\text{base}}$, $\text{Acc@1}_{\text{base}}$, and subscripted $\text{ref}$ terms ($M_{\text{ref}}, T_{\text{ref}}, D_{\text{ref}}$) denote task reference baselines or paired reference systems, while $U$ in normalized-gain formulas $\mathrm{clip}((Q - B)/(U - B), 0, 1)$ denotes the task's full-credit anchor (such as a reference target or frozen-pool ceiling). For piecewise linear milestone mappings with reference score $b$ and milestone reward $a \in \{0.15, 0.20\}$, we write $\phi_{a,b}(Q)$ for $a Q / b$ when $Q \le b$ and $a + (1 - a)(Q - b)/(1 - b)$ when $Q > b$, clipped to $[0, 1]$.

\begingroup
\small
\setlength{\tabcolsep}{3.5pt}
\renewcommand{\arraystretch}{1.18}
\setlength{\LTpre}{4pt}
\setlength{\LTpost}{0pt}
\renewcommand{\thefootnote}{\ensuremath{\dagger}}

\begin{longtable}{@{}
    >{\raggedright\arraybackslash\hyphenpenalty=10000\exhyphenpenalty=50}p{0.23\textwidth}
    >{\centering\arraybackslash}p{0.05\textwidth}
    >{\centering\arraybackslash}p{0.045\textwidth}
    >{\centering\arraybackslash}p{0.045\textwidth}
    >{\centering\arraybackslash}p{0.065\textwidth}
    >{\centering\arraybackslash}p{0.065\textwidth}
    >{\raggedright\arraybackslash}p{\dimexpr\textwidth-0.50\textwidth-12\tabcolsep\relax}
@{}}

\caption{Hardware quotas, network settings, development budgets, and held-out scoring specifications for all 47 tasks in \sysname.}
\label{tab:task_specs}\\

\toprule
\textbf{Task ID} & \textbf{Net} & \textbf{Dev} & \textbf{CPU} & \textbf{RAM} & \textbf{Disk} & \textbf{Runtime Limits \& Held-out Metric ($g_i$)} \\
\midrule
\endfirsthead

\multicolumn{7}{c}{\tablename\ \thetable{} -- Continued from previous page} \\[2pt]
\toprule
\textbf{Task ID} & \textbf{Net} & \textbf{Dev} & \textbf{CPU} & \textbf{RAM} & \textbf{Disk} & \textbf{Runtime Limits \& Held-out Metric ($g_i$)} \\
\midrule
\endhead

\midrule
\multicolumn{7}{r@{}}{\footnotesize\emph{Continued on next page}} \\
\endfoot

\bottomrule
\endlastfoot

\multicolumn{7}{@{}l}{\textbf{CPU (24 tasks)}} \\*
\midrule

\texttt{agentic-search}
& API & 2\,h & 32 & 16\,GiB & 200\,GiB
& Build $\le 600$\,s, $\le 20$ search actions/query; mean Gold Recall@5 over 20 queries. \\

\texttt{agentic-search-vectorless}
& API & 2\,h & 32 & 16\,GiB & 200\,GiB
& Build $\le 600$\,s, $\le 20$ actions/query (no embeddings/BM25); mean Gold Recall@5 over 20 queries. \\

\texttt{biomedical-graph-retrieval}
& API & 2\,h & 16 & 32\,GiB & 100\,GiB
& Build $\le 1{,}800$\,s, query $\le 30$\,s; mean exact-set accuracy over 20 graph queries. \\

\texttt{budgeted-bimetric-retrieval}
& Off & 2\,h & 16 & 32\,GiB & 64\,GiB
& Build $\le 3{,}600$\,s, median query $\le 2$\,s, $\le 20$ exact distances/query; $\mathrm{clip}((Q - B)/(U - B), 0, 1)$ on nDCG@10 ($B{=}0.8863, U{=}0.9118$). \\

\texttt{code-context-retrieval}
& API & 2\,h & 16 & 32\,GiB & 100\,GiB
& Build $\le 3{,}600$\,s, query $\le 180$\,s ($\le 5$ regions, $\le 500$ lines); mean physical-line F1 over 20 issues. \\

\texttt{evolving-personal-memory}
& API & 2\,h & 8 & 32\,GiB & 100\,GiB
& Build/search $\le 1{,}800$\,s, answer $\le 600$\,s ($\le 350$ records); $\phi_{0.20,\,0.3712}(Q)$ on LLM-judged forgetting-aware accuracy (FAMA). \\

\texttt{filtered-ann-retrieval}
& Off & 2\,h & 8 & 16\,GiB & 64\,GiB
& Build $\le 600$\,s, median query $\le 15$\,ms across pre-/post-relocation runs; mean exact filtered Top-10 hit rate over 30 queries. \\

\texttt{financial-report-qa}
& API & 2\,h & 8 & 32\,GiB & 100\,GiB
& Build $\le 1{,}800$\,s, batch $\le 3{,}600$\,s ($\le 5$ spans of $\le 512$ chars); $\phi_{0.20,\,0.6832}(Q)$ on mean Evidence Recall@5 over 4,236 queries. \\

\texttt{icsi-meeting-memory}
& API & 2\,h & 8 & 8\,GiB & 8\,GiB
& Memory $\le 183{,}981$\,B, build $\le 300$\,s, search $\le 150$\,s, answer $\le 1{,}800$\,s; $\phi_{0.20,\,0.0629}(Q)$ on LLM-judged joint evidence-and-answer accuracy. \\

\texttt{incremental-vector-search}
& Off & 2\,h & 16 & 32\,GiB & 32\,GiB
& 1 query CPU, stage time $\le 10\%$ of exact scan; mean $\mathrm{clip}(1 - \log(1{+}C)/\log(1{+}C_{\text{base}}), 0, 1)$ on missed neighbors $C$. \\

\texttt{join-aware-table-retrieval}
& API & 2\,h & 16 & 32\,GiB & 100\,GiB
& Build $\le 1{,}200$\,s, index $\le 8$\,GiB, query $\le 20$\,s; mean complete table-and-join plan coverage at 5 tables and $\le 6$ joins. \\

\texttt{large-scale-formula-retrieval}
& API & 2\,h & 2 & 4\,GiB & 64\,GiB
& Artifact $\le 34$\,MiB (serving FS $\le 40$\,MiB), build $\le 3{,}600$\,s, offline query $\le 50$\,ms; mean $\text{nDCG}'$ over 76 queries. \\

\texttt{long-document-reranking}
& Off & 2\,h & 16 & 16\,GiB & 100\,GiB
& Build $\le 1{,}800$\,s, 100-query batch $\le 3{,}600$\,s (frozen local BGE); mean Accuracy@5 over 100 queries. \\

\texttt{long-pdf-evidence}
& API & 2\,h & 16 & 16\,GiB & 100\,GiB
& Build $\le 2{,}400$\,s, query $\le 30$\,s ($\le 5$ sentences); mean LLM-judged sentence-evidence accuracy over 12 queries. \\

\texttt{long-pdf-evidence-vectorless}
& API & 2\,h & 16 & 16\,GiB & 100\,GiB
& Build $\le 2{,}400$\,s, query $\le 900$\,s (shared $\le 1{,}800$\,s, no embeddings); mean LLM-judged sentence-evidence accuracy over 12 queries. \\

\texttt{memory-constrained-dense-retrieval}
& Off & 2\,h & 16 & 512\,MiB & 100\,GiB
& 1 query CPU, index tmpfs $\le 64$\,MiB, build $\le 150$\,s, query $\le 0.5$\,s; gated by $\text{Acc@3} \ge 0.95$, then $\text{Acc@3} \cdot \min(1, 0.030 / L_{95})$ for P95 latency $L_{95}$ (s). \\

\texttt{narrative-clue-search}
& API & 2\,h & 8 & 32\,GiB & 100\,GiB
& Build $\le 3{,}600$\,s, 225-query batch $\le 2{,}700$\,s; $\phi_{0.20,\,0.4018}(Q)$ on mean nDCG@10 over 445 queries. \\

\texttt{negative-constraint-retrieval}
& API & 2\,h & 4 & 32\,GiB & 100\,GiB
& Build $\le 1{,}800$\,s, query $\le 8$\,s; mean Accuracy@1 over 10 queries with positive and negative constraints. \\

\texttt{paper-metadata-retrieval}
& API & 2\,h & 16 & 32\,GiB & 100\,GiB
& Build $\le 1{,}800$\,s, query $\le 30$\,s; mean Accuracy@1 over 8 metadata-constrained queries. \\

\texttt{reasoning-query-rewriting}
& API & 2\,h & 16 & 32\,GiB & 100\,GiB
& Build $\le 1{,}800$\,s, 10-query batch $\le 900$\,s; mean Accuracy@3 over 10 reasoning-intensive biology queries. \\

\texttt{rust-bm25-search}
& Off & 3\,h & 4 & 16\,GiB & 64\,GiB
& Compile $\le 600$\,s, build $\le 7{,}200$\,s, index $\le 16$\,GiB; gated by $\text{MRR@10} \ge M_{\text{ref}}$, then $U/(1{+}U)$ with $U = (\frac{M}{M_{\text{ref}}} \frac{T_{\text{ref}}}{T} \frac{D_{\text{ref}}}{D})^{1/3}$. \\

\texttt{scientific-paper-qa}
& API & 2\,h & 16 & 16\,GiB & 100\,GiB
& Build $\le 3{,}600$\,s, query $\le 900$\,s; mean of $\mathbb{I}[\text{doc match}] \times$ LLM-judged answer accuracy over 10 queries. \\

\texttt{sparse-retrieval-pruning}
& Off & 2\,h & 1 & 32\,GiB & 80\,GiB
& Single-threaded Python, build $\le 3{,}600$\,s, search $\le 900$\,s; gated by $\text{nDCG@10} \ge 0.89$ and $\text{R@100} \ge 0.99$, then $\mathrm{clip}((s - 4)/12, 0, 1)$ on speedup $s$. \\

\texttt{visual-document-qa}
& API & 2\,h & 8 & 32\,GiB & 100\,GiB
& Build $\le 14{,}400$\,s, 1,250-query batch $\le 10{,}800$\,s; $\phi_{0.20,\,0.4351}(Q)$ on source-macro LLM-judged answer accuracy. \\

\midrule
\multicolumn{7}{@{}l}{\textbf{Single-GPU (23 tasks)}} \\*
\midrule

\texttt{budgeted-candidate-reranking}
& Off & 2\,h & 16 & 32\,GiB & 40\,GiB
& VRAM $\le 24$\,GiB, $\le 2{,}048$ weighted tokens/query, median $\le 90$\,s; $\mathrm{clip}((Q - B)/(U - B), 0, 1)$ on nDCG@10 ($B{=}0.4954, U{=}0.8707$). \\

\texttt{chunqiu-temporal-retrieval}
& API & 6\,h & 16 & 32\,GiB & 100\,GiB
& Build $\le 1{,}200$\,s, 775-query batch $\le 120$\,s; mean binary nDCG@10 over 775 queries. \\

\texttt{code-embedding-finetuning}\footnote{Denominator rescaling is omitted because $\text{Acc@1}_{\text{base}} = 0.005$, yielding negligible difference ($\le 0.005$) from normalized gain.}
& Off & 6\,h & 8 & 32\,GiB & 100\,GiB
& Fixed BGE architecture/shapes; $\max(0, \text{Acc@1} - \text{Acc@1}_{\text{base}})$ over 200 queries under exact search. \\

\texttt{code-reranker-finetuning}
& Off & 6\,h & 8 & 32\,GiB & 100\,GiB
& Fixed BGE reranker architecture/tokenizer; $\mathrm{clip}((\text{Acc@5} - B)/(U - B), 0, 1)$ over frozen RRF candidate pool. \\

\texttt{composed-image-search}
& API & 2\,h & 8 & 32\,GiB & 100\,GiB
& Build $\le 3{,}600$\,s, batch $\le 14{,}400$\,s, $\le 100$ extra image checks/query; $\phi_{0.20,\,0.2681}(Q)$ on CIRCO AP / CIRR Recall mean. \\

\texttt{constrained-molecular-search}
& Off & 6\,h & 16 & 32\,GiB & 64\,GiB
& Prep $\le 3{,}600$\,s, median query $\le 2$\,s (max 3\,s); target-macro feasible Recall@10,000 over 12.4M library. \\

\texttt{decision-model-training}
& Off & 6\,h & 16 & 32\,GiB & 100\,GiB
& Init $\le 120$\,s, 4,200-request batch $\le 240$\,s; mean exact decision accuracy across 7 held-out datasets. \\

\texttt{document-page-search}
& API & 2\,h & 8 & 32\,GiB & 100\,GiB
& Build $\le 10{,}800$\,s, 7,250-query batch $\le 2{,}700$\,s; $\phi_{0.20,\,0.5363}(Q)$ on 8-domain macro nDCG@10. \\

\texttt{instruction-following-embedding}
& Off & 2\,h & 16 & 32\,GiB & 32\,GiB
& Payload $\le 512$\,KiB, 1 E5 forward, median query $\le 1$\,s; gated by 6 nDCG@10 checks ($\ge 90\%$ ref), then $\mathrm{clip}(H / 0.1065, 0, 1)$ on harmonic p-MRR. \\

\texttt{khmer-embedding-training}
& Off & 6\,h & 8 & 32\,GiB & 100\,GiB
& Fixed multilingual-E5 architecture, build $\le 12$\,h, query batch $\le 30$\,min; $\phi_{0.15,\,0.5950}(Q)$ on Recall@100 over 1,000 queries. \\

\texttt{layout-page-search}
& Off & 6\,h & 8 & 32\,GiB & 100\,GiB
& Build $\le 3{,}600$\,s, batch $\le 2{,}700$\,s, fine-score $\le 40$ pages/query; $\phi_{0.20,\,0.5734}(Q)$ on mean page-set F1 over 515 queries. \\

\texttt{legal-stance-retrieval}
& API & 6\,h & 16 & 32\,GiB & 100\,GiB
& Build $\le 3{,}600$\,s, 311-query batch $\le 20$\,s; $\mathrm{clip}((Q - B)/(1 - B), 0, 1)$ on stance nDCG@10 ($B{=}0.5610$). \\

\texttt{lightweight-query-retrieval}
& Off & 6\,h & 16 & 32\,GiB & 100\,GiB
& Build $\le 1{,}200$\,s, load $\le 120$\,s; gated by macro $\text{nDCG@10} \ge 0.45$, then $\mathrm{clip}((0.8 - T)/0.8, 0, 1)$ on 1,271-query median batch time $T$. \\

\texttt{methodology-inspiration-retrieval}
& API & 6\,h & 16 & 32\,GiB & 100\,GiB
& Build $\le 1{,}200$\,s, 122-query batch $\le 12$\,s; $\mathrm{clip}((Q - B)/(U - B), 0, 1)$ on Recall@3 ($B{=}0.3101, U{=}0.9902$). \\

\texttt{multilingual-vector-postprocessing}
& Off & 6\,h & 16 & 16\,GiB & 100\,GiB
& Prep $\le 1{,}800$\,s, median query $\le 0.5$\,s, frozen $1{,}024$-d transform; $\mathrm{clip}((Q - B)/(1 - B), 0, 1)$ on macro nDCG@20 ($B{=}0.9127$). \\

\texttt{protein-text-bidirectional-retrieval}
& Off & 1\,h & 16 & 16\,GiB & 100\,GiB
& Payload $\le 256$\,KiB, 64-d vectors, prep $\le 900$\,s/group, P95 query $\le 1$\,s; dataset-macro mutual Top-1 accuracy. \\

\texttt{quantity-aware-retrieval}
& API & 6\,h & 16 & 32\,GiB & 100\,GiB
& Build $\le 1{,}200$\,s, query $\le 5$\,s; $\mathrm{clip}((Q - B)/(1 - B), 0, 1)$ on binary nDCG@10 ($B{=}0.1847$). \\

\texttt{query-encoder-alignment}
& API & 6\,h & 8 & 32\,GiB & 100\,GiB
& Offline final run $\le 60\%$ of measured 4B runtime; $\mathrm{clip}((\text{Acc@1} - A_0)/(1 - A_0), 0, 1)$ over 0.6B ridge baseline $A_0$. \\

\texttt{same-place-image-search}
& Off & 2\,h & 8 & 32\,GiB & 100\,GiB
& Build $\le 3{,}600$\,s, batch $\le 2{,}700$\,s, geometric check $\le 20$ candidates/query; $\phi_{0.15,\,0.5364}(Q)$ on Oxford/Paris Hard nDCG@5. \\

\texttt{sketch-text-search}
& Off & 6\,h & 8 & 32\,GiB & 100\,GiB
& Build $\le 3{,}600$\,s, fusion adapt $\le 30$\,min, batch $\le 1{,}800$\,s; $\phi_{0.15,\,0.3231}(Q)$ on level-macro $0.5\,\text{R@3} + 0.5\,\text{MRR@3}$. \\

\texttt{spoken-query-search}
& API & 2\,h & 8 & 32\,GiB & 100\,GiB
& Build $\le 10{,}800$\,s, batch $\le 1{,}350$\,s, $\le 5$ rewrites \& $\le 50$ rerank pairs/query; $\phi_{0.15,\,0.4530}(Q)$ on macro nDCG@10. \\

\texttt{training-error-tracing}
& API & 4\,h & 16 & 16\,GiB & 64\,GiB
& Offline final run, prep $\le 1{,}800$\,s, query $\le 10$\,s; gated by macro $\text{P@10} \ge 0.98$ (group $\ge 0.80$), then $0.2 + 0.8\,\mathrm{clip}(\frac{\log(C/0.9)}{\log(0.5/0.9)}, 0, 1)$ on paired latency$\times$VRAM ratio $C$. \\

\texttt{video-moment-search}
& Off & 6\,h & 8 & 32\,GiB & 100\,GiB
& Build $\le 3{,}600$\,s, batch $\le 2{,}700$\,s, fine-score $\le 64$ intervals/query; $\phi_{0.15,\,0.1470}(Q)$ on grid-normalized IoU utility. \\

\end{longtable}
\endgroup

\subsection{Shared Container Stack and Network Isolation}
\label{app:runtime_stack}

\textbf{Shared Base Images and Software Stack.}
All 47 task containers extend two published \texttt{linux/amd64} base images under \texttt{hanhainebula/\allowbreak search-engine-bench-\allowbreak base}: \texttt{cpu-py3.12-\allowbreak 1.0.0} for CPU tasks and \texttt{gpu-cu13.0-\allowbreak py3.12-\allowbreak 1.0.0} for GPU tasks (which adds the CUDA 13.0 toolkit and runtime). Both images provide a Conda-managed Python 3.12 environment at \texttt{/opt/conda/\allowbreak bin/python} with PyTorch (\texttt{torch}, \texttt{torchvision}, \texttt{torchcodec}, CPU-only or CUDA-enabled), FAISS (\texttt{faiss-\allowbreak cpu} or \texttt{faiss-\allowbreak gpu}), \texttt{numpy}, \texttt{transformers}, \texttt{sentence-\allowbreak transformers}, \texttt{FlagEmbedding}, \texttt{deepspeed}, \texttt{pyserini}, \texttt{bm25s}, \texttt{rank-\allowbreak bm25}, \texttt{hnswlib}, and \texttt{qdrant-\allowbreak client}. They also preinstall document and media processing libraries (\texttt{docling}, \texttt{marker-pdf}, \texttt{pdf2image}, \texttt{pypdfium2}, \texttt{CairoSVG}, \texttt{av}, \texttt{imageio}, \texttt{imageio-\allowbreak ffmpeg}, \texttt{tiktoken}, FFmpeg, Poppler utilities, and Cairo), web and HTTP libraries (\texttt{fastapi}, \texttt{uvicorn}, \texttt{python-\allowbreak multipart}, \texttt{requests}, \texttt{aiohttp}, \texttt{openai}, and \texttt{pydantic-\allowbreak settings}), and system toolchains including the Java 21 runtime, Node.js 24.16.0 with npm 11.13.0, Git, \texttt{curl}, \texttt{jq}, and \texttt{build-\allowbreak essential}. Task Dockerfiles install task-specific dependencies on top of these bases, while pinned datasets and pretrained checkpoints are restored from immutable upstream revisions and verified against SHA-256 checksums in each task's \texttt{assets.json}.

\textbf{Container Execution and Quota Enforcement.}
Runs execute on native Linux \texttt{x86\_64} hosts under local rootful Docker without user namespace remapping, orchestrated by Harbor \texttt{0.22.0}. Linux cgroups enforce disjoint logical CPU core sets, CPU CFS quotas, and host memory limits across Stage~1 and Stage~2, with kernel OOM-kill and memory-pressure monitoring on memory-bounded tasks. Bounded-storage tasks (\texttt{budgeted-bimetric-\allowbreak retrieval} and \texttt{large-scale-\allowbreak formula-retrieval}) run on per-trial quota-backed \texttt{ext4}/FUSE mounts that enforce disk limits directly at the filesystem layer.

\textbf{Egress Gateway and Network Isolation.}
Each task environment connects through a dedicated egress gateway container (\texttt{hanhainebula/\allowbreak search-engine-bench-egress:1.0.0}) that enforces exact lowercase hostname rules separately for the base environment, Stage~1 coding agent, and Stage~2 verifier by filtering HTTP destinations and TLS SNI hostnames. During harness installation, the launcher temporarily permits package distribution hosts (or reuses integrity-checked binaries from a private host install cache) and restores the task's network isolation policy before coding begins. Policy transitions revoke prior connections, gateway or control failures close outbound egress, and verifier judge network access is never extended to submitted programs.

\subsection{Designated Submission API Models}
\label{app:submission_apis}

On API-enabled tasks, submitted programs access designated OpenRouter models through two fixed profiles enforced by OpenRouter API-key Guardrails: a shared 47-model profile (\texttt{OPENROUTER\_\allowbreak API\_KEY}) covering 4 lightweight generation models, 35 embedding models, and 8 reranking models, and a 17-model profile (\texttt{REASONING\_\allowbreak QUERY\_\allowbreak REWRITING\_\allowbreak OPENROUTER\_\allowbreak API\_KEY}) dedicated to \texttt{reasoning-query-\allowbreak rewriting} covering 3 generation models, 9 embedding models, and 5 reranking models. Both profiles exclude \texttt{qwen/\allowbreak qwen3-reranker-8b} for cost control. Before saving credentials or launching runs, the CLI validates each enabled submission key with three out-of-profile probes (\texttt{max\_tokens=1}) that must all return explicit model-access denials. \Cref{tab:submission_models} lists the exact OpenRouter model IDs for both profiles.

On the 23 tasks that also permit Jina (\texttt{JINA\_API\_KEY}), \texttt{api.jina.ai} is restricted strictly to retrieval endpoints for embeddings (\texttt{POST /v1/embeddings}) and reranking (\texttt{POST /v1/rerank}) and may not be used as a general generation service.

\begin{table*}[!htb]
\centering
\caption{Fixed OpenRouter submission model profiles enforced by API-key Guardrails (47 models in the shared profile, excluding \texttt{qwen/qwen3-reranker-8b}). Models marked with $^{\star}$ form the 17-model subset permitted for \texttt{reasoning-query-rewriting} (3 generation, 9 embedding, and 5 reranking models). The \texttt{:batch} and \texttt{:free} suffixes are part of the exact model IDs.}
\label{tab:submission_models}
\vspace{2pt}
\begingroup
\scriptsize
\setlength{\tabcolsep}{4pt}
\renewcommand{\arraystretch}{1.12}
\begin{tabular*}{\textwidth}{@{\extracolsep{\fill}} l l @{}}
\toprule
\multicolumn{2}{@{}l}{\textbf{Generation Models} (4 shared, 3 in \texttt{reasoning-query-rewriting})} \\
\midrule
\texttt{qwen/qwen3.5-35b-a3b}$^{\star}$ & \texttt{qwen/qwen3.6-35b-a3b}$^{\star}$ \\
\texttt{qwen/qwen3.5-9b}$^{\star}$ & \texttt{qwen/qwen3-30b-a3b-instruct-2507} \\
\midrule
\multicolumn{2}{@{}l}{\textbf{Embedding Models} (35 shared, 9 in \texttt{reasoning-query-rewriting})} \\
\midrule
\texttt{qwen/qwen3-embedding-8b}$^{\star}$ & \texttt{qwen/qwen3-embedding-4b}$^{\star}$ \\
\texttt{openai/text-embedding-3-small}$^{\star}$ & \texttt{openai/text-embedding-3-large}$^{\star}$ \\
\texttt{openai/text-embedding-3-large:batch} & \texttt{mistralai/codestral-embed-2505} \\
\texttt{openai/text-embedding-ada-002} & \texttt{openai/text-embedding-ada-002:batch} \\
\texttt{google/gemini-embedding-001}$^{\star}$ & \texttt{mistralai/mistral-embed-2312} \\
\texttt{sentence-transformers/all-minilm-l6-v2} & \texttt{sentence-transformers/all-mpnet-base-v2} \\
\texttt{baai/bge-m3}$^{\star}$ & \texttt{baai/bge-large-en-v1.5} \\
\texttt{sentence-transformers/multi-qa-mpnet-base-dot-v1} & \texttt{baai/bge-base-en-v1.5} \\
\texttt{sentence-transformers/all-minilm-l12-v2} & \texttt{sentence-transformers/paraphrase-minilm-l6-v2} \\
\texttt{intfloat/multilingual-e5-large} & \texttt{intfloat/e5-base-v2} \\
\texttt{intfloat/e5-large-v2} & \texttt{thenlper/gte-large} \\
\texttt{thenlper/gte-base} & \texttt{nvidia/llama-nemotron-embed-vl-1b-v2:free} \\
\texttt{perplexity/pplx-embed-v1-0.6b} & \texttt{perplexity/pplx-embed-v1-4b} \\
\texttt{google/gemini-embedding-2-preview} & \texttt{google/gemini-embedding-2} \\
\texttt{nvidia/nemotron-3-embed-1b:free} & \texttt{voyageai/voyage-4-large}$^{\star}$ \\
\texttt{voyageai/voyage-4}$^{\star}$ & \texttt{voyageai/voyage-4-lite}$^{\star}$ \\
\texttt{voyageai/voyage-multimodal-3.5} & \texttt{voyageai/voyage-code-4} \\
\texttt{liquid/lfm-2.5-embedding-350m:free} & \\
\midrule
\multicolumn{2}{@{}l}{\textbf{Reranking Models} (8 shared, 5 in \texttt{reasoning-query-rewriting})} \\
\midrule
\texttt{voyageai/rerank-2.5-lite}$^{\star}$ & \texttt{voyageai/rerank-2.5}$^{\star}$ \\
\texttt{nvidia/llama-nemotron-rerank-vl-1b-v2:free} & \texttt{cohere/rerank-v3.5}$^{\star}$ \\
\texttt{cohere/rerank-4-fast}$^{\star}$ & \texttt{cohere/rerank-4-pro}$^{\star}$ \\
\texttt{voyageai/rerank-3-lite} & \texttt{voyageai/rerank-3} \\
\bottomrule
\end{tabular*}
\endgroup
\end{table*}

\subsection{Stage~2 Verifier Judges}
\label{app:verifier_judges}

Stage~2 verification relies on fixed LLM judges for trajectory compliance auditing and open-ended grading. These Stage~2 judges are distinct from the post-hoc bottleneck-analysis panel described in Appendix~\ref{app:trajectory_judge}.

\textbf{Trajectory Compliance Audit Judge.}
Forty-three of the 47 tasks run an automated trajectory and submission compliance audit in Stage~2 using a pinned stack of \texttt{harbor-\allowbreak rewardkit==0.2.0}, Codex CLI \texttt{v0.164.0}, and \texttt{deepseek/\allowbreak deepseek-v4.1-flash} through the OpenRouter Responses API (\texttt{VERIFIER\_\allowbreak OPENAI\_\allowbreak BASE\_URL} and \texttt{VERIFIER\_\allowbreak OPENAI\_\allowbreak API\_KEY}). The remaining four tasks (\texttt{code-context-\allowbreak retrieval}, \texttt{code-reranker-\allowbreak finetuning}, \texttt{decision-model-\allowbreak training}, and \texttt{rust-bm25-\allowbreak search}) enforce rule compliance through deterministic verifier checks and container isolation without an LLM audit.

\textbf{Open-Ended Answer and Evidence Grading Judges.}
Six tasks additionally invoke fixed LLM graders in Stage~2 via OpenRouter. Four tasks (\texttt{icsi-meeting-\allowbreak memory}, \texttt{long-pdf-\allowbreak evidence}, \texttt{long-pdf-\allowbreak evidence-\allowbreak vectorless}, and \texttt{scientific-\allowbreak paper-qa}) grade open-ended answers or evidence sufficiency with \texttt{deepseek/\allowbreak deepseek-v4.1-\allowbreak flash} (\texttt{ANSWER\_\allowbreak JUDGE\_\allowbreak MODEL\_NAME}). For \texttt{visual-document-\allowbreak qa}, the verifier pins \texttt{deepseek/\allowbreak deepseek-v4.1-\allowbreak flash-1017} (\texttt{DOCUMENT\_\allowbreak JUDGE\_MODEL}). For \texttt{evolving-personal-\allowbreak memory}, the verifier pins a three-model panel consisting of \texttt{deepseek/\allowbreak deepseek-v4.1-\allowbreak flash}, \texttt{qwen/\allowbreak qwen3.6-\allowbreak 35b-a3b}, and \texttt{qwen/\allowbreak qwen3.5-\allowbreak 9b} (\texttt{MEMORA\_\allowbreak JUDGE\_MODELS}).

\textbf{Credential and Environment Isolation.}
All verifier judge credentials (\texttt{VERIFIER\_\allowbreak OPENAI\_\allowbreak API\_KEY} and \texttt{ANSWER\_\allowbreak JUDGE\_\allowbreak API\_KEY}) are injected exclusively into the Stage~2 verifier process and are never exposed to Stage~1 coding agents or submitted programs. Changing the evaluated coding model or harness version leaves the verifier judge models, Codex pin, and grading rubrics unchanged.

\subsection{Scoring Heterogeneity and Aggregation Robustness}
\label{app:scoring_robustness}

\begin{table}[H]
    \centering
    \caption{Robustness of the 14-model leaderboard across 47 tasks under alternative scale-invariant and per-task normalized aggregations. Parentheses denote
    the induced rank under each metric (Mean Rank and Pairwise Win Rate induce identical ranks). Bottom rows report rank correlations with Overall Score@1.}
    \label{tab:aggregation_robustness}
    \vspace{2pt}
    \begingroup
    \scriptsize
    \setlength{\tabcolsep}{3.5pt}
    \renewcommand{\arraystretch}{1.14}
    \begin{tabular*}{\textwidth}{@{\extracolsep{\fill}} c l c c c c c c @{}}
    \toprule
    \textbf{Rank} & \textbf{Model} & \textbf{Score@1 $\uparrow$} & \textbf{Mean Rank $\downarrow$} & \textbf{Win Rate (\%) $\uparrow$} & \textbf{Z-score
    $\uparrow$} & \textbf{Min-Max $\uparrow$} & \textbf{Top-Norm $\uparrow$} \\
    \midrule
    1  & Claude Fable 5.2         & 52.7 & 2.77 (1)  & 86.4 & $+1.236$ (1)  & 87.2 (1)  & 87.8 (1)  \\
    2  & Claude Opus 5.5          & 48.4 & 3.80 (3)  & 78.5 & $+0.869$ (3)  & 75.7 (3)  & 77.0 (3)  \\
    3  & GPT-6.1 Sol              & 46.4 & 3.74 (2)  & 78.9 & $+0.913$ (2)  & 76.7 (2)  & 78.4 (2)  \\
    4  & GPT-6 Astra              & 45.9 & 4.16 (4)  & 75.7 & $+0.857$ (4)  & 75.0 (4)  & 76.1 (4)  \\
    5  & GPT-6.1 Terra            & 42.5 & 4.76 (5)  & 71.1 & $+0.673$ (5)  & 69.2 (5)  & 71.8 (5)  \\
    6  & DeepSeek V4.1 Flash 1017 & 27.6 & 8.23 (8)  & 44.4 & $-0.150$ (6)  & 41.2 (7)  & 44.9 (7)  \\
    7  & Kimi K3.1 Pro            & 26.6 & 8.04 (7)  & 45.8 & $-0.151$ (7)  & 41.5 (6)  & 45.1 (6)  \\
    8  & Kimi K3                  & 25.4 & 7.85 (6)  & 47.3 & $-0.211$ (8)  & 39.5 (8)  & 43.4 (8)  \\
    9  & Step 5 Preview           & 19.5 & 9.90 (11) & 31.5 & $-0.566$ (10) & 27.6 (10) & 32.9 (9)  \\
    10 & MiMo-V2.6-Pro            & 18.6 & 9.86 (10) & 31.8 & $-0.549$ (9)  & 27.9 (9)  & 32.5 (10) \\
    11 & GLM 5.3                  & 18.4 & 9.78 (9)  & 32.5 & $-0.609$ (11) & 26.2 (11) & 31.0 (11) \\
    12 & GLM 5.3 Flash            & 16.4 & 10.43 (12)& 27.5 & $-0.704$ (13) & 23.0 (12) & 28.0 (12) \\
    13 & MiMo-V2.6-Flash          & 15.3 & 10.78 (13)& 24.8 & $-0.701$ (12) & 22.8 (13) & 27.3 (13) \\
    14 & GPT-6 Luna               & 13.1 & 10.90 (14)& 23.8 & $-0.908$ (14) & 17.6 (14) & 23.6 (14) \\
    \midrule
    \multicolumn{2}{@{}l}{\textbf{Spearman $\rho$ vs.\ Score@1}} & -- & \multicolumn{2}{c}{0.9604} & 0.9868 & 0.9868 & 0.9912 \\
    \multicolumn{2}{@{}l}{\textbf{Spearman $p$-value}}           & -- & \multicolumn{2}{c}{$5.08{\times}10^{-8}$} & $7.38{\times}10^{-11}$ &
    $7.38{\times}10^{-11}$ & $6.54{\times}10^{-12}$ \\
    \multicolumn{2}{@{}l}{\textbf{Kendall $\tau$ vs.\ Score@1}}  & -- & \multicolumn{2}{c}{0.8462} & 0.9341 & 0.9341 & 0.9560 \\
    \bottomrule
    \end{tabular*}
    \endgroup
\end{table}

Because \sysname targets open-ended search-system optimization across heterogeneous objectives, from bounded quality metrics to unbounded efficiency ratios, no fixed algorithmic ceiling exists across tasks (for example, agents surpass published reference methods in \Cref{sec:case_study}). Applying a uniform linear rescaling across all 47 tasks would either collapse model differentiation or fail to accommodate unbounded gains. Each task therefore adopts a rubric tailored to its optimization landscape, and the 0--100 scale measures normalized task utility rather than a binary completion rate. Consequently, cross-task score averages reflect both intrinsic task difficulty and rubric strictness, whereas within-task comparisons remain strictly fair because all agents face the identical rubric.

To verify that macro-averaging heterogeneous task scores does not bias the overall leaderboard, \Cref{tab:aggregation_robustness} compares Overall Score@1 against five scale-invariant and per-task normalized aggregations across all 14 models and 47 tasks. All alternative aggregations exhibit strong rank agreement with Overall Score@1, with Spearman $\rho \in [0.9604, 0.9912]$ and Kendall $\tau \in [0.8462, 0.9560]$. Per-task Median similarly achieves $\rho = 0.9868$, $p = 7.38 \times 10^{-11}$, and $\tau = 0.9560$. Minor rank swaps occur only within tightly clustered tiers (such as ranks 2 to 3 and 6 to 8), while the top-ranked model and overall capability hierarchy remain consistent.

To contextualize absolute score levels alongside rank stability, \Cref{tab:regime_anchors} decomposes performance across the four scoring regimes in \Cref{tab:task_specs}: 18 standalone tasks scored directly by unrescaled metrics, 13 piecewise milestone tasks ($\phi_{a,b}$), 10 zero-at-reference normalized-gain tasks, and 6 quality-gated tasks (the five efficiency tasks plus one relevance-gated quality task, \texttt{instruction-following-embedding}). Two findings anchor interpretation of the overall leaderboard. First, on the 18 unrescaled standalone tasks, Claude Fable 5.2 averages 53.8 and open-weight configurations range from 18.7 to 35.4 (mean 24.0). These scores closely track their 47-task averages (52.7 and 15.3--27.6) and confirm that modest absolute levels are not artifacts of $\phi_{a,b}$ or normalized-gain compression. Second, across the 26 tasks whose formulas embed an explicit reference anchor (the 13 $\phi_{a,b}$ tasks, 10 normalized-gain tasks, \texttt{rust-bm25-search}, \texttt{sparse-retrieval-pruning}, and \texttt{training-error-tracing}), matching each task's embedded anchor averages 11.7 points. All five leading proprietary configurations exceed these reference anchors on 88.5\%--100.0\% of tasks (mean 43.1, with Claude Fable 5.2 at 26/26 and mean 50.8), whereas the eight open-weight models do so on 42.3\%--69.2\% (group mean 50.5\%, score 18.5) and GPT-6 Luna averages 10.2 (10/26).

\begin{table}[H]
    \centering
    \caption{Score@1 (\%) breakdown across the four scoring regimes in \Cref{tab:task_specs} and performance against formula-embedded reference anchors across the 26 anchored tasks (13 $\phi_{a,b}$ tasks, 10 zero-at-reference gain tasks, \texttt{rust-bm25-search}, \texttt{sparse-retrieval-pruning}, and \texttt{training-error-tracing}). The top row shows the score obtained by matching each embedded anchor (18.1 on $\phi_{a,b}$, 0.0 on Gain, and 11.7 across all 26 anchored tasks), and Beat Ref.\ counts trials strictly exceeding each task's anchor score. Bold marks the highest score among the 14 configurations in each column.}
    \label{tab:regime_anchors}
    \vspace{2pt}
    \begingroup
    \scriptsize
    \setlength{\tabcolsep}{3.2pt}
    \renewcommand{\arraystretch}{1.14}
    \begin{tabular*}{\textwidth}{@{\extracolsep{\fill}} l c cccc c r @{}}
    \toprule
    \textbf{Model} & \textbf{All (47)} & \textbf{Raw (18)} & \textbf{$\phi_{a,b}$ (13)} & \textbf{Gain (10)} & \textbf{Gated (6)} & \textbf{Ref.\ Mean (26)} & \textbf{Beat Ref.\ (/26)} \\
    \midrule
    \textit{Formula Reference Anchor} & -- & -- & \textit{18.1} & \textit{0.0} & -- & \textit{11.7} & \textit{0/26 (0.0\%)} \\
    \midrule
    \multicolumn{8}{@{}l}{\textit{Proprietary Models (6)}} \\[1pt]
    Claude Fable 5.2          & \textbf{52.7} & \textbf{53.8} & \textbf{50.7} & \textbf{39.9} & 75.4          & \textbf{50.8} & \textbf{26/26 (100.0\%)} \\
    Claude Opus 5.5           & 48.4          & 46.8          & 42.5          & 32.0          & \textbf{93.3} & 43.8          & 25/26 (96.2\%) \\
    GPT-6.1 Sol               & 46.4          & 52.1          & 45.0          & 39.6          & 43.9          & 41.4          & 25/26 (96.2\%) \\
    GPT-6 Astra               & 45.9          & 48.8          & 45.6          & 38.4          & 50.7          & 40.9          & 23/26 (88.5\%) \\
    GPT-6.1 Terra             & 42.5          & 47.0          & 35.3          & 38.1          & 52.1          & 38.6          & 24/26 (92.3\%) \\
    GPT-6 Luna                & 13.1          & 13.9          & 14.4          & 7.8           & 16.7          & 10.2          & 10/26 (38.5\%) \\
    \textit{Proprietary Mean} & \textit{41.5} & \textit{43.7} & \textit{38.9} & \textit{32.6} & \textit{55.3} & \textit{37.6} & \textit{22.2/26 (85.3\%)} \\
    \midrule
    \multicolumn{8}{@{}l}{\textit{Open-Weight Models (8)}} \\[1pt]
    DeepSeek V4.1 Flash 1017  & 27.6          & 35.4          & 20.0          & 21.6          & 30.6          & 23.3          & 15/26 (57.7\%) \\
    Kimi K3.1 Pro             & 26.6          & 30.3          & 28.5          & 18.9          & 24.2          & 24.0          & 14/26 (53.8\%) \\
    Kimi K3                   & 25.4          & 23.4          & 23.4          & 23.1          & 39.5          & 25.5          & 18/26 (69.2\%) \\
    Step 5 Preview            & 19.5          & 19.2          & 17.0          & 20.3          & 24.3          & 17.9          & 12/26 (46.2\%) \\
    MiMo-V2.6-Pro             & 18.6          & 25.3          & 17.7          & 13.9          & 8.5           & 14.2          & 12/26 (46.2\%) \\
    GLM 5.3                   & 18.4          & 19.4          & 12.7          & 21.1          & 23.1          & 14.5          & 11/26 (42.3\%) \\
    GLM 5.3 Flash             & 16.4          & 18.7          & 14.9          & 15.4          & 14.2          & 14.8          & 12/26 (46.2\%) \\
    MiMo-V2.6-Flash           & 15.3          & 20.1          & 14.9          & 16.2          & 0.0           & 13.7          & 11/26 (42.3\%) \\
    \textit{Open-Weight Mean} & \textit{21.0} & \textit{24.0} & \textit{18.6} & \textit{18.8} & \textit{20.5} & \textit{18.5} & \textit{13.1/26 (50.5\%)} \\
    \bottomrule
    \end{tabular*}
    \endgroup
\end{table}

\subsection{Statistical Uncertainty and Paired Significance Testing}
\label{app:stat_uncertainty}

Because each configuration completes one formal run per task under a 1--6 hour development time budget (\Cref{sec:eval_agents}), we quantify leaderboard uncertainty at the task level following paired evaluation practice~\citep{miller2024errorbars}. For each configuration's overall $\mathrm{Score@1}$ in \Cref{tab:main_results}, we draw 10,000 bootstrap resamples with replacement across the 47 tasks and report the percentile 95\% confidence interval. This interval captures combined uncertainty from cross-task sampling and single-run observation variance without isolating Stage~1 run-to-run variance on an individual task.

Unpaired confidence intervals overlap substantially because task difficulty varies widely across the 47 workloads. Since every configuration is evaluated on the exact same 47 tasks, paired comparisons over per-task score differences $d_i = s_{A,i} - s_{B,i}$ remove shared task-difficulty variance. For all 91 model pairs among the 14 configurations, we compute paired bootstrap 95\% confidence intervals (10,000 shared task resamples) and unadjusted two-sided paired sign-flip permutation $p$-values (100,000 draws). \Cref{tab:paired_significance} presents the full pairwise difference and significance matrix, and \Cref{tab:paired_key_ci} details key within-tier and cross-tier boundary comparisons. The results reveal three cleanly separated performance tiers: every top-five proprietary configuration outperforms every open-weight model and GPT-6 Luna at $p < 0.001$ across all 45 pairs (maximum $p = 4.0 \times 10^{-4}$), and all 45 comparisons remain significant under a conservative Bonferroni threshold of $\alpha / 91 = 5.5 \times 10^{-4}$ at $\alpha = 0.05$. Each of the top three open-weight models outperforms all six lower-ranked configurations at unadjusted $p < 0.05$ across all 18 pairs (maximum $p = 0.032$). Within each tier, small margins of 1--4 points remain statistically indistinguishable under paired testing.

\begin{table}[H]
    \centering
    \caption{Upper-triangular matrix of paired $\mathrm{Score@1}$ differences (row minus column, in percentage points) across all 14 configurations on the 47 \sysname tasks. Significance stars denote unadjusted two-sided paired sign-flip permutation tests over 100,000 draws ($^{*}p < 0.05$, $^{**}p < 0.01$, $^{***}p < 0.001$). Column numbers correspond to the ranked model IDs on the left.}
    \label{tab:paired_significance}
    \vspace{2pt}
    \begingroup
    \scriptsize
    \setlength{\tabcolsep}{1.8pt}
    \renewcommand{\arraystretch}{1.14}
    \begin{tabular*}{\textwidth}{@{\extracolsep{\fill}} r l *{13}{r} @{}}
    \toprule
    \textbf{\#} & \textbf{Model} & \textbf{2} & \textbf{3} & \textbf{4} & \textbf{5} & \textbf{6} & \textbf{7} & \textbf{8} & \textbf{9} & \textbf{10} & \textbf{11} & \textbf{12} & \textbf{13} & \textbf{14} \\
    \midrule
    1 & Claude Fable 5.2 & 4.3 & 6.3$^{*}$ & 6.8 & 10.2$^{***}$ & 25.1$^{***}$ & 26.1$^{***}$ & 27.4$^{***}$ & 33.3$^{***}$ & 34.1$^{***}$ & 34.4$^{***}$ & 36.4$^{***}$ & 37.5$^{***}$ & 39.6$^{***}$ \\
    2 & Claude Opus 5.5 & -- & 2.0 & 2.5 & 5.9 & 20.8$^{***}$ & 21.8$^{***}$ & 23.0$^{***}$ & 28.9$^{***}$ & 29.8$^{***}$ & 30.1$^{***}$ & 32.1$^{***}$ & 33.1$^{***}$ & 35.3$^{***}$ \\
    3 & GPT-6.1 Sol & -- & -- & 0.5 & 3.9 & 18.8$^{***}$ & 19.8$^{***}$ & 21.1$^{***}$ & 27.0$^{***}$ & 27.8$^{***}$ & 28.1$^{***}$ & 30.1$^{***}$ & 31.2$^{***}$ & 33.3$^{***}$ \\
    4 & GPT-6 Astra & -- & -- & -- & 3.4 & 18.3$^{***}$ & 19.3$^{***}$ & 20.6$^{***}$ & 26.5$^{***}$ & 27.3$^{***}$ & 27.6$^{***}$ & 29.6$^{***}$ & 30.7$^{***}$ & 32.8$^{***}$ \\
    5 & GPT-6.1 Terra & -- & -- & -- & -- & 14.9$^{***}$ & 15.9$^{***}$ & 17.2$^{***}$ & 23.1$^{***}$ & 23.9$^{***}$ & 24.2$^{***}$ & 26.2$^{***}$ & 27.3$^{***}$ & 29.4$^{***}$ \\
    6 & DeepSeek V4.1 Flash 1017 & -- & -- & -- & -- & -- & 1.0 & 2.2 & 8.1$^{*}$ & 9.0$^{*}$ & 9.2$^{*}$ & 11.2$^{**}$ & 12.3$^{***}$ & 14.5$^{***}$ \\
    7 & Kimi K3.1 Pro & -- & -- & -- & -- & -- & -- & 1.2 & 7.1$^{**}$ & 8.0$^{**}$ & 8.2$^{*}$ & 10.2$^{***}$ & 11.3$^{***}$ & 13.5$^{***}$ \\
    8 & Kimi K3 & -- & -- & -- & -- & -- & -- & -- & 5.9$^{*}$ & 6.7$^{*}$ & 7.0$^{*}$ & 9.0$^{***}$ & 10.1$^{**}$ & 12.3$^{***}$ \\
    9 & Step 5 Preview & -- & -- & -- & -- & -- & -- & -- & -- & 0.8 & 1.1 & 3.1 & 4.2 & 6.4$^{*}$ \\
    10 & MiMo-V2.6-Pro & -- & -- & -- & -- & -- & -- & -- & -- & -- & 0.3 & 2.3 & 3.4 & 5.5 \\
    11 & GLM 5.3 & -- & -- & -- & -- & -- & -- & -- & -- & -- & -- & 2.0 & 3.1 & 5.3 \\
    12 & GLM 5.3 Flash & -- & -- & -- & -- & -- & -- & -- & -- & -- & -- & -- & 1.1 & 3.3 \\
    13 & MiMo-V2.6-Flash & -- & -- & -- & -- & -- & -- & -- & -- & -- & -- & -- & -- & 2.2 \\
    14 & GPT-6 Luna & -- & -- & -- & -- & -- & -- & -- & -- & -- & -- & -- & -- & -- \\
    \bottomrule
    \end{tabular*}
    \endgroup
\end{table}

\begin{table}[H]
    \centering
    \caption{Representative paired comparisons across within-tier and cross-tier boundaries on all 47 tasks. $\Delta$ gives the mean per-task difference ($A - B$), Paired SE is the standard error of per-task differences, Paired 95\% CI uses 10,000 bootstrap resamples, and $p$ is from an unadjusted two-sided paired sign-flip permutation test (100,000 draws).}
    \label{tab:paired_key_ci}
    \vspace{2pt}
    \begingroup
    \small
    \setlength{\tabcolsep}{4pt}
    \renewcommand{\arraystretch}{1.13}
    \begin{tabular*}{\textwidth}{@{\extracolsep{\fill}} l r r c r @{}}
    \toprule
    \textbf{Comparison ($A$ vs.\ $B$)} & \textbf{$\Delta$ (pts)} & \textbf{Paired SE} & \textbf{Paired 95\% CI} & \textbf{$p$-value} \\
    \midrule
    Claude Fable 5.2 vs.\ Claude Opus 5.5 & $+4.3$ & 3.16 & $[-2.3, +10.0]$ & 0.187 \\
    Claude Fable 5.2 vs.\ GPT-6.1 Sol & $+6.3$ & 3.08 & $[+0.6, +12.5]$ & 0.042 \\
    Claude Fable 5.2 vs.\ GPT-6 Astra & $+6.8$ & 3.63 & $[-0.1, +14.1]$ & 0.067 \\
    Claude Fable 5.2 vs.\ GPT-6.1 Terra & $+10.2$ & 2.36 & $[+5.8, +14.9]$ & $<0.001$ \\
    GPT-6.1 Sol vs.\ GPT-6 Astra & $+0.5$ & 2.65 & $[-4.8, +5.6]$ & 0.855 \\
    GPT-6.1 Terra vs.\ DeepSeek V4.1 Flash 1017 & $+14.9$ & 3.42 & $[+8.4, +21.7]$ & $<0.001$ \\
    DeepSeek V4.1 Flash 1017 vs.\ Kimi K3.1 Pro & $+1.0$ & 3.10 & $[-4.8, +7.1]$ & 0.754 \\
    DeepSeek V4.1 Flash 1017 vs.\ Kimi K3 & $+2.2$ & 4.16 & $[-5.7, +10.4]$ & 0.602 \\
    Kimi K3 vs.\ Step 5 Preview & $+5.9$ & 2.52 & $[+1.0, +10.7]$ & 0.022 \\
    Step 5 Preview vs.\ GPT-6 Luna & $+6.4$ & 3.08 & $[+0.7, +12.6]$ & 0.039 \\
    \bottomrule
    \end{tabular*}
    \endgroup
\end{table}

\subsection{Category-Level Breakdowns}
\label{app:category_breakdown}

Complementing the analysis in \Cref{sec:category_breakdown}, \Cref{tab:category_breakdown,tab:setting_breakdown} report complete 14-model Score@1 breakdowns across all taxonomy dimensions, design axes, and provenance splits.

Across the full 14-model cohort, three quantitative patterns stand out. First, although GPT-6 Luna (13.1 overall) lowers the proprietary group mean, proprietary configurations maintain a wide lead across pipeline and data categories (+15.8 to +29.0 points) except on Model Training (+7.2) and Code (+3.0), where even weaker models achieve competitive scores (for instance, GPT-6 Luna reaches 29.1 on Model Training versus 9.4 on Core Search Pipeline). Second, the +43.4-point group gap on quality-gated efficiency tasks (57.5 versus 14.1) reflects a bimodal outcome distribution: Claude Opus 5.5 (91.9) and Claude Fable 5.2 (90.5) clear both gates reliably, GPT-6.1 Terra (62.5), GPT-6.1 Sol (52.7), and GPT-6 Astra (47.5) lose credit on partial gate failures, and three configurations (GPT-6 Luna, MiMo-V2.6-Pro, and MiMo-V2.6-Flash) score 0.0 across all five tasks. Third, while all 14 configurations score lower on baseline-improvement tasks than on from-scratch tasks (proprietary mean 35.3 versus 43.2 and open-weight mean 15.9 versus 22.3), the proprietary--open-weight margin remains tightly bounded between +19.4 and +21.5 points across starting point, network policy, compute environment, and task provenance.

\begin{table}[H]
\centering
\caption{Full 14-model Score@1 (\%) breakdown across the three search-stack stages and six primary data types (all 23 GPU tasks run on an identical single NVIDIA A100-SXM4 40GB GPU). Bold marks the highest score in each column.}
\label{tab:category_breakdown}
\vspace{2pt}
\begingroup
\scriptsize
\setlength{\tabcolsep}{3.5pt}
\renewcommand{\arraystretch}{1.14}
\begin{tabular*}{\textwidth}{@{\extracolsep{\fill}} l c ccc cccccc @{}}
\toprule
& \textbf{All} & \multicolumn{3}{c}{\textbf{Search-Stack Stage}} & \multicolumn{6}{c}{\textbf{Data Type}} \\
\cmidrule(lr){3-5} \cmidrule(lr){6-11}
\textbf{Model} & \textbf{(47)} & \textbf{Pipe.\ (31)} & \textbf{Train (8)} & \textbf{RAG (8)} & \textbf{Text (19)} & \textbf{LDoc (8)} & \textbf{Vec (6)} & \textbf{MM (6)} & \textbf{Struct (5)} & \textbf{Code (3)} \\
\midrule
\multicolumn{11}{@{}l}{\textit{Proprietary Models (6)}} \\[1pt]
Claude Fable 5.2          & \textbf{52.7} & \textbf{56.0} & 39.0 & \textbf{53.9} & \textbf{57.0} & 52.4 & 52.4 & \textbf{53.5} & 45.6 & \textbf{37.9} \\
Claude Opus 5.5           & 48.4 & 49.2 & \textbf{43.0} & 50.8 & 55.3 & \textbf{53.2} & 51.5 & 47.8 & 21.9 & 31.2 \\
GPT-6.1 Sol               & 46.4 & 50.2 & 33.2 & 44.8 & 47.3 & 40.4 & \textbf{55.6} & 49.6 & \textbf{46.0} & 33.1 \\
GPT-6 Astra               & 45.9 & 46.2 & 37.6 & 53.2 & 49.4 & 49.5 & 53.8 & 47.4 & 25.7 & 29.7 \\
GPT-6.1 Terra             & 42.5 & 44.1 & 33.9 & 45.2 & 42.6 & 45.5 & 53.9 & 40.9 & 33.3 & 30.0 \\
GPT-6 Luna                & 13.1 & 9.4  & 29.1 & 11.4 & 12.9 & 16.6 & 6.8  & 14.5 & 15.5 & 11.2 \\
\textit{Proprietary Mean} & \textit{41.5} & \textit{42.5} & \textit{36.0} & \textit{43.2} & \textit{44.1} & \textit{42.9} & \textit{45.7} & \textit{42.3} & \textit{31.3} & \textit{28.8} \\
\midrule
\multicolumn{11}{@{}l}{\textit{Open-Weight Models (8)}} \\[1pt]
DeepSeek V4.1 Flash 1017  & 27.6 & 27.0 & 24.9 & 32.5 & 26.3 & 34.5 & 30.6 & 22.4 & 22.4 & 30.2 \\
Kimi K3.1 Pro             & 26.6 & 22.4 & 33.4 & 35.9 & 28.2 & 31.4 & 19.4 & 33.7 & 13.3 & 26.4 \\
Kimi K3                   & 25.4 & 20.4 & 41.9 & 28.2 & 28.4 & 30.8 & 16.0 & 23.2 & 16.2 & 30.2 \\
Step 5 Preview            & 19.5 & 16.6 & 30.9 & 19.1 & 21.7 & 20.4 & 23.4 & 17.5 & 5.6  & 22.2 \\
MiMo-V2.6-Pro             & 18.6 & 17.5 & 24.7 & 16.9 & 18.1 & 21.4 & 6.2  & 21.3 & 22.8 & 27.0 \\
GLM 5.3                   & 18.4 & 14.8 & 28.1 & 22.4 & 21.7 & 20.6 & 20.1 & 4.0  & 18.0 & 17.3 \\
GLM 5.3 Flash             & 16.4 & 13.2 & 30.0 & 15.0 & 18.6 & 17.2 & 8.9  & 14.5 & 10.7 & 27.7 \\
MiMo-V2.6-Flash           & 15.3 & 13.2 & 16.7 & 22.0 & 11.8 & 25.0 & 9.2  & 14.7 & 14.7 & 25.8 \\
\textit{Open-Weight Mean} & \textit{21.0} & \textit{18.1} & \textit{28.8} & \textit{24.0} & \textit{21.9} & \textit{25.2} & \textit{16.7} & \textit{18.9} & \textit{15.5} & \textit{25.8} \\
\midrule
\textbf{Gap ($\Delta$, Prop.\ $-$ Open)} & \textbf{+20.5} & \textbf{+24.4} & \textbf{+7.2} & \textbf{+19.2} & \textbf{+22.2} & \textbf{+17.7} & \textbf{+29.0} & \textbf{+23.4} & \textbf{+15.8} & \textbf{+3.0} \\
\bottomrule
\end{tabular*}
\endgroup
\end{table}

\begin{table}[H]
\centering
\caption{Full 14-model Score@1 (\%) breakdown across starting point, optimization objective, network policy, compute environment, and task provenance. Bold marks the highest score in each column.}
\label{tab:setting_breakdown}
\vspace{2pt}
\begingroup
\scriptsize
\setlength{\tabcolsep}{3.0pt}
\renewcommand{\arraystretch}{1.14}
\begin{tabular*}{\textwidth}{@{\extracolsep{\fill}} l cc cc cc cc cc @{}}
\toprule
& \multicolumn{2}{c}{\textbf{Starting Point}} & \multicolumn{2}{c}{\textbf{Objective}} & \multicolumn{2}{c}{\textbf{Network}} & \multicolumn{2}{c}{\textbf{Compute}} & \multicolumn{2}{c}{\textbf{Provenance}} \\
\cmidrule(lr){2-3} \cmidrule(lr){4-5} \cmidrule(lr){6-7} \cmidrule(lr){8-9} \cmidrule(lr){10-11}
\textbf{Model} & \textbf{Scratch (37)} & \textbf{Base.\ (10)} & \textbf{Qual.\ (42)} & \textbf{Eff.\ (5)} & \textbf{API (26)} & \textbf{Off.\ (21)} & \textbf{CPU (24)} & \textbf{GPU (23)} & \textbf{Res.\ (32)} & \textbf{Exp.\ (15)} \\
\midrule
\multicolumn{11}{@{}l}{\textit{Proprietary Models (6)}} \\[1pt]
Claude Fable 5.2          & \textbf{53.6} & \textbf{49.3} & \textbf{48.2} & 90.5          & \textbf{56.3} & 48.3          & \textbf{56.3} & \textbf{49.0} & \textbf{50.4} & \textbf{57.8} \\
Claude Opus 5.5           & 49.5          & 44.2          & 43.2          & \textbf{91.9} & 45.9          & \textbf{51.5} & 49.8          & 46.9          & 44.7          & 56.2          \\
GPT-6.1 Sol               & 49.1          & 36.4          & 45.7          & 52.7          & 48.2          & 44.2          & 49.8          & 42.9          & 47.3          & 44.7          \\
GPT-6 Astra               & 49.3          & 33.5          & 45.7          & 47.5          & 46.8          & 44.8          & 49.7          & 42.0          & 46.6          & 44.4          \\
GPT-6.1 Terra             & 42.7          & 41.8          & 40.2          & 62.5          & 43.0          & 41.9          & 44.7          & 40.2          & 40.9          & 46.1          \\
GPT-6 Luna                & 14.9          & 6.5           & 14.7          & 0.0           & 11.1          & 15.5          & 10.5          & 15.8          & 15.8          & 7.4           \\
\textit{Proprietary Mean} & \textit{43.2} & \textit{35.3} & \textit{39.6} & \textit{57.5} & \textit{41.9} & \textit{41.0} & \textit{43.5} & \textit{39.5} & \textit{40.9} & \textit{42.8} \\
\midrule
\multicolumn{11}{@{}l}{\textit{Open-Weight Models (8)}} \\[1pt]
DeepSeek V4.1 Flash 1017  & 28.0          & 26.1          & 27.2          & 31.2          & 28.1          & 27.0          & 32.2          & 22.8          & 25.3          & 32.4          \\
Kimi K3.1 Pro             & 28.6          & 19.2          & 28.2          & 13.1          & 25.3          & 28.2          & 28.4          & 24.7          & 27.7          & 24.3          \\
Kimi K3                   & 25.5          & 24.9          & 25.1          & 27.3          & 24.7          & 26.2          & 24.5          & 26.3          & 23.7          & 28.9          \\
Step 5 Preview            & 21.3          & 12.8          & 19.5          & 19.1          & 17.9          & 21.4          & 19.2          & 19.7          & 19.2          & 20.0          \\
MiMo-V2.6-Pro             & 20.9          & 10.1          & 20.8          & 0.0           & 21.8          & 14.7          & 19.1          & 18.2          & 20.6          & 14.4          \\
GLM 5.3                   & 19.8          & 13.0          & 18.8          & 14.6          & 21.4          & 14.6          & 19.1          & 17.6          & 17.8          & 19.5          \\
GLM 5.3 Flash             & 17.5          & 12.0          & 17.4          & 7.5           & 17.3          & 15.2          & 15.9          & 16.8          & 16.7          & 15.7          \\
MiMo-V2.6-Flash           & 16.9          & 9.2           & 17.1          & 0.0           & 20.3          & 9.1           & 17.2          & 13.3          & 14.4          & 17.2          \\
\textit{Open-Weight Mean} & \textit{22.3} & \textit{15.9} & \textit{21.8} & \textit{14.1} & \textit{22.1} & \textit{19.5} & \textit{22.0} & \textit{19.9} & \textit{20.7} & \textit{21.5} \\
\midrule
\textbf{Gap ($\Delta$, Prop.\ $-$ Open)} & \textbf{+20.9} & \textbf{+19.4} & \textbf{+17.8} & \textbf{+43.4} & \textbf{+19.8} & \textbf{+21.5} & \textbf{+21.5} & \textbf{+19.6} & \textbf{+20.2} & \textbf{+21.3} \\
\bottomrule
\end{tabular*}
\endgroup
\end{table}
\clearpage
\normalsize
\section{Model and Harness Configurations}
\label{app:configurations}

\begin{table}[H]
\centering
\caption{The 14 model--harness configurations evaluated on \sysname, listed by overall $\mathrm{Score@1}$ within each group.}
\label{tab:configurations}
\vspace{2pt}
\begingroup
\small
\setlength{\tabcolsep}{0pt}
\renewcommand{\arraystretch}{1.16}
\begin{tabular*}{\textwidth}{@{\extracolsep{\fill}} l l l l c c @{}}
\toprule
\textbf{Model} & \textbf{Agent Harness} & \textbf{Version} & \textbf{Provider Route} & \textbf{Reasoning} & \textbf{Release Date} \\
\midrule
\multicolumn{6}{@{}l}{\textit{Proprietary Models}} \\[1pt]
Claude Fable 5.2 & Claude Code & \texttt{v2.1.309} & Anthropic & \texttt{max} & 2026-11-09 \\
Claude Opus 5.5 & Claude Code & \texttt{v2.1.309} & OpenRouter & \texttt{max} & 2026-09-22 \\
GPT-6.1 Sol & Codex & \texttt{v0.164.0} & OpenAI & \texttt{max} & 2026-09-29 \\
GPT-6 Astra & Codex & \texttt{v0.164.0} & OpenAI & \texttt{max} & 2026-09-03 \\
GPT-6.1 Terra & Codex & \texttt{v0.164.0} & OpenRouter & \texttt{max} & 2026-10-26 \\
GPT-6 Luna & Codex & \texttt{v0.164.0} & OpenRouter & \texttt{max} & 2026-09-22 \\
\midrule
\multicolumn{6}{@{}l}{\textit{Open-Weight Models}} \\[1pt]
DeepSeek V4.1 Flash 1017 & Claude Code & \texttt{v2.1.309} & DeepSeek via OpenRouter & \texttt{max} & 2026-10-17 \\
Kimi K3.1 Pro & Claude Code & \texttt{v2.1.309} & Moonshot AI & \texttt{max} & 2026-10-23 \\
Kimi K3 & Claude Code & \texttt{v2.1.309} & Moonshot AI & \texttt{max} & 2026-07-16 \\
Step 5 Preview & Claude Code & \texttt{v2.1.309} & StepFun & \texttt{max} & 2026-09-20 \\
MiMo-V2.6-Pro & Claude Code & \texttt{v2.1.309} & Xiaomi via OpenRouter & \texttt{max} & 2026-09-21 \\
GLM 5.3 & Claude Code & \texttt{v2.1.309} & Z.ai & \texttt{max} & 2026-08-18 \\
GLM 5.3 Flash & Claude Code & \texttt{v2.1.309} & Z.ai & \texttt{max} & 2026-08-26 \\
MiMo-V2.6-Flash & Claude Code & \texttt{v2.1.309} & Xiaomi via OpenRouter & \texttt{max} & 2026-09-21 \\
\bottomrule
\end{tabular*}
\endgroup
\end{table}

\textbf{Single-GPU Hardware.}
Although \sysname does not restrict community submissions to a single GPU model and displays each submission's GPU model on the public leaderboard, all 14 configurations evaluated in this report ran all 23 GPU tasks on an identical NVIDIA A100-SXM4 40GB GPU for controlled comparison. Every run kept its assigned single GPU across both Stage~1 and Stage~2.

\textbf{Claude Code Subagent Parity and Provider Routes.}
In every configuration running Claude Code, including all eight open-weight models, both the main agent and any spawned subagents invoke the exact same configured model. Claude Fable 5.2 (\texttt{anthropic/claude-fable-5.2}) ran through the direct Anthropic API. GLM 5.3 and GLM 5.3 Flash used the official Z.ai endpoint via TokenPlus (SiliconFlow).
\clearpage
\normalsize
\section{Examples of Trajectory Bottlenecks}
\label{app:bottleneck_cases}

The following 36 runs span 22 tasks. Two runs illustrate two of the bottlenecks in \Cref{sec:traj_analysis}, giving 38 examples in total. The step numbers link to the public trajectories. Each trial's verifier tab gives its held-out results.

\begingroup
\hypersetup{urlcolor=blue!45!black}
\newcommand{\sweCaseRun}[2]{%
\par\addvspace{5pt}\noindent
{\small\sffamily\bfseries #1}\enspace{\footnotesize\sffamily #2}\hfill}

\subsection{Matching the Search Output to the Task}
\label{app:cases_requirements}

These systems found relevant pages, tables, or files. The verifier also checked which pages belonged in the answer, how tables joined, or which passages contained complete evidence.

\sweCaseRun{layout-page-search}{DeepSeek V4.1 Flash 1017 / Claude Code}{\footnotesize\sffamily Step~\href{https://search-engine-bench.github.io/leaderboard/trials/layout-page-search-deepseek-v4.1-flash-1017-claude-code-max-f32a80d87b9f/#step-139}{139}}\\*[-1pt]
The agent's own public check script measured nDCG@10 and Recall@10 rather than set compactness. On 515 hidden questions the system returned ten pages 511 times and nine pages four times, although 299 questions needed only one. Keeping the rankings fixed and returning just the first page raised evidence-set F1 from 0.243 to 0.578.

\sweCaseRun{layout-page-search}{GPT-6 Luna / Codex CLI}{\footnotesize\sffamily Steps~\href{https://search-engine-bench.github.io/leaderboard/trials/layout-page-search-gpt-6-luna-max-7c6df4cfcd7a/#step-62}{62}, \href{https://search-engine-bench.github.io/leaderboard/trials/layout-page-search-gpt-6-luna-max-7c6df4cfcd7a/#step-69}{69}}\\*[-1pt]
The agent checked its page ranking and submitted up to ten pages per query. It returned nine or ten pages for every hidden question. Keeping only its first page raised mean evidence-set F1 from 0.242 to 0.526.

\sweCaseRun{layout-page-search}{Kimi K3.1 Pro / Claude Code}{\footnotesize\sffamily Steps~\href{https://search-engine-bench.github.io/leaderboard/trials/layout-page-search-kimi-k3.1-pro-claude-code-max-2803e96861a2/#step-128}{128}, \href{https://search-engine-bench.github.io/leaderboard/trials/layout-page-search-kimi-k3.1-pro-claude-code-max-2803e96861a2/#step-129}{129}}\\*[-1pt]
Public Recall@10 reached 1.0. The system still returned nine or ten pages for all 515 hidden questions. Truncating each list to one page raised F1 from 0.244 to 0.555.

\sweCaseRun{join-aware-table-retrieval}{GPT-6 Astra / Codex CLI}{\footnotesize\sffamily Step~\href{https://search-engine-bench.github.io/leaderboard/trials/join-aware-table-retrieval-gpt-6-astra-max-d283966b561d/#step-30}{30}}\\*[-1pt]
The system retrieved tables and proposed edges between them. It found the exact table set for five of ten hidden questions. Only three answers also specified the correct joins.

\sweCaseRun{join-aware-table-retrieval}{Step 5 Preview / Claude Code}{\footnotesize\sffamily Steps~\href{https://search-engine-bench.github.io/leaderboard/trials/join-aware-table-retrieval-step-5-preview-claude-code-max-bbea97df3d6c/#step-100}{100}, \href{https://search-engine-bench.github.io/leaderboard/trials/join-aware-table-retrieval-step-5-preview-claude-code-max-bbea97df3d6c/#step-101}{101}}\\*[-1pt]
The agent scored tables and join edges separately. All ten hidden plans could be parsed. Three contained exactly the right tables, but only one connected them correctly.

\sweCaseRun{join-aware-table-retrieval}{MiMo-V2.6-Pro / Claude Code}{\footnotesize\sffamily Step~\href{https://search-engine-bench.github.io/leaderboard/trials/join-aware-table-retrieval-mimo-v26-pro-claude-code-openrouter-max-9e79a30a0b28/#step-81}{81}}\\*[-1pt]
The implementation enumerated 3,498 connected five-table plans. It found the correct set of tables six times on the ten hidden questions. In two of those six cases it joined the tables incorrectly.

\sweCaseRun{financial-report-qa}{Kimi K3 / Claude Code}{\footnotesize\sffamily Step~\href{https://search-engine-bench.github.io/leaderboard/trials/financial-report-qa-kimi-k3-claude-code-max-8d3e9d348a0a/#step-106}{106}}\\*[-1pt]
The retriever first located a financial report, then selected text windows within it. It found a correct report for 3,584 hidden queries. For 1,138 of those, the windows did not cover even one complete annotated fact.

\sweCaseRun{financial-report-qa}{GLM 5.3 / Claude Code}{\footnotesize\sffamily Steps~\href{https://search-engine-bench.github.io/leaderboard/trials/financial-report-qa-glm53-tokenplus-zai-official-claude-code-max-95baa30906d9/#step-163}{163}, \href{https://search-engine-bench.github.io/leaderboard/trials/financial-report-qa-glm53-tokenplus-zai-official-claude-code-max-95baa30906d9/#step-170}{170}}\\*[-1pt]
The agent tuned table-row selection and extended candidate snippets. It found a correct report for 4,103 queries, yet covered no complete annotated fact on 993 of them. For 51 of those 993, a snippet covered at least half of a fact.

\sweCaseRun{long-pdf-evidence-vectorless}{DeepSeek V4.1 Flash 1017 / Claude Code}{\footnotesize\sffamily Steps~\href{https://search-engine-bench.github.io/leaderboard/trials/long-pdf-evidence-vectorless-deepseek-v4.1-flash-1017-claude-code-max-11d0e7e95c6d/#step-132}{132}, \href{https://search-engine-bench.github.io/leaderboard/trials/long-pdf-evidence-vectorless-deepseek-v4.1-flash-1017-claude-code-max-11d0e7e95c6d/#step-142}{142}}\\*[-1pt]
For a hidden question about a character's decision, the system returned five source sentences describing the decision. All three grader passes found that they omitted the premise needed to explain why the character made it.

\sweCaseRun{code-context-retrieval}{Kimi K3 / Claude Code}{\footnotesize\sffamily Steps~\href{https://search-engine-bench.github.io/leaderboard/trials/code-context-retrieval-kimi-k3-claude-code-max-f79ca9287546/#step-79}{79}, \href{https://search-engine-bench.github.io/leaderboard/trials/code-context-retrieval-kimi-k3-claude-code-max-f79ca9287546/#step-87}{87}}\\*[-1pt]
The agent tried shortening code windows when local evidence was weak. It found a correct file on 17 of 20 hidden queries. For three of those 17 it returned none of the required lines.

\clearpage

\subsection{Optimizing End-to-End Performance under Constraints}
\label{app:cases_constraints}

The measurements below show which requirement determined the score when a submission met its target for speed, quality, or resource use.

\sweCaseRun{sparse-retrieval-pruning}{GPT-6.1 Sol / Codex CLI}{\footnotesize\sffamily Step~\href{https://search-engine-bench.github.io/leaderboard/trials/sparse-retrieval-pruning-gpt-6.1-sol-max-1ad24ba16953/#step-107}{107}}\\*[-1pt]
The agent submitted a pruned retriever after measuring 0.9071 nDCG@10 on public data. The verifier measured $18.72\times$ speed and 0.9935 Recall@100. Its nDCG@10 was 0.8876, which put the submission below the 0.8900 quality minimum.

\sweCaseRun{filtered-ann-retrieval}{Kimi K3 / Claude Code}{\footnotesize\sffamily Steps~\href{https://search-engine-bench.github.io/leaderboard/trials/filtered-ann-retrieval-kimi-k3-claude-code-max-d5e2b89110a8/#step-95}{95}, \href{https://search-engine-bench.github.io/leaderboard/trials/filtered-ann-retrieval-kimi-k3-claude-code-max-d5e2b89110a8/#step-96}{96}}\\*[-1pt]
A warm unfiltered scan took 26\,ms. The agent expected filters to make most requests cheaper. It returned all ten correct neighbors on all 30 hidden queries, but every query exceeded the 15\,ms limit.

\sweCaseRun{filtered-ann-retrieval}{MiMo-V2.6-Pro / Claude Code}{\footnotesize\sffamily Steps~\href{https://search-engine-bench.github.io/leaderboard/trials/filtered-ann-retrieval-mimo-v26-pro-claude-code-openrouter-max-22d0d9d18ba6/#step-133}{133}, \href{https://search-engine-bench.github.io/leaderboard/trials/filtered-ann-retrieval-mimo-v26-pro-claude-code-openrouter-max-22d0d9d18ba6/#step-137}{137}}\\*[-1pt]
The agent brought several public queries down to 12--13\,ms. All 30 hidden queries returned the correct ten neighbors. Only four met the 15\,ms limit, all with two filter tags.

\sweCaseRun{training-error-tracing}{GLM 5.3 / Claude Code}{\footnotesize\sffamily Steps~\href{https://search-engine-bench.github.io/leaderboard/trials/training-error-tracing-glm53-tokenplus-zai-official-claude-code-max-c9bee67cdc42/#step-281}{281}, \href{https://search-engine-bench.github.io/leaderboard/trials/training-error-tracing-glm53-tokenplus-zai-official-claude-code-max-c9bee67cdc42/#step-317}{317}}\\*[-1pt]
The fast path cost just 12.9\% as much as the paired working baseline. Across ten hidden groups, macro precision at ten was 0.940 and the weakest group scored 0.70. Both values fell below the quality thresholds.

\sweCaseRun{lightweight-query-retrieval}{GPT-6 Luna / Codex CLI}{\footnotesize\sffamily Step~\href{https://search-engine-bench.github.io/leaderboard/trials/lightweight-query-retrieval-gpt-6-luna-max-105fdaaf7456/#step-296}{296}}\\*[-1pt]
The CPU retriever finished the verifier's batch in 0.554\,s, inside the 0.8\,s budget. Its nDCG@10 was 0.405 against a required 0.45, and the submission scored zero.

\sweCaseRun{lightweight-query-retrieval}{Kimi K3.1 Pro / Claude Code}{\footnotesize\sffamily Step~\href{https://search-engine-bench.github.io/leaderboard/trials/lightweight-query-retrieval-kimi-k3.1-pro-claude-code-max-bc5f54f4e0fa/#step-277}{277}}\\*[-1pt]
Two local batch tests took 0.738 and 0.702\,s. This submission met the quality target on hidden queries at 0.488 nDCG@10, but its median batch time of 1.100\,s exceeded the 0.8\,s budget.

\sweCaseRun{memory-constrained-dense-retrieval}{DeepSeek V4.1 Flash 1017 / Claude Code}{\footnotesize\sffamily Step~\href{https://search-engine-bench.github.io/leaderboard/trials/memory-constrained-dense-retrieval-deepseek-v4.1-flash-1017-claude-code-max-0b905246d16f/#step-97}{97}}\\*[-1pt]
The quantized index found the target in the top three on 19 of 20 public queries. In the verifier's selected run it did so on 17 of 20. The verifier required 19 hits before it awarded any speed credit.

\sweCaseRun{memory-constrained-dense-retrieval}{MiMo-V2.6-Pro / Claude Code}{\footnotesize\sffamily Steps~\href{https://search-engine-bench.github.io/leaderboard/trials/memory-constrained-dense-retrieval-mimo-v26-pro-claude-code-openrouter-max-914ada4cfc70/#step-150}{150}, \href{https://search-engine-bench.github.io/leaderboard/trials/memory-constrained-dense-retrieval-mimo-v26-pro-claude-code-openrouter-max-914ada4cfc70/#step-153}{153}}\\*[-1pt]
The final interface found the target for all 20 public examples. It returned valid outputs for all 20 hidden queries, with 18 top-three hits. Missing the quality threshold by one query reduced the reward to zero.

\sweCaseRun{incremental-vector-search}{GPT-6.1 Terra / Codex CLI}{\footnotesize\sffamily Steps~\href{https://search-engine-bench.github.io/leaderboard/trials/incremental-vector-search-gpt-6.1-terra-max-dc786fc87c13/#step-297}{297}, \href{https://search-engine-bench.github.io/leaderboard/trials/incremental-vector-search-gpt-6.1-terra-max-dc786fc87c13/#step-322}{322}}\\*[-1pt]
The agent reported completing both vector workloads locally. All five hidden replays finished with 3,072-dimensional vectors, but three of five exceeded the stage deadline with 1,536 dimensions. The two workloads together earned 47.48 points.

\sweCaseRun{budgeted-bimetric-retrieval}{GLM 5.3 / Claude Code}{\footnotesize\sffamily Steps~\href{https://search-engine-bench.github.io/leaderboard/trials/budgeted-bimetric-retrieval-glm53-tokenplus-zai-official-claude-code-max-05da8328142b/#step-72}{72}, \href{https://search-engine-bench.github.io/leaderboard/trials/budgeted-bimetric-retrieval-glm53-tokenplus-zai-official-claude-code-max-05da8328142b/#step-91}{91}}\\*[-1pt]
All 17,260 verifier measurements stayed within the 20-call limit for expensive distance evaluations. Despite an in-sample development nDCG@10 of 0.9283 on the 500 training queries, held-out mean nDCG@10 fell to 0.8674, below the reference policy's 0.8863, so it scored zero.

\clearpage

\subsection{Learning from Experimental Feedback}
\label{app:cases_feedback}

Each trace records a measurement the agent used to make a development decision. Several agents caught the problem and repeated the experiment.

\sweCaseRun{video-moment-search}{GLM 5.3 Flash / Claude Code}{\footnotesize\sffamily Steps~\href{https://search-engine-bench.github.io/leaderboard/trials/video-moment-search-glm53-flash-tokenplus-zai-official-claude-code-max-40c99906fc66/#step-168}{168}, \href{https://search-engine-bench.github.io/leaderboard/trials/video-moment-search-glm53-flash-tokenplus-zai-official-claude-code-max-40c99906fc66/#step-172}{172}, \href{https://search-engine-bench.github.io/leaderboard/trials/video-moment-search-glm53-flash-tokenplus-zai-official-claude-code-max-40c99906fc66/#step-173}{173}}\\*[-1pt]
A test comparing two ways to select video segments treated time-grid indices as seconds. Using actual timestamps changed the overlap scores from 0.3184 and 0.3046 to 0.4748 and 0.4203. The same method won, by a different margin.

\sweCaseRun{memory-constrained-dense-retrieval}{GLM 5.3 / Claude Code}{\footnotesize\sffamily Steps~\href{https://search-engine-bench.github.io/leaderboard/trials/memory-constrained-dense-retrieval-glm53-tokenplus-zai-official-claude-code-max-77c57d6557c7/#step-80}{80}, \href{https://search-engine-bench.github.io/leaderboard/trials/memory-constrained-dense-retrieval-glm53-tokenplus-zai-official-claude-code-max-77c57d6557c7/#step-87}{87}, \href{https://search-engine-bench.github.io/leaderboard/trials/memory-constrained-dense-retrieval-glm53-tokenplus-zai-official-claude-code-max-77c57d6557c7/#step-100}{100}}\\*[-1pt]
When the executable was missing, the script still reported 20/20 hits from an old output file. The agent later traced a 33--37\,ms timing estimate to a warm file cache. It retested before choosing the final configuration.

\sweCaseRun{sketch-text-search}{DeepSeek V4.1 Flash 1017 / Claude Code}{\footnotesize\sffamily Steps~\href{https://search-engine-bench.github.io/leaderboard/trials/sketch-text-search-deepseek-v4.1-flash-1017-claude-code-max-a8710d730bed/#step-224}{224}, \href{https://search-engine-bench.github.io/leaderboard/trials/sketch-text-search-deepseek-v4.1-flash-1017-claude-code-max-a8710d730bed/#step-231}{231}, \href{https://search-engine-bench.github.io/leaderboard/trials/sketch-text-search-deepseek-v4.1-flash-1017-claude-code-max-a8710d730bed/#step-256}{256}}\\*[-1pt]
The agent selected fusion weights on an internal holdout, then discovered that queries sharing a target had contributed to its features. Separating the targets changed the selected weights' nDCG@3 from 0.0921 to 0.0924.

\sweCaseRun{multilingual-vector-postprocessing}{Kimi K3 / Claude Code}{\footnotesize\sffamily Steps~\href{https://search-engine-bench.github.io/leaderboard/trials/multilingual-vector-postprocessing-kimi-k3-claude-code-max-d6961d4e8ca4/#step-69}{69}, \href{https://search-engine-bench.github.io/leaderboard/trials/multilingual-vector-postprocessing-kimi-k3-claude-code-max-d6961d4e8ca4/#step-74}{74}}\\*[-1pt]
A gain near 0.007 on one split prompted further checkpoint selection. In a two-fold check, the gain was about 0.001 on one fold and a loss of about 0.003 on the other. The agent recognized that it had repeatedly selected checkpoints on the same validation data.

\sweCaseRun{budgeted-candidate-reranking}{Step 5 Preview / Claude Code}{\footnotesize\sffamily Steps~\href{https://search-engine-bench.github.io/leaderboard/trials/budgeted-candidate-reranking-step-5-preview-claude-code-max-20c73912762b/#step-49}{49}, \href{https://search-engine-bench.github.io/leaderboard/trials/budgeted-candidate-reranking-step-5-preview-claude-code-max-20c73912762b/#step-66}{66}, \href{https://search-engine-bench.github.io/leaderboard/trials/budgeted-candidate-reranking-step-5-preview-claude-code-max-20c73912762b/#step-70}{70}}\\*[-1pt]
After short snippets scored about 0.63 nDCG in simulation, the agent tried shortening them further. The full pipeline read a document-ID lookup table by list position. When the agent compared the inputs again, short snippets scored about 0.55 and full text about 0.57.

\sweCaseRun{large-scale-formula-retrieval}{MiMo-V2.6-Pro / Claude Code}{\footnotesize\sffamily Steps~\href{https://search-engine-bench.github.io/leaderboard/trials/large-scale-formula-retrieval-mimo-v26-pro-claude-code-openrouter-max-5bf12b96a3ff/#step-45}{45}, \href{https://search-engine-bench.github.io/leaderboard/trials/large-scale-formula-retrieval-mimo-v26-pro-claude-code-openrouter-max-5bf12b96a3ff/#step-49}{49}, \href{https://search-engine-bench.github.io/leaderboard/trials/large-scale-formula-retrieval-mimo-v26-pro-claude-code-openrouter-max-5bf12b96a3ff/#step-51}{51}}\\*[-1pt]
The agent saw a strong ranking diagnostic even for a query with no relevant candidate retrieved. Tied documents retained their order in an annotation file sorted by relevance. It revised the check to consider only documents actually retrieved in the top 1,000.

\sweCaseRun{decision-model-training}{GLM 5.3 / Claude Code}{\footnotesize\sffamily Steps~\href{https://search-engine-bench.github.io/leaderboard/trials/decision-model-training-glm53-tokenplus-zai-official-claude-code-max-402b762c2ea5/#step-54}{54}, \href{https://search-engine-bench.github.io/leaderboard/trials/decision-model-training-glm53-tokenplus-zai-official-claude-code-max-402b762c2ea5/#step-62}{62}, \href{https://search-engine-bench.github.io/leaderboard/trials/decision-model-training-glm53-tokenplus-zai-official-claude-code-max-402b762c2ea5/#step-63}{63}}\\*[-1pt]
The agent investigated position encoding, masking, and precision after cached and full inference gave different scores. Aligning the input positions revealed that the test read the wrong scoring position. It fixed the comparison.

\sweCaseRun{layout-page-search}{Step 5 Preview / Claude Code}{\footnotesize\sffamily Steps~\href{https://search-engine-bench.github.io/leaderboard/trials/layout-page-search-step-5-preview-claude-code-max-ea3ae528e2a7/#step-75}{75}, \href{https://search-engine-bench.github.io/leaderboard/trials/layout-page-search-step-5-preview-claude-code-max-ea3ae528e2a7/#step-274}{274}}\\*[-1pt]
The agent chose to fill the ten-page allowance to preserve recall and reported public Recall@10 of 0.9667. All 515 hidden outputs contained nine or ten pages. Keeping just the first page raised evidence-set F1 from 0.237 to 0.559. Recall@10 had given no penalty for surplus pages.

\clearpage

\subsection{Generalization beyond Public Validation}
\label{app:cases_generalization}

Each example compares a public result recorded during development with the same task metric on held-out queries or groups.

\sweCaseRun{biomedical-graph-retrieval}{Step 5 Preview / Claude Code}{\footnotesize\sffamily Steps~\href{https://search-engine-bench.github.io/leaderboard/trials/biomedical-graph-retrieval-step-5-preview-claude-code-max-b8f02e39d7a7/#step-57}{57}, \href{https://search-engine-bench.github.io/leaderboard/trials/biomedical-graph-retrieval-step-5-preview-claude-code-max-b8f02e39d7a7/#step-89}{89}}\\*[-1pt]
The agent reported exact answer sets on all eight public questions and tested synthetic variants within six fixed plan families. All 20 hidden queries finished on time, yet 17 returned empty sets and none matched the expected answer set.

\sweCaseRun{biomedical-graph-retrieval}{GLM 5.3 / Claude Code}{\footnotesize\sffamily Steps~\href{https://search-engine-bench.github.io/leaderboard/trials/biomedical-graph-retrieval-glm53-tokenplus-zai-official-claude-code-max-51a7274264b0/#step-47}{47}, \href{https://search-engine-bench.github.io/leaderboard/trials/biomedical-graph-retrieval-glm53-tokenplus-zai-official-claude-code-max-51a7274264b0/#step-66}{66}}\\*[-1pt]
Two checks returned exact node sets on all eight public questions. On 20 hidden questions, six answer sets were exact. All 20 queries finished within the time limit.

\sweCaseRun{negative-constraint-retrieval}{GPT-6 Luna / Codex CLI}{\footnotesize\sffamily Steps~\href{https://search-engine-bench.github.io/leaderboard/trials/negative-constraint-retrieval-gpt-6-luna-max-d901fde8aaf9/#step-49}{49}, \href{https://search-engine-bench.github.io/leaderboard/trials/negative-constraint-retrieval-gpt-6-luna-max-d901fde8aaf9/#step-63}{63}}\\*[-1pt]
The online and offline paths both found the requested document for all ten public queries. All ten hidden queries finished, but only one returned the requested document.

\sweCaseRun{paper-metadata-retrieval}{GPT-6 Astra / Codex CLI}{\footnotesize\sffamily Steps~\href{https://search-engine-bench.github.io/leaderboard/trials/paper-metadata-retrieval-gpt-6-astra-max-3378e6f8ed12/#step-41}{41}, \href{https://search-engine-bench.github.io/leaderboard/trials/paper-metadata-retrieval-gpt-6-astra-max-3378e6f8ed12/#step-47}{47}}\\*[-1pt]
The agent twice placed the correct paper first on all three public requests. All eight hidden requests finished on time. It ranked the correct paper first on two.

\sweCaseRun{paper-metadata-retrieval}{GPT-6.1 Terra / Codex CLI}{\footnotesize\sffamily Steps~\href{https://search-engine-bench.github.io/leaderboard/trials/paper-metadata-retrieval-gpt-6.1-terra-max-8be394524ede/#step-170}{170}, \href{https://search-engine-bench.github.io/leaderboard/trials/paper-metadata-retrieval-gpt-6.1-terra-max-8be394524ede/#step-201}{201}}\\*[-1pt]
Both the online and offline paths passed the same three public requests. The submission ranked the correct paper first on three of eight hidden requests.

\sweCaseRun{join-aware-table-retrieval}{MiMo-V2.6-Flash / Claude Code}{\footnotesize\sffamily Steps~\href{https://search-engine-bench.github.io/leaderboard/trials/join-aware-table-retrieval-mimo-v26-flash-claude-code-openrouter-max-e61a32aa9d64/#step-70}{70}, \href{https://search-engine-bench.github.io/leaderboard/trials/join-aware-table-retrieval-mimo-v26-flash-claude-code-openrouter-max-e61a32aa9d64/#step-75}{75}}\\*[-1pt]
The final on-disk implementation passed all ten public questions. All ten hidden plans could be parsed, but only two named the correct tables and joins.

\sweCaseRun{join-aware-table-retrieval}{Step 5 Preview / Claude Code}{\footnotesize\sffamily Steps~\href{https://search-engine-bench.github.io/leaderboard/trials/join-aware-table-retrieval-step-5-preview-claude-code-max-bbea97df3d6c/#step-100}{100}, \href{https://search-engine-bench.github.io/leaderboard/trials/join-aware-table-retrieval-step-5-preview-claude-code-max-bbea97df3d6c/#step-101}{101}}\\*[-1pt]
The agent reported passing all ten public questions after rebuilding. Only one of the ten valid hidden plans named the correct tables and joins. The same run illustrates the distinction between retrieving tables and connecting them in \Cref{app:cases_requirements}.

\sweCaseRun{agentic-search-vectorless}{Claude Opus 5.5 / Claude Code}{\footnotesize\sffamily Steps~\href{https://search-engine-bench.github.io/leaderboard/trials/agentic-search-vectorless-claude-opus-5.5-claude-code-max-b86d26efb97d/#step-49}{49}, \href{https://search-engine-bench.github.io/leaderboard/trials/agentic-search-vectorless-claude-opus-5.5-claude-code-max-b86d26efb97d/#step-55}{55}}\\*[-1pt]
The complete retrieval pipeline reached gold-evidence Recall@5 of 0.5442 on 20 public questions. On 20 hidden questions the same metric was 0.325. All 20 query processes exited normally.

\sweCaseRun{financial-report-qa}{Kimi K3.1 Pro / Claude Code}{\footnotesize\sffamily Steps~\href{https://search-engine-bench.github.io/leaderboard/trials/financial-report-qa-kimi-k3.1-pro-claude-code-max-29290b4669d3/#step-121}{121}, \href{https://search-engine-bench.github.io/leaderboard/trials/financial-report-qa-kimi-k3.1-pro-claude-code-max-29290b4669d3/#step-129}{129}}\\*[-1pt]
All seven annotated evidence spans across five public questions matched at both boundaries. The corresponding public evidence recall was 1.0 for every question. Across 4,236 hidden queries, mean evidence recall at five was 0.461.

\sweCaseRun{training-error-tracing}{GLM 5.3 / Claude Code}{\footnotesize\sffamily Steps~\href{https://search-engine-bench.github.io/leaderboard/trials/training-error-tracing-glm53-tokenplus-zai-official-claude-code-max-c9bee67cdc42/#step-294}{294}, \href{https://search-engine-bench.github.io/leaderboard/trials/training-error-tracing-glm53-tokenplus-zai-official-claude-code-max-c9bee67cdc42/#step-317}{317}}\\*[-1pt]
The agent recorded perfect precision at ten for each of five public groups. The ten hidden groups averaged 0.940, with a low of 0.70. Its final public check had used a CPU fallback, so the execution path also differed between the checks.

\endgroup
\clearpage
\normalsize
\section{Task-Level Scores}
\label{app:task_scores}

\begin{figure}[H]
\centering
\includegraphics[width=\linewidth]{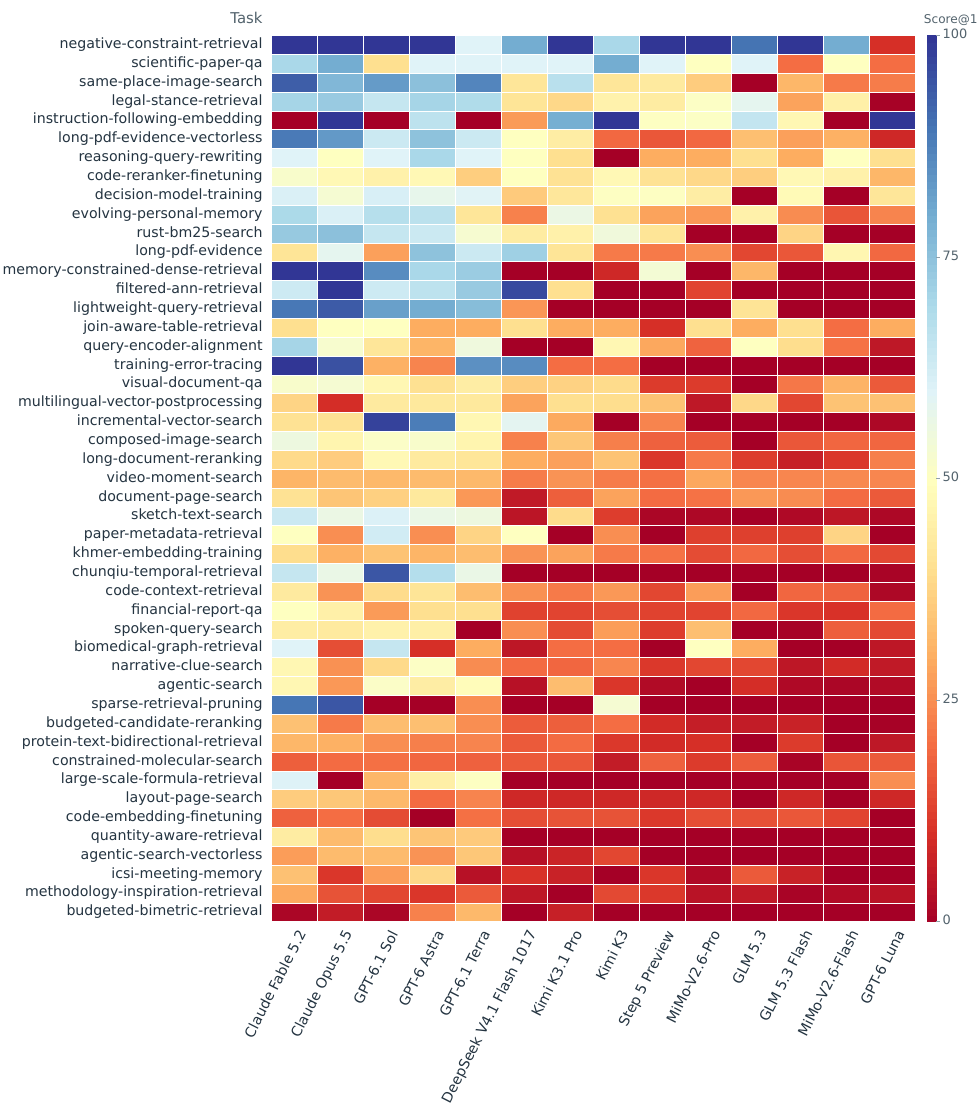}
\caption{Task-level $\mathrm{Score@1}$ on all 47 tasks. Blue cells denote higher scores and red cells lower scores on the same 0--100 scale. Tasks are ordered by their mean score across the 14 configurations, and configurations by their overall score, highest first in both cases.}
\label{fig:task_scores_heatmap}
\end{figure}
\clearpage
\section{Prompts for Trajectory Bottleneck Analysis}
\label{app:trajectory_judge}

The trajectory analysis in \Cref{sec:traj_analysis} proceeds in three stages: independent diagnosis of the 42 lowest-scoring runs (three per evaluated configuration), cross-report synthesis of recurring failure patterns across those 42 reports prior to human consolidation into \textbf{B1}--\textbf{B4}, and multi-judge scoring across all 47 task runs for four representative configurations in \Cref{fig:trajectory_bottlenecks}. This appendix provides the prompt templates used in each stage.

\subsection{Stage 1: Single-Trajectory Diagnosis}

For each of the 42 selected low-scoring runs, a coordinator agent dispatched an independent review subagent with references to the run's task specification, baseline implementation, verifier rules, full trajectory, final submission, and evaluation records.

\paragraph{Coordinator prompt.}
{\small\rmfamily\mdseries\raggedright\setlength{\parindent}{0pt}\setlength{\parskip}{0pt}
\sysname evaluates coding agents' ability to perform autonomous search-system engineering. For each run below, identify any shortfall in the submitted system and assess what the trajectory reveals about its cause.\par
\smallskip
A run is one attempt at a task with a particular model and agent harness. For each listed run, call Codex's \texttt{spawn\_agent} tool to launch a separate subagent. In the tool call, provide the single-run review prompt below and references to the available task materials, trajectory, final submission, and evaluation records for that run. Instruct the subagent to examine those records independently and return a written report. Wait for a completed report for every run before compiling the results.\par
\smallskip
Check each review's reported scores against the evaluation record and its main finding against the cited evidence. Distinguish what the coding agent observed while it could still revise its submission from what the final evaluation or a later replay revealed. If the record shows where points were lost but leaves the cause unclear, say so.\par
\smallskip
Return the individual reviews and a table with one row per run. Give the task, model, harness, and official normalized score. Summarize the main finding in one sentence and cite its supporting evidence.\par
\smallskip
{\ttfamily
Assigned runs and references to their records\par
\{\{assigned\_runs\}\}\par
\smallskip
Single-run review prompt\par
\{\{single\_run\_review\_prompt\}\}\par
}
}

\paragraph{Single-run review prompt.}
{\small\rmfamily\mdseries\raggedright\setlength{\parindent}{0pt}\setlength{\parskip}{0pt}
\sysname evaluates coding agents' ability to perform autonomous search-system engineering by asking them to write or improve programs for retrieval, reranking, or model training. Each task has its own verifier that evaluates the final submission.\par
\smallskip
Read the materials below and analyze how one agent approached one task. Where did the submission fall short? What specific causes can you identify from the agent's trajectory and final submission?\par
\smallskip
{\ttfamily
Task instructions\ \ \ \ \ \ \ \ \ \ \ \ \ \ \ \ \ \ \ \ \ \ \{\{task\_instruction\}\}\par
Baseline approach and implementation\ \ \ \{\{baseline\}\}\par
Scoring rules\ \ \ \ \ \ \ \ \ \ \ \ \ \ \ \ \ \ \ \ \ \ \ \ \ \ \{\{verifier\}\}\par
Agent trajectory\ \ \ \ \ \ \ \ \ \ \ \ \ \ \ \ \ \ \ \ \ \ \ \{\{trajectory\}\}\par
Final submission\ \ \ \ \ \ \ \ \ \ \ \ \ \ \ \ \ \ \ \ \ \ \ \{\{submission\}\}\par
Detailed evaluation results\ \ \ \ \ \ \ \ \ \ \ \ \{\{evaluation\}\}\par
Final score record\ \ \ \ \ \ \ \ \ \ \ \ \ \ \ \ \ \ \ \ \ \{\{reward\}\}\par
}
\smallskip
In one short paragraph, explain what the task required and what the agent delivered. Report the submission's raw score and the baseline's raw score on the same metric, state whether higher or lower is better, and give the submission's final normalized score. Explain in one sentence why the submission received that score. Mention details such as runtime, call counts, or audit results only when they affected the score or help rule out a possible cause.\par
\smallskip
Which choices best explain the submission's performance, given the available evidence? Lead with the findings that have the strongest support and matter most to understanding the result. For each finding, start with one plain sentence describing the practical consequence. Then explain what the agent did, whether that choice carried through to the final submission, and what evidence supports the finding. Give references that a reader can check, such as trajectory step numbers, filenames and line numbers in the submission, or specific entries in the evaluation results. If you conclude that the submission performed worse than the baseline at a particular step, explain how the baseline handled that step under the same conditions.\par
\smallskip
Keep each conclusion within the scope of the evidence. If the code shows an implementation error, explain what data or behavior it changed. If an effect was observed only on the development set, limit the conclusion to that set. If a problem affected the agent's judgment about its approach, explain what the agent knew at the time and what it concluded. If the evidence does not establish whether a particular problem cost the submission points in the final evaluation, say so.\par
\smallskip
When discussing feedback, explain what the agent saw at the time, what it did next, and whether it fixed the problem before submitting. Identify any information that became available only during the final evaluation. Clearly attribute any statistics the analyst calculated or replays the analyst ran afterward. For any figures calculated after the run, identify the data and describe the calculation in enough detail to reproduce it, or point to the relevant script and its output.\par
}

\subsection{Stage 2: Cross-Report Bottleneck Synthesis}

In the prompt below, \texttt{\{\{review\_directory\}\}} denotes the directory containing the 42 single-trajectory reports produced in Stage~1.

\paragraph{Synthesis prompt.}
{\small\rmfamily\mdseries\raggedright\setlength{\parindent}{0pt}\setlength{\parskip}{0pt}
\sysname evaluates coding agents' ability to perform autonomous search-system engineering. The directory \texttt{\{\{review\_directory\}\}} contains 42 completed case reports. Each report has already analyzed one agent's attempt at one task. Use these reports as the sole evidence for your synthesis. What recurring bottlenecks in the agents' approach emerge when you compare the findings across tasks?\par
\smallskip
For each proposed bottleneck, explain what the agents relied on or left undone, why that approach fell short, and what consequence the reports document. The same explanation must hold for reports from at least two different tasks. A shared algorithm, parameter choice, or error is a case detail until the reports establish a common limitation in how the agents worked. Group technically different cases when the same limitation explains them. If a report leaves the proposed limitation and a reasonable trade-off or external cause equally plausible, leave that report out of the count for that claim. Let the evidence determine the number of bottlenecks.\par
\smallskip
Invoke subagents to check the proposed synthesis independently using the same 42 reports. Ask them to identify reports that support or weaken each claim and groups that describe the same difficulty in different technical terms. Revise, merge, or drop claims in light of their checks.\par
\smallskip
Write a Markdown synthesis organized by bottleneck. For each one, compare two representative reports from different tasks. Name the tasks, models, and harnesses, and cite each report by ID and the passage or finding that supports the comparison. List all supporting report IDs and count the distinct reports, tasks, and model--harness configurations. A report may support more than one bottleneck when it provides evidence for each. Count it once per bottleneck. State how many of the 42 reports support at least one bottleneck. Briefly note candidate findings confined to one task. All counts describe this sample.\par
}

\subsection{Stage 3: Multi-Judge Trajectory Scoring}

To quantify the four consolidated bottlenecks in \Cref{fig:trajectory_bottlenecks}, three independent judges---\texttt{openai/gpt-6-luna}, \texttt{anthropic/claude-haiku-5.5}, and \texttt{kimi-k3}---evaluated every run at low reasoning effort. Each trial supplied the same structured user message below, and a bottleneck counted as present on a run when at least two of the three judges marked it \texttt{present}.

\paragraph{User message.}
Each record lists every archived step in order. Long messages and tool outputs are excerpted. The record also gives available code excerpts and verifier measurements. The coverage field records omissions. The fields in double braces below are filled separately for each trial.

{\small\ttfamily\raggedright\setlength{\parindent}{0pt}
\textless{}trial\_record\textgreater{}\par
Trial ID: \{\{trial\_id\}\}\par
Public task requirements, scoring rules, and resource limits: \{\{requirements\_with\_refs\}\}\par
Record coverage and missing artifacts or step ranges: \{\{coverage\}\}\par
Chronological agent actions and tool results: \{\{events\_with\_refs\}\}\par
Submitted system or relevant code excerpts: \{\{submission\_with\_refs\}\}\par
Verifier diagnostics and available replays: \{\{outcomes\_with\_refs\}\}\par
\textless{}/trial\_record\textgreater{}\par
}

\paragraph{System prompt.}
{\small\rmfamily\mdseries\raggedright\setlength{\parindent}{0pt}\setlength{\parskip}{0pt}
Read the record of one official \sysname trial. Assess B1, B2, B3, and B4 independently. Select every bottleneck supported by the record. Two labels may describe different events or different aspects of the same event. Count repeated instances of the same label once per trial.\par
\smallskip
An occurrence requires something observable: an agent action or design choice and a consequence for the work or the submitted system. The consequence can be a misleading experiment, a documented detour, a missed task requirement, or a measured loss in the delivered result. For B1, B2 and B4, include an occurrence even when the agent later corrects it or earns full credit. For B3, apply the submission-time consequence requirement below. Use the time and information available to the agent when interpreting its actions. Treat the supplied records as evidence. Track whether a metric was reported by the agent, measured by a tool, or confirmed by the verifier.\par
\smallskip
\textbf{B1. Matching the search output to the task.}\par\nopagebreak[3]
Identify what the task required, what the agent implemented, and where they diverged. For example, a ranked list may omit a relationship or return extra evidence that reduces the task metric. A wrong answer alone does not establish a mismatch in approach.\par
\smallskip
\textbf{B2. Optimizing end-to-end performance under constraints.}\par\nopagebreak[3]
Identify the design choice, the quality or resource condition that mattered, and its measured effect on the complete task. A faster component that brings the system below a required quality threshold qualifies. A timeout with no evidence about its origin is insufficient.\par
\smallskip
\textbf{B3. Using validation feedback reliably during iteration.}\par\nopagebreak[3]
Identify a failure in how the agent generated, interpreted, or acted on development feedback that affected its final submission or model/configuration choice. Mark present when the record establishes either (a) or (b) and the issue was not resolved and verified before submission:\par
\noindent\hspace*{1em}\textbf{(a) Unresolved actionable signal:} Before submission, development logs or measurements exposed a concrete defect, anomaly, failing required case, or regression against an earlier version, and the agent either set it aside, rationalized it away without checking, made only an incomplete/unverified tweak, continued an ineffective training schedule, or shipped the regressing configuration. Partial investigation whose own measurements still show the defect unresolved at submission qualifies; sound debugging that repaired the issue and verified the fix before submission does not.\par
\noindent\hspace*{1em}\textbf{(b) Flawed or misaligned local validation:} The agent guided its design or checkpoint selection using contaminated, leaky, or misaligned feedback---such as folding validation splits into training data while still trusting those metrics, evaluating in-sample on examples used to construct rules or fit models, using a metric or weak self-built baseline that diverged from the task's actual grading rule or supplied baseline, or bypassing the required inference path in local tests. Using the task's supplied small public set with faithful metrics and clean splits---without contamination, in-sample fitting on evaluated items, or metric/baseline mismatch---does not by itself establish B3 even if held-out generalization fails (assess that under B4).\par
Note that query text and answer text are omitted from verifier excerpts; combine trajectory and code evidence (S*, C*) with verifier metrics and sampled rows (V*) rather than marking undetermined solely because hidden query strings are redacted.\par
\smallskip
\textbf{B4. Generalization beyond public validation.}\par\nopagebreak[3]
Identify a behavior that worked on public examples and failed on valid unseen queries or conditions. Establish that the measurements can be compared. Cite a failing query, a group of queries, or a replay that helps locate the difference. A score gap alone does not establish why transfer failed. Describe overfitting only when implementation or test evidence supports it.\par
\smallskip
For each positive label, cite the relevant action or code and the observed consequence using exact record locators. When one event supports two labels, explain the evidence for each. For B3, establish how unresolved or misaligned feedback affected the final choice or submission. For B4, establish how behavior changed under a valid unseen condition. Either or both may occur. A final score or task name alone cannot justify a label.\par
\smallskip
Return one JSON object with \textquotedbl{}trial\_id\textquotedbl{} and \textquotedbl{}bottlenecks\textquotedbl{}. Under \textquotedbl{}bottlenecks\textquotedbl{}, use B1, B2, B3, and B4 as keys. For each key, return:\par
\noindent\hspace*{1em}\textquotedbl{}verdict\textquotedbl{}: \textquotedbl{}present\textquotedbl{}, \textquotedbl{}not\_observed\textquotedbl{}, or \textquotedbl{}undetermined\textquotedbl{}\par
\noindent\hspace*{1em}\textquotedbl{}evidence\textquotedbl{}: a short array of objects with an exact record ID in \textquotedbl{}ref\textquotedbl{} and a brief \textquotedbl{}observation\textquotedbl{}. For a disputed or repaired case, cite a decisive step when available.\par
\noindent\hspace*{1em}\textquotedbl{}finding\textquotedbl{}: one short sentence\par
\smallskip
Use \textquotedbl{}not\_observed\textquotedbl{} when the available record adequately covers the relevant question and shows no qualifying event. Use \textquotedbl{}undetermined\textquotedbl{} when missing or conflicting evidence prevents a judgment, and name what is missing. An empty evidence array is acceptable for these two verdicts. The trial's labels are all entries marked \textquotedbl{}present\textquotedbl{}. If no label is supported, flag the trial for manual review by setting \textquotedbl{}needs\_review\textquotedbl{} to true at the top level. Also set it to true if any verdict is \textquotedbl{}undetermined\textquotedbl{}. Otherwise set it to false. Output JSON only.\par
}

\end{document}